\documentclass[10pt,a4paper]{article}
\usepackage[margin=2.4cm]{geometry}
\usepackage{amsmath,graphicx,booktabs,xcolor,caption}
\ifdefined\XeTeXrevision\else\usepackage[T1]{fontenc}\fi
\usepackage{newtxtext,newtxmath}
\usepackage{bm,placeins,array}
\usepackage[numbers,super,sort&compress]{natbib}
\usepackage[colorlinks,allcolors=blue!50!black]{hyperref}
\newcommand{\num}[1]{#1}
\newcommand{\SI}[2]{#1~\text{#2}}
\makeatletter\let\@afterindentfalse\@afterindenttrue\@afterindenttrue\makeatother %
\newcommand{\CTRLN}{36}
\newcommand{\CTRLM}{267}
\newcommand{\FA}{113}
\newcommand{\FB}{69}
\newcommand{\FN}{61}
\newcommand{\EA}{15.7}
\newcommand{\EB}{1.7}
\newcommand{\BET}{35}
\newcommand{\BEE}{36}

\title{\Large\textbf{ICTC-VoltH: a unified Hamiltonian network for constant-potential\\ molecular dynamics and electronic structure}}
\newcommand{\authorblock}{\parbox{.97\textwidth}{\centering
Ruixiang Lin\textsuperscript{1,2,*}\quad Bojun Xiao\textsuperscript{1,3}\quad Guang-Jie Xia\textsuperscript{1,4,*}\par\vspace{6pt}
{\footnotesize
\textsuperscript{1}~Center for Intelligent Computing, Great Bay Institute for Advanced Study, Great Bay University, Dongguan 523000, P.~R.~China\par
\textsuperscript{2}~Guangzhou Parity Materials Co., Ltd., Guangzhou 510623, P.~R.~China\par
\textsuperscript{3}~Department of Chemistry, The Chinese University of Hong Kong, Shatin, N.~T., Hong Kong SAR 999007, P.~R.~China\par
\textsuperscript{4}~School of Physical Sciences, Great Bay University, Dongguan 523000, P.~R.~China\par\vspace{3pt}
\textsuperscript{*}~Corresponding authors: lin2428954396@gmail.com (R.L.), xiagj@gbu.edu.cn (G.-J.X.)\par}}}
\author{\authorblock}
\date{}

\hypersetup{pdfauthor={Ruixiang Lin, Bojun Xiao, Guang-Jie Xia},pdftitle={ICTC-VoltH: a unified Hamiltonian network for constant-potential molecular dynamics and electronic structure}}
\begin{document}
\maketitle

\begin{abstract}
An electrode charges by filling its bands, so its charge hardly changes while the chemical potential crosses a gap. Constant-potential machine-learning models lack such a gap or calculate electronic states at every step. In ICTC-VoltH, band-filling equilibration (BFE) fills two learned bands on every atom. For TiO$_2$ under water it predicted a charging plateau that density-functional theory (DFT) then confirmed and that persisted in dynamics at \SI{300}{K}. Seven frameworks trained on the same films missed it. The same equations reproduced the linear charging of gapless Bi$_2$Te$_3$. At up to three times the training charge, BFE predicted the chemical potential of WSe$_2$ with a mean absolute error of \SI{11}{meV}, against \SI{209}{meV} for a quadratic model. Trained without applied fields, BFE predicted the electronic dielectric constant of water to 1.4\% on average. A single BFE charge distribution governs how energy, forces and Hamiltonian respond to charging, so the Hamiltonian network of intrinsic irreducible Cartesian tensor carriers (ICTC) learns from neutral structures only. Diagonalized offline, its Hamiltonians trace charging hysteresis to a shift of the whole gap that DFT confirmed.
\end{abstract}

\section*{Introduction}
The potential of an electrode controls electrocatalysis, batteries and transistors through the charge that it places on the electrode. An electrode charges by filling or emptying states in its electronic bands, and raising its potential lowers the electron chemical potential $\mu$, which favours the removal of electrons. With $n$ the number of excess electrons, negative for holes, the slope of the charging curve $n(\mu)$ gives the differential capacitance in electrons per unit energy. For fixed bands the density of states determines the quantum capacitance\cite{luryi1988}, and charging shifts the bands through the electrostatic potential. If the neutral electrode has a gap, the ground-state chemical potentials for adding and removing an electron differ by the fundamental gap\cite{perdew1982}, so $n(\mu)$ has a plateau at neutrality, rounded at finite electronic temperature. Where the bands overlap, electrons can enter or leave without crossing a gap. At an electrode in contact with water, changing the charge changes the forces on the surface and the surrounding molecules, whose motion shifts the bands and changes the charge at fixed $\mu$. A constant-potential simulation must therefore determine the charge and forces together at every atomic configuration, and the electronic structure identifies the states that carry the charge.

Density-functional theory (DFT) meets this requirement because it fills the bands self-consistently. Early simulations at constant potential charged DFT slabs at a fixed electron chemical potential\cite{lozovoi2001}. Subsequent developments introduced boundary conditions that screen the surface charge\cite{otani2006}, a potentiostat that makes the electron number a dynamical variable\cite{bonnet2012} and algorithms\cite{sundararaman2017} that minimize the grand free energy at fixed $\mu$, but electronic self-consistency at every step is costly even for a few hundred atoms over tens of picoseconds. Conventional machine-learning potentials\cite{behler2007,batatia2022} allow much longer simulations but usually learn the energy at one fixed charge. Of the approaches that extend these potentials to variable charge\cite{sulpizi2026}, two are common (Table~\ref{tab:field}). One incorporates the electrical conditions into the network, and the other solves for atomic charges.

In the first approach the predicted energy or charge depends explicitly on the imposed electrical conditions. Chen \emph{et al.} predicted the total charge as a sum of atomic contributions that depend on the geometry and the potential\cite{chen2023}. EEP-MLFF\cite{zhou2025eep}, PE-MACE\cite{zhou2026pe} and PILAR\cite{ren2026} take the potential as input, whereas FIREANN\cite{zhang2023,feng2025} takes a uniform field and TRECI\cite{bianchi2026} trains a separate output for each potential. Other models specify the charge directly, with DP-Ne\cite{sun2025} taking the total electron number and CP-MLFF\cite{wang2025cp}, built on the message-passing atomic cluster expansion (MACE)\cite{batatia2022} and called CP-MACE here, taking it in normalized form. CPMPNN\cite{chenjl2025} spreads the excess charge over the atoms by attention, and RAZOR\cite{bergmann2025} expands the energy to second order in it, so its charging curve at fixed atomic positions is a straight line. GC-MACE\cite{pope2026} ensures consistency between forces and charge by deriving both from one learned grand potential. CR-MACE\cite{luo2026} takes forces and Fermi level from one energy, split into that of the neutral interface and a learned charging energy, with the charge per area as input. These models have enabled simulations of water on metal surfaces and reactions on electrocatalysts, although using the total electron number as input can hinder transfer between cells of different sizes\cite{luo2026,geng2026}. Long-range interactions also matter. In the calculations of de Kam \emph{et al.}\cite{dekam2026}, short-range models supplied with the electric field overestimated the polarization of thick water films by nearly a factor of two, an error that long-range electrostatics corrected.

The second approach treats the atomic charges as unknowns and includes their long-range interactions explicitly. It draws on the fluctuating charges of classical electrodes\cite{siepmann1995} and on charge equilibration (QEq)\cite{rappe1991}, in which each atom has an electronegativity and a hardness and charge flows until one chemical potential holds everywhere. Classical electrode models have also incorporated imperfect metallic screening through a Thomas--Fermi term\cite{scalfi2020} and the quantum capacitance of graphite, set by its density of states, through a charge width chosen anew for each voltage\cite{goloviznina2024}. Neural networks made the electronegativity depend on the environment\cite{ghasemi2015}, and fourth-generation neural network potentials feed the equilibrated charges into the short-range energy\cite{ko2021}. PiNNwall\cite{dufils2023} learns the charge response of carbon electrodes, and other hybrid models for lithium or platinum electrodes join fluctuating charges to a network for the short-range forces\cite{hu2025,zhu2025,wangx2026}. MACE-QEq\cite{baldwin2026} learns electronegativities and hardnesses and equilibrates charges across the system, and Soft-FQEq\cite{peeketi2026} constrains the charge of learned fragments. GRACE-ACKS2\cite{erhard2026} also learns the cost of moving charge between neighbours\cite{nistor2006,verstraelen2013}, which lets it distinguish a dielectric from a metal, and FACTO-ACKS2\cite{hu2026} fits an energy of this kind to the energies, forces and charge densities of neutral battery interfaces. In these models the form of the energy restricts the shape of the charging curve. If the entire energy is quadratic in the charges and its coefficients depend only on geometry, $n(\mu)$ is a straight line at fixed atomic positions and the differential capacitance is the same at every potential. TCCP-MLP\cite{song2026} allows nonlinear charging by making the local energy, electronegativity and hardness depend on the total charge. Other models learn how to update multipoles, either to self-consistency in the fixed-point model\cite{baldwin2026}, called MACE-SCF here after its code, or for a fixed number of steps in MACE-POLAR-1\cite{batatia2026polar}, called MACE-POLAR here. The charges returned by such an update need not minimize the energy of the model\cite{baldwin2026,geng2026}.

In neither approach does the charge model determine the electron number by filling bands with explicit edges. The consequence is clearest when the training data contain charged states on either side of a gap. A quadratic energy with charge-independent coefficients gives a straight line between them, and a network with a nonlinear response must infer where electron and hole charging begin. A second difficulty is to describe both the weak response deep in a gap and the much stronger response inside a band\cite{baldwin2026}. At finite electronic temperature the response deep in a gap is exponentially small, so the curvature of the charging free energy becomes exponentially large there.

Band edges are available from a third class of networks, which learn the electronic structure. For a given number of electrons these networks predict a Kohn--Sham Hamiltonian, whose diagonalization gives the electronic states\cite{li2022,gong2023,kaniselvan2025}, and some predict the forces together with a Kohn--Sham or Wannier Hamiltonian\cite{wakamiya2026,choi2025}. HamGNN-LR\cite{zhong2026} adds a long-range Coulomb correction to a learned Hamiltonian. Two models use electronic states to describe charging under bias. In 5G-HDNNP\cite{knoll2026}, the applied bias shifts the on-site energies of a parametrized tight-binding Hamiltonian, and a non-self-consistent electronic calculation at each configuration supplies descriptors for learning the grand potential. DeepH-Polar\cite{zhoujy2026} weights the electrostatic potential by the orbital overlap and solves the eigenproblem at each iteration of the free-carrier occupations in a gated device with fixed atoms. We sought instead to obtain the charge and forces from the free energy of band filling without solving for electronic states during dynamics, while retaining a learned first-principles Hamiltonian for each configuration.

\begin{figure}[!tbp]\centering
\includegraphics[width=\textwidth]{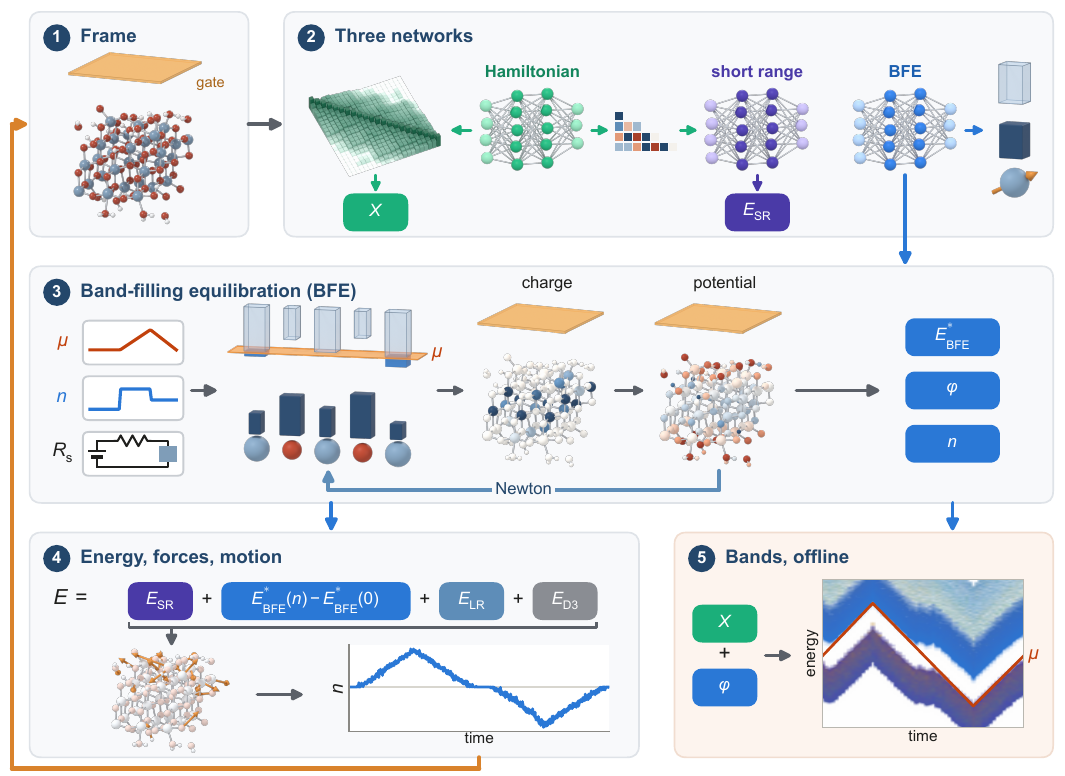}
\caption{\textbf{The algorithm of ICTC-VoltH.} \textbf{1}, Atoms and gate, the plane that carries the compensating charge. \textbf{2}, The elements and positions enter three networks. The Hamiltonian network, trained on neutral structures only, gives the matrix $X$, the neutral Hamiltonian with the barrier and electrostatic shift removed, and its features of angular degree 0 to 3 (tiles) also feed the short-range network. The BFE network gives every atom two bands and the parameters of its dipole. \textbf{3}, The simulation specifies $\mu$, $n$ or the chemical potential $\mu_{\mathrm s}$ of a source connected through a resistance $R_{\mathrm s}$. As the bands fill, the resulting charges and dipoles shift the local levels. Newton steps continue until each local level equals $\mu-\phi_i$, with $\phi_i$ the electrostatic shift of atom $i$, and the dipoles are in equilibrium. The same procedure gives the neutral state. \textbf{4}, We differentiate equation~(\ref{eq:total}) to obtain the forces and advance the atomic positions. \textbf{5}, For any saved frame, equation~(\ref{eq:hn}) combines $X$, the barrier and the potential $\varphi$ to give the Hamiltonian and hence its bands. Labels of the same colour denote the same quantity. Except for networks, tiles and bands, the pictures show data of the TiO$_2$/water film W112 (anatase (001), \num{132} atoms). Forces, the 0.64 excess electrons (dark blue, 0.03 or more on one atom) and $\varphi$ relative to the median of each element (blue to red, $\pm$\SI{3.1}{eV}) are those at \SI{16}{ps} of the charging run of Fig.~\ref{fig:dyn}c. For $X$ we show the root-mean-square matrix elements between groups of six atoms ordered by height. The electron number $n$ and density of states come from the sweep in Fig.~\ref{fig:dyn}d.}
\label{fig:scheme}
\end{figure}

To this end we developed ICTC-VoltH (Fig.~\ref{fig:scheme}), in which a single charge distribution governs how the energy, the forces and the Hamiltonian respond to charging. This distribution, a charge and a dipole on every atom, comes from band-filling equilibration (BFE). BFE replaces the quadratic charging energy of an atom by the free energy of filling two bands, which can overlap or have a gap of any width. An equivariant network predicts their edges and densities of states from the elements and positions, without assigned oxidation states. At positive electronic temperature the charges and dipoles minimize a strictly convex free energy that includes their electrostatic interactions, so they are unique at each geometry and chemical potential, and differentiation gives conservative forces. Where the local level of every atom lies deep in its gap the capacitance becomes exponentially small, and with coincident edges and equal densities of states BFE reduces exactly to charge equilibration with atomic dipoles. One form thus covers both cases. The solver works with the slope of the band occupations, which stays finite where the curvature of the free energy becomes exponentially large.

The same charges and dipoles shift the Hamiltonian. Their electrostatic potential enters every matrix element in proportion to the orbital overlap, as in DeepH-Polar\cite{zhoujy2026}. The network that learns the Hamiltonian therefore needs neutral structures only. We wrote this network throughout in intrinsic irreducible Cartesian tensor carriers (ICTC)\cite{lin2026ictc}, with orbital shells through $f$ and spin--orbit coupling, and the name ICTC-VoltH joins these carriers with the voltage and the Hamiltonian $H$. Its features also enter the short-range energy, so the network contributes to the forces at every step while nothing is diagonalized during the dynamics. The electronic structure of any saved frame follows afterwards at the charge of that frame.

We trained the same architecture separately on Bi$_2$Te$_3$ with spin--orbit coupling, WSe$_2$ and TiO$_2$/water films. The oxide is the most demanding of the three, with eight facets, polar water layers and chemical potentials of the neutral films that spread over \SI{6.1}{eV}. For a hydrated TiO$_2$ film held out from training, BFE predicted a charging plateau with a rise of \SI{2.41}{eV} in $\mu$ between 0.03 holes and 0.03 electrons, and subsequent DFT calculations gave \SI{2.53}{eV}. Seven other frameworks trained on the same films predicted an uptake of 0.074 to 0.116 electrons across \SI{1.2}{eV} inside the gap, where BFE gave $1.7\times10^{-7}$. The same equations reproduced the linear charging curve of gapless Bi$_2$Te$_3$ with a mean absolute error of \SI{13}{meV} in $\mu$. For 13 unseen WSe$_2$ films BFE predicted $\mu$ at up to three times the charge per cell of any training film with a mean absolute error of \SI{11}{meV}, against \SI{209}{meV} for a quadratic model trained on the same films. Two bands in series with a constant capacitance, the form that BFE assumes, reproduce the DFT charging curves of these films with a root-mean-square residual of \SI{0.8}{meV}.

BFE also learned how the oxide and the water screen a field. Trained without applied fields, it predicted the electronic dielectric constant of water in layers up to \SI{20}{\AA} thick with a mean absolute error of 1.4\% against subsequent DFT calculations, and its predictions follow the Lorentz--Lorenz relation between density and dielectric constant, which it was never given.

When the atoms moved at \SI{300}{K} the oxide plateau persisted, and one equilibrium simulation predicted the charging and discharge of a film through a resistance. From the Hamiltonians of 182 saved configurations we reconstructed the charging curve and traced its hysteresis to a shift of the whole gap. Between two configurations of nearly equal charge, one on the outward and one on the return sweep, the predicted rise of the valence edge, taken without the added charge, was \SI{0.622}{eV}, and subsequent DFT calculations gave \SI{0.620}{eV}.

\begin{table}[!tb]\centering\small
\caption{\textbf{Machine-learning models of electrode charging and electronic structure.} The Coulomb column indicates whether long-range electrostatics is explicit, the gap column identifies the origin of any charging plateau and the electronic structure column identifies the output of the model. A dash denotes an absent feature.}
\label{tab:field}
\begin{tabular}{@{}>{\raggedright\arraybackslash}p{2.7cm}>{\raggedright\arraybackslash}p{4.9cm}>{\raggedright\arraybackslash}p{1.4cm}>{\raggedright\arraybackslash}p{1.2cm}>{\raggedright\arraybackslash}p{1.6cm}>{\raggedright\arraybackslash}p{2.3cm}@{}}
\toprule
framework & electron number and potential & Coulomb & forces & gap & electronic structure \\
\midrule
\multicolumn{6}{@{}l}{\emph{Electron number or potential as input}} \\
DP-Ne\cite{sun2025} & total electron number in, work function as negative energy derivative & -- & yes & -- & -- \\
CP-MACE\cite{wang2025cp} & electron number in, Fermi level as separate output & -- & yes & -- & -- \\
PE-MACE\cite{zhou2026pe} & electrode potential in & -- & yes & -- & density from a separate network \\
GC-MACE\cite{pope2026} & $\mu$ in, $n$ as negative derivative of the grand potential & -- & yes & -- & -- \\
CR-MACE\cite{luo2026} & charge per area in, $\mu$ as derivative & -- & yes & -- & -- \\
de Kam \emph{et al.}\cite{dekam2026} & electrode charge or applied field in & yes & yes & -- & -- \\
\addlinespace
\multicolumn{6}{@{}l}{\emph{Charges as variables}} \\
hybrid models\cite{dufils2023,hu2025,zhu2025,wangx2026} & fluctuating charges, on the electrode or in the whole cell & yes & yes & -- & -- \\
MACE-QEq\cite{baldwin2026} & quadratic energy & yes & yes & -- & -- \\
GRACE-ACKS2\cite{erhard2026} & quadratic energy, cost of transfer & yes & yes & -- & -- \\
FACTO-ACKS2\cite{hu2026} & quadratic energy, cost of transfer, trained on neutral structures & yes & yes & -- & smoothed charge density \\
TCCP-MLP\cite{song2026} & quadratic in atomic charges at fixed $n$, with coefficients that depend on $n$ & yes & yes & -- & -- \\
MACE-SCF\cite{baldwin2026} & multipoles, iterated to self-consistency & yes & yes & -- & multipole density \\
MACE-POLAR\cite{batatia2026polar} & multipoles, fixed number of updates & yes & yes & -- & multipole density \\
\addlinespace
\multicolumn{6}{@{}l}{\emph{Electronic states}} \\
5G-HDNNP\cite{knoll2026} & bias and $\mu$ in a tight-binding model & optional & yes & tight-binding spectrum & tight binding, parametrized \\
DeepH-Polar\cite{zhoujy2026} & gate, free carriers from eigenstates & yes & -- & solved in every cycle & learned DFT Hamiltonian \\
\midrule
\textbf{ICTC-VoltH} & $\mu$, $n$ or a circuit, with charges that fill two learned bands & yes & yes & learned band edges & learned DFT Hamiltonian at the charge of the frame \\
\bottomrule
\end{tabular}
\end{table}

\section*{Results}
To compare charging and band shifts on a common energy scale, we study films in vacuum charged against a gate, a plane of opposite charge behind a potential barrier. The electron chemical potential $\mu$ is the Fermi level measured from the electrostatic potential energy of an electron at the gate, so raising it by $\Delta\mu$ changes the voltage of the film against the gate by $-\Delta\mu/e$, with $e$ the elementary charge. We use ``unseen films'' for the validation films, whose data were excluded from the training batches of all networks.

\subsection*{One structure for Hamiltonian, charge and forces}
ICTC-VoltH combines three trained networks with one electrostatic functional (Fig.~\ref{fig:scheme}). At each time step the networks read the atomic structure and BFE fills the bands at a common chemical potential, accounting for the local electrostatic potential of each atom. Differentiating the total energy then gives the forces that advance the atoms. From the elements and positions $\mathbf x$, the Hamiltonian network predicts a matrix $X(\mathbf x)$ and equivariant features of angular degree 0 to 3 on every atom. In the basis of atomic orbitals $a,b$ with overlap matrix $S$, this matrix is the Hamiltonian of the neutral film with the barrier and electrostatic potential removed. The short-range network, a MACE model\cite{batatia2022}, reads these features and gives the energy $E_{\mathrm{SR}}$. BFE solves one convex problem for the charges and dipoles of all atoms at the given $\mu$ or $n$. For TiO$_2$/water the resulting energy and Hamiltonian are
\begin{align}
E(\mathbf x,n)&=E_{\mathrm{SR}}(\mathbf x)+\big[E_{\mathrm{BFE}}^*(\mathbf x,n)-E_{\mathrm{BFE}}^*(\mathbf x,0)\big]+E_{\mathrm{LR}}\big[\mathbf y^0(\mathbf x)\big]+E_{\mathrm{D3}}(\mathbf x),
\label{eq:total}\\
H_{ab}(\mathbf x,n)&=X_{ab}(\mathbf x)+\langle a|v_{\mathrm{barrier}}|b\rangle+\tfrac12\big[\varphi_{A(a)}(\mathbf x,n)+\varphi_{A(b)}(\mathbf x,n)\big]S_{ab}(\mathbf x).
\label{eq:hn}
\end{align}

In the first equation, $E^*_{\mathrm{BFE}}$ is the minimized BFE energy at $n$ excess electrons, and the difference in brackets is the charging energy at fixed atoms. The long-range term $E_{\mathrm{LR}}$ is the electrostatic energy of the neutral BFE charges and dipoles $\mathbf y^0$, and $E_{\mathrm{D3}}$ is the analytic D3 dispersion energy. In the second equation, $\varphi_A(\mathbf x,n)$ is the potential energy of an electron at atom $A$ in the field of the BFE charges and dipoles at electron number $n$, including a core term independent of $n$. Here $A(a)$ denotes the atom carrying orbital $a$, and $v_{\mathrm{barrier}}$ is the barrier before the gate (Methods). Gate, barrier and periodic images are those of the DFT calculation in both equations, and $\mu$ and the levels of $H$ are counted from the same zero, the electrostatic potential energy of an electron at the gate. For WSe$_2$ and Bi$_2$Te$_3$, the network learns the full neutral Hamiltonian and the total energy includes the full energy of BFE (Methods).

The two equations share one representation and one electrostatic potential. Features of the Hamiltonian network enter the short-range energy, and the equilibrium BFE charges and dipoles determine both the electrostatic contributions to the energy and the potential that shifts the Hamiltonian matrix elements in proportion to the orbital overlap\cite{zhoujy2026}. Because forces and charge derive from the same energy, the atoms at fixed $\mu$ move on the conservative grand-potential surface $\Omega(\mathbf x;\mu)=\min_n[E(\mathbf x,n)-\mu n]$ without diagonalization. For any saved frame, filling the reconstructed Hamiltonian at the same electron number gives a Fermi level that can be compared with the chemical potential of BFE. A step for 132 atoms takes \SI{0.21}{s} on one GPU, whereas solving the Hamiltonian of a saved frame with \num{1942} orbitals takes half a minute offline.

\begin{figure}[!tb]\centering
\includegraphics[width=\textwidth]{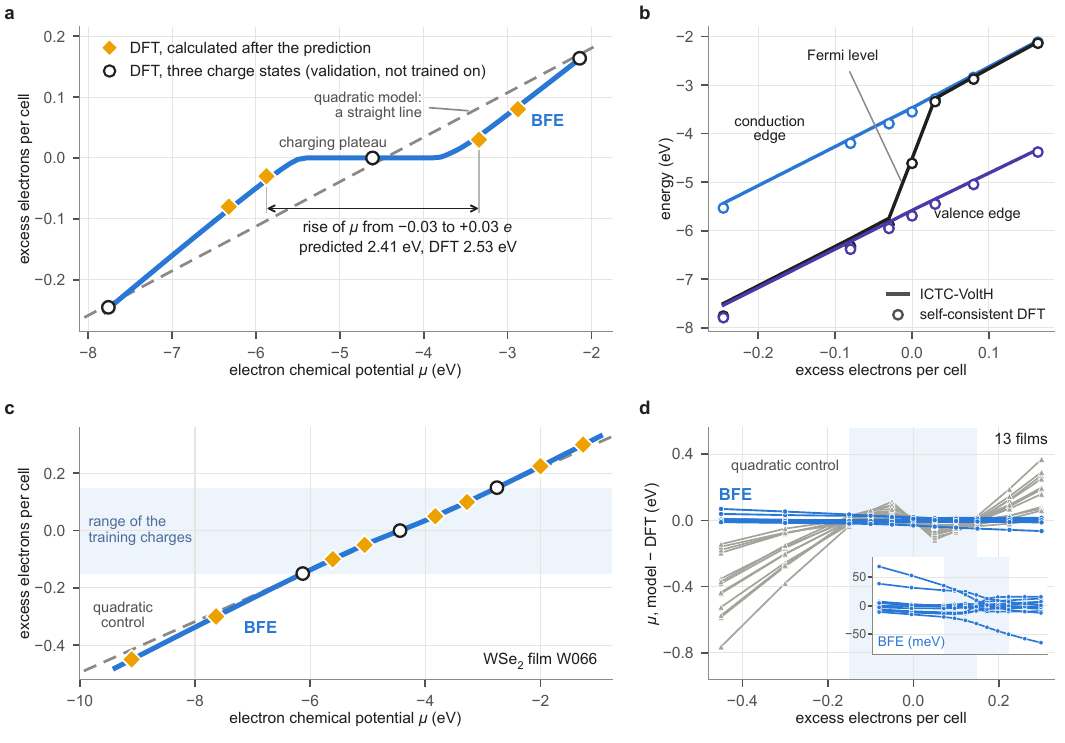}
\caption{\textbf{DFT confirmation of predicted charging curves and band shifts.} \textbf{a}, Excess electrons of the TiO$_2$/water film W112 (anatase (001), 132 atoms, a validation film whose surface also occurs in training) against the electron chemical potential. Blue denotes the 59 solutions of BFE at fixed $\mu$. Diamonds mark four DFT calculations made after the prediction and circles the three DFT charge states in the data set, all held out from training. W112 has the smallest mean absolute error in $\mu$ among the 36 validation films (\SI{17}{meV}). The dashed line is the least-squares fit to the circles and illustrates the linear response of any quadratic model. \textbf{b}, Band edges and Fermi level of the same film from the Hamiltonian of equation~(\ref{eq:hn}), whose network was trained on neutral structures only, and from self-consistent DFT at the seven electron numbers of a. \textbf{c}, Charging curve of the unseen WSe$_2$ film W066 far beyond the training charges, with symbols as in a. The training films hold 0 or $\pm0.15$ excess electrons (shaded range). The dashed line is a quadratic control trained on the same WSe$_2$ films. \textbf{d}, Error in $\mu$ of BFE (blue) and of the quadratic control (grey) at all eleven electron numbers for the 13 unseen WSe$_2$ films. The inset repeats the errors of BFE at the same eleven electron numbers in meV, with the training range shaded.}
\label{fig:plateau}
\end{figure}
In equation~(\ref{eq:hn}), the potential $\varphi(\mathbf x,n)$ alone must account for the effect of charging on the Hamiltonian because the network was trained only on neutral structures. We tested whether this potential reproduces the shifts of the band edges and Fermi level by charging the film of Fig.~\ref{fig:plateau}a from 0.245 holes to 0.164 electrons and comparing the predicted levels with self-consistent DFT at seven electron numbers (Fig.~\ref{fig:plateau}b). The Fermi level climbs by \SI{5.6}{eV} in DFT and crosses the gap at neutrality, while the band edges climb by \SI{3.4}{eV}. Both predicted band edges and the Fermi level correlate with DFT above 0.9999, with root-mean-square errors of \SI{0.13}{eV} for the Fermi level and \SI{0.08}{eV} for the conduction edge. The conduction edge rises by \SI{8.2}{eV} per added electron, compared with \SI{8.3}{eV} in DFT. BFE and the Hamiltonian also agree on the rise in chemical potential across neutrality. From 0.03 holes to 0.03 electrons, $\mu$ rises by \SI{2.41}{eV} in BFE, while the Fermi level rises by \SI{2.47}{eV} in the predicted Hamiltonian and by \SI{2.53}{eV} in DFT.

\begin{figure}[!tb]\centering
\includegraphics[width=\textwidth]{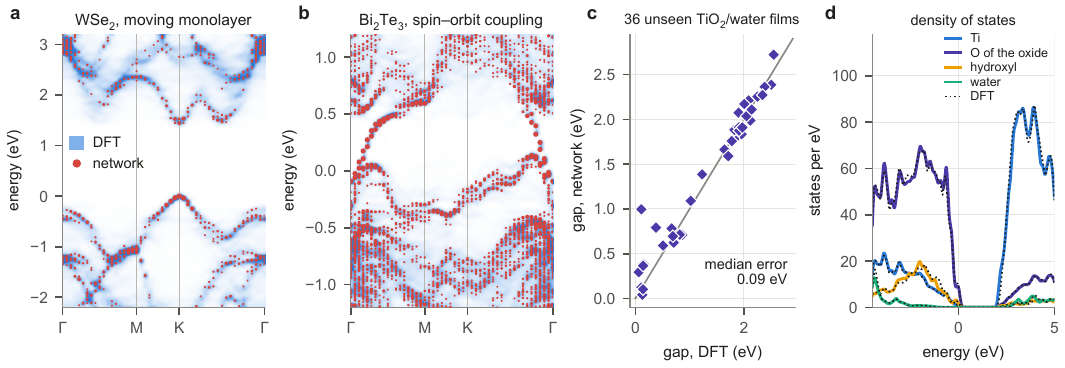}
\caption{\textbf{One Hamiltonian architecture trained on three materials and tested on unseen films.} \textbf{a}, \textbf{b}, Bands of unseen films on the path of the primitive cell, unfolded from the supercells of the data. The films are a WSe$_2$ monolayer from molecular dynamics (75 atoms, $5\times5$ cell) and a Bi$_2$Te$_3$ film with displaced atoms and spin--orbit coupling (90 atoms, \num{4500} spinor orbitals). Shading gives the DFT spectral weight and dots the bands of the predicted Hamiltonian. For each Hamiltonian, energies are measured from the highest valence state in a and from the midpoint between the band edges in b. \textbf{c}, Gap of the 36 validation films of TiO$_2$/water from equation~(\ref{eq:hn}) at $n=0$ and from self-consistent DFT. \textbf{d}, Density of states of the film in Fig.~\ref{fig:plateau}a projected on the atom types, with energies measured from the valence edge and dotted curves denoting DFT.}
\label{fig:ham}
\end{figure}
The neutral bands are the starting point for charging, and one architecture learns them for gapless films with spin--orbit coupling as well as for hydrated oxides. The network is written in ICTC\cite{lin2026ictc} throughout, from tensor products evaluated in a frame aligned with each bond to the spin-coupled basis in which every spinor block is assembled. Its layer layout and coupling order follow DeepH-E3\cite{gong2023}. The same readout builds the Hamiltonian from real features of integer angular momentum with or without spin--orbit coupling (Methods). We benchmarked the original DeepH-E3 layout on an A100 GPU using batches of a 90-atom Bi$_2$Te$_3$ film with \num{3420} spinor orbitals. The ICTC implementation increased prediction throughput by up to a factor of 40 and training throughput by up to a factor of 7.6 relative to the original code. At these two maxima it uses about a tenth of the peak memory (Supplementary Table~\ref{stab:speed}).

We trained this architecture separately on three materials, on WSe$_2$ with up to \num{2464} orbitals, on Bi$_2$Te$_3$ with \num{4500} spinor orbitals and spin--orbit coupling, and on TiO$_2$ under water, with shells from $s$ to $f$. On held-out structures the root-mean-square errors per matrix element are 1.8, 2.0 and \SI{5.7}{meV}, respectively. The 13 unseen WSe$_2$ films include strained, corrugated and stretched structures, frames from dynamics, bilayers and a film with a missing Se atom. For levels within \SI{1}{eV} of the gap, the standard deviation of the error about each film's mean shift is \SI{3.5}{meV} in the median film and \SI{6.1}{meV} in the worst. The gaps range from 1.06 to \SI{1.73}{eV}, with a median error of \SI{4}{meV} and a correlation of 0.999. The corresponding level errors in the four unseen Bi$_2$Te$_3$ films are 2.9--\SI{3.5}{meV}. Along the unfolded paths in Fig.~\ref{fig:ham}a,b, the level errors after alignment are 2.35 and \SI{3.56}{meV}, respectively (Methods, Supplementary Table~\ref{stab:bands}).

The eight facets of TiO$_2$ and their polar water layers also test whether the Hamiltonian places the band edges correctly relative to the gate. For the 36 unseen TiO$_2$/water films the Hamiltonian of equation~(\ref{eq:hn}) reproduces the gap, which runs from 0.06 to \SI{2.55}{eV}, with a median error of \SI{0.09}{eV} (correlation 0.97, Fig.~\ref{fig:ham}c). Both band edges span \SI{5.5}{eV} across the 36 films on the energy scale of the gate, and the Hamiltonian places them with a median absolute error of \SI{0.08}{eV}. After removal of the mean shift, the error in the levels within \SI{1.5}{eV} of the edges is \SI{33}{meV}. For the film of Fig.~\ref{fig:plateau}a, the predicted density of states overlaps 98\% of that of DFT on Ti and oxide oxygen, 94\% on hydroxyl groups and 89\% on water (Fig.~\ref{fig:ham}d).

\subsection*{Two learned bands give the plateau that no quadratic charge model can}
The neutral Hamiltonian locates the band edges, but the charge model must determine how many electrons enter as the chemical potential crosses them. The usual quadratic charging energy cannot reproduce this response. To see why, let $\mathbf d=(d_1,\dots,d_N)$ be the numbers of excess electrons on the $N$ atoms, $\sum_id_i=n$, and $\mathbf p$ their dipoles. Take any energy quadratic in $(\mathbf d,\mathbf p)$, with coefficients that depend on the geometry in any way but not on the charges, and with any linear equality constraints whose right-hand sides are affine in $n$. Its stationary value at given $n$, a minimum or, as in atom-condensed Kohn--Sham DFT approximated to second order (ACKS2)\cite{verstraelen2013}, a saddle point, is a parabola in $n$ with a slope $m$ at neutrality and, for a stable electrode, a curvature $k>0$,
\begin{equation}
E^*(n)=E^*(0)+m\,n+\tfrac12k\,n^2,\qquad \mu=\frac{\mathrm dE^*}{\mathrm dn}=m+k\,n ,
\label{eq:parabola}
\end{equation}
so $n(\mu)=(\mu-m)/k$ is a straight line at fixed geometry, whatever network predicts the coefficients and however many atoms share the charge.

\begin{figure}[!tb]\centering
\includegraphics[width=\textwidth]{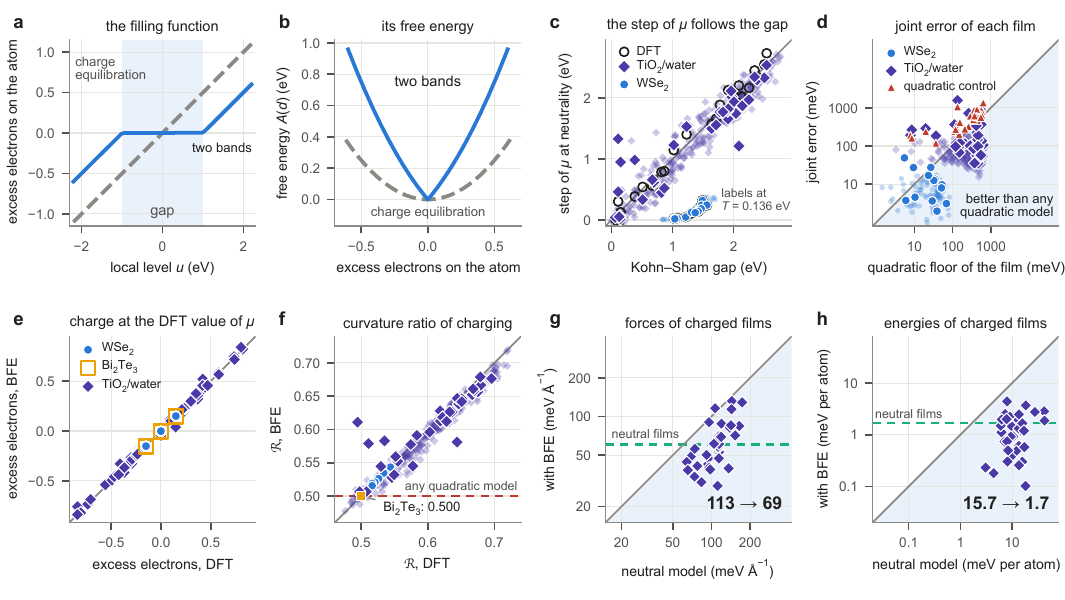}
\caption{\textbf{Band-filling equilibration (BFE) and its predictions for unseen films.} \textbf{a}, Excess electrons on one atom against its local level for the straight line of charge equilibration and for the two bands of BFE (gap \SI{2}{eV}, $D^\pm=0.5$~eV$^{-1}$, $T=\SI{0.02}{eV}$). \textbf{b}, Atomic free energies corresponding to the two curves in a. Both are strictly convex, with the gap producing a corner in the band-filling free energy that rounds at finite temperature. \textbf{c}, Step of $\mu$ at neutrality, estimated from three charge states, $J=2(\bar\mu_+-\bar\mu_-)-[\mu(q_+)-\mu(q_-)]$, against the Kohn--Sham gap of the neutral film. For WSe$_2$ the electronic temperature of the labels, \SI{0.136}{eV}, lowers the step. \textbf{d}, Joint error of BFE in $\mu$ and the path-averaged chemical potential for each film, against the quadratic floor, the joint error of the best parabola fitted to that film's own DFT values. Below the diagonal a model beats every possible quadratic one. Triangles show the validation results of the quadratic control, in which the same network has coincident band edges and equal densities of states on every atom. Panels c and d cover the two gapped systems. \textbf{e}, Excess electrons of the validation films when BFE is given the DFT value of $\mu$, three charge states per film. \textbf{f}, Curvature ratio of equation~(\ref{eq:ratio}). \textbf{g}, \textbf{h}, Force and energy errors on charged films of a model trained on neutral films, before and after adding the BFE charging energy (36 TiO$_2$/water validation films of up to \CTRLM\ atoms). Numbers give the root-mean-square errors before and after the addition, and the dashed lines the errors on the neutral films. Large symbols denote validation films and small pale symbols training films.}
\label{fig:train}
\end{figure}

Three DFT charge states suffice to test whether a film follows this straight line, without fitting a charge model. For a film with $q_-<0$, $0$ and $q_+>0$ excess electrons, let $\bar\mu_\pm=[E(q_\pm)-E(0)]/q_\pm$ be the path-averaged chemical potential, the mean of $\mu$ along the charging path. Then the curvature ratio
\begin{equation}
\mathcal R=\frac{\bar\mu_+-\bar\mu_-}{\mu(q_+)-\mu(q_-)}
\label{eq:ratio}
\end{equation}
is exactly $\tfrac12$ for every quadratic energy and every choice of $q_\pm$, because a parabola requires $\bar\mu_\pm=\tfrac12[\mu(0)+\mu(q_\pm)]$. A jump in $\mu$ at neutrality breaks this relation and drives the ratio towards $1$. DFT gives $\mathcal R=0.500$ for the gapless Bi$_2$Te$_3$ films, a median of $0.52$ for WSe$_2$ at the electronic temperature of its labels, and a median of $0.61$, with values up to $0.72$, for TiO$_2$/water (Fig.~\ref{fig:train}f). To quantify the smallest possible error of a quadratic model, we fitted a separate parabola to each film's own DFT values. Even these fits give root-mean-square errors of \SI{236}{meV} in $\mu$ and \SI{301}{meV} in $\bar\mu_\pm$ for TiO$_2$/water (Table~\ref{tab:bfe}). Their joint error, the square root of the sum of the two mean squared errors, is the quadratic floor. No quadratic charge model can go below it on these data, irrespective of network size or training set.

To go below this floor, we replace the quadratic cost of charging each atom by a band-filling free energy. The resulting energy of BFE is
\begin{equation}
E_{\mathrm{BFE}}(\mathbf x;\mathbf d,\mathbf p)=\underbrace{E_{\mathrm{es}}(\mathbf x;\mathbf d,\mathbf p)}_{\text{electrostatics}}+\sum_i\Big[\boldsymbol\zeta_i\!\cdot\!\mathbf p_i+\tfrac12\mathbf p_i^{\mathsf T}\mathbf K_i\mathbf p_i\Big]+\sum_iA_i(d_i).
\label{eq:bfe}
\end{equation}

The first term $E_{\mathrm{es}}$ is the electrostatic energy of Gaussian charges and dipoles, including their periodic images, the compensating gate, the barrier and the dipole correction under the same boundary conditions as DFT. In the second term, $\boldsymbol\zeta_i$ drives the dipole of atom $i$ and $\mathbf K_i$ sets its stiffness. The last term gives the cost $A_i$ of charging each atom. Charge equilibration takes $A_i(d)=\varepsilon_id+\tfrac12\eta_id^2$ with a level $\varepsilon_i$ and a hardness $\eta_i$. We take instead the free energy of an atom with two bands, a lower band that ends at $E_{v,i}$ and an upper band that starts at $E_{c,i}$, with constant densities of states $D_i^{-}$ and $D_i^{+}$. At local level $u$ and electronic temperature $T$ (in energy units), the atom holds
\begin{equation}
\nu_i(u)=D_i^{+}\,T\ln\!\big(1+e^{(u-E_{c,i})/T}\big)-D_i^{-}\,T\ln\!\big(1+e^{(E_{v,i}-u)/T}\big)
\label{eq:nu}
\end{equation}
excess electrons, and $A_i$ is the Legendre transform of the integral of $\nu_i$ (Fig.~\ref{fig:train}a,b, Methods). Minimizing $\Omega_{\mathrm{BFE}}=E_{\mathrm{BFE}}-\mu n$ gives
\begin{equation}
u_i=\mu-\phi_i,\qquad d_i=\nu_i(\mu-\phi_i),\qquad \phi_i=\frac{\partial E_{\mathrm{es}}}{\partial d_i},
\label{eq:level}
\end{equation}
so the occupations of the two bands on atom $i$ depend on the local level $\mu-\phi_i$. The shift $\phi_i$ averages the potential energy of an electron over the atom's own Gaussian charge, with the barrier included and the gate as zero. For $\varphi$ in equation~(\ref{eq:hn}), we average without the barrier over a \SI{1}{\AA} Gaussian and add the core term. Band filling, polarizable atoms and the full electrostatics of the gated film are terms of one variational energy. 

The variational energy requires local band and dipole parameters, which a small equivariant network of only 36,722 parameters predicts from elements and positions alone. These are the midpoint $\varepsilon_i$ of the two band edges, the gap $\Delta_i$ between them, the densities of states $D_i^{\pm}=e^{\pm a_i}/\eta_i$ with a stiffness $\eta_i$ and an asymmetry $a_i$, the vector $\boldsymbol\zeta_i$ that drives the dipole and the dipole stiffness $\mathbf K_i$. The Gaussian width is learned separately for each element. Because states at a band edge extend over neighbouring atoms, we average the local edges $\varepsilon_i\pm\tfrac12\Delta_i$ over neighbours within \SI{10}{\AA}, with weights that depend on the density of states (Methods). Whatever values the network returns, four theorems follow from the form of the energy.

The first theorem is that every geometry has a single electronic state. At positive electronic temperature the energy is strictly convex and grows without bound for large charges or dipoles, so there is exactly one solution at each $\mu$ and at each $n$, and the electronic response is single-valued and monotonic. From a cold start, with every level midway between the band edges and all dipoles zero, damped Newton iteration converged in all 318 calculations on the 53 validation films at three electron numbers and three chemical potentials. Median iteration counts ranged from 4 to 7 across materials, compared with typically two steps in dynamics (Methods, Supplementary Table~\ref{stab:solve}). The second theorem is that the plateau is flat, because this response becomes exponentially small when all local levels lie deep inside their gaps. The differential capacitance at fixed atoms obeys $\mathrm dn/\mathrm d\mu\le\sum_i\nu_i'(u_i)$, so if every level lies at least $\delta$ inside its gap, the capacitance is bounded by $e^{-\delta/T}\sum_i(D_i^{+}+D_i^{-})$. The electrostatics can only lower the capacitance further, as a capacitor in series. The network learns whether a film has a plateau, where it lies and how wide it is.

The third theorem is that charge equilibration is a limit of BFE. When the two edges coincide and the densities of states are equal, the plateau disappears and equation~(\ref{eq:nu}) reduces to $\nu_i(u)=(u-\chi_i)/\eta_i$ at any temperature, with $\chi_i$ the common edge, the negative of the electronegativity. BFE then recovers charge equilibration with atomic dipoles exactly. Without dipoles the quadratic energy has the same form as that of a Gaussian-charge electrode with a Thomas--Fermi term\cite{siepmann1995,scalfi2020}. The fourth theorem is that the forces are conservative with or without a gap, because the electronic solution is stationary. At fixed $n$ the constrained energy is stationary in the charge and dipole variables, as is the grand potential at fixed $\mu$. The BFE force $\mathbf F$ is therefore the negative position gradient of $E_{\mathrm{BFE}}$ at fixed equilibrium charges and dipoles and requires one backward pass. It agrees with finite differences in a gap, at its edge and in a band (Supplementary Table~\ref{stab:fd}). The excess electron number is $n=-\partial\Omega/\partial\mu$, and forces and charge obey the Maxwell relation\cite{pope2026} $\partial\mathbf F/\partial\mu=\nabla_{\mathbf x}n$.

\subsection*{DFT confirms the predicted charging curves and dielectric response}
The capacitance bound explains why a plateau is flat, but its position and width depend on the learned band edges. Of our three materials, TiO$_2$ under water tests them most severely. The 352 films of this data set cover eight facets of anatase and rutile, dry and under polar water layers, with 72 to 327 atoms per cell. Their Kohn--Sham gaps run from zero to \SI{2.8}{eV}, and the chemical potentials of the neutral films spread over \SI{6.1}{eV}, compared with \SI{0.4}{eV} in WSe$_2$ and \SI{0.6}{eV} in Bi$_2$Te$_3$. Charging changes the forces by a root mean square of \SI{109}{meV\,\AA$^{-1}$}, 27 times as much as in WSe$_2$ (Supplementary Table~\ref{tab:data}). BFE learned from 316 of these films. Of the 36 films kept for validation, 31 combine facet, termination and thickness as no training film does.

We let BFE predict the charging curve of one of the other five, W112, and then calculated four charge states along it with DFT (Fig.~\ref{fig:plateau}a). At $-0.08$, $-0.03$, $+0.03$ and $+0.08$ electrons the predicted chemical potentials are off by 44, 63, $-62$ and \SI{$-40$}{meV}. Between $n=-0.03$ and $+0.03$ electrons BFE predicts a rise in chemical potential of \SI{2.41}{eV}, and DFT gives \SI{2.53}{eV}, slightly more than the neutral film's Kohn--Sham gap of \SI{2.14}{eV}. The least-squares line through the three known charge states is off by 0.5 to \SI{1.0}{eV} at the same points. The largest BFE error at the four new points is \SI{0.063}{eV}. No quadratic charging energy can reduce the largest error below \SI{0.451}{eV}, even when fitted directly to these four DFT values (Supplementary Note~1). All four new charge states lie closer to neutrality than any charged self-consistent calculation in the training data, each of which holds at least 0.096 excess electrons or holes. The network learns the band edges from those charged states and the neutral bands, and the form of the energy determines the plateau between the edges.

As $\mu$ rises from $-5.2$ to \SI{$-4.0$}{eV} inside the gap, BFE predicts an uptake of $1.7\times10^{-7}$ electrons. The differential capacitance remains below $10^{-5}$ electrons per eV, more than four orders of magnitude below the value of 0.11 outside the plateau. As the chemical potential approaches the midpoint of the gap, the excess charge falls by a factor of 2.7 for each interval of $T=\SI{0.02}{eV}$, and the solver resolves this decay down to $10^{-20}$ electrons (Supplementary Fig.~\ref{sfig:solve}a).

BFE also predicts charging far beyond the electron numbers it was trained on. Every WSe$_2$ film in the training data has three self-consistent DFT charge states, at 0 and $\pm0.15$ excess electrons. The 13 validation films include strained, corrugated and stretched layers, frames from dynamics, two bilayers and a film with a missing Se atom. For each of them we recorded the BFE predictions at eight further electron numbers between $-0.45$ and $+0.30$ and then calculated all 104 states with DFT (Fig.~\ref{fig:plateau}c,d, Supplementary Table~\ref{stab:wide}). At the training charges BFE has a mean absolute error in $\mu$ of \SI{9}{meV} over these films, with a median of \SI{4}{meV}. At the four electron numbers beyond the training range, where the charge reaches three times its largest value in training, the mean is \SI{11}{meV} and the median \SI{6}{meV}. The largest errors, up to \SI{69}{meV}, occur in the film with the missing atom and in one bilayer, which also have the largest single errors at the training charges. Charging beyond the training range changes the forces by \SI{9.7}{meV\,\AA$^{-1}$}, and BFE gives this change with an error of \SI{4.4}{meV\,\AA$^{-1}$}.

A quadratic model cannot follow the charge this far because it has a single slope. We trained a quadratic control for WSe$_2$, charge equilibration with atomic dipoles and a bond term between the charges, on the same films (Supplementary Table~\ref{stab:quad}). At the training charges it is nearly as accurate as BFE, with a mean absolute error in $\mu$ of 11 against \SI{9}{meV}. Beyond them its error grows to \SI{209}{meV}, 18 times that of BFE, and reaches \SI{0.76}{eV} at $-0.45$ electrons in film W015. The DFT curves show why. The chemical potential rises by \SI{11.5}{eV} per electron within the training range, averaged over the 13 films, where the gap adds to the electrostatic rise, and by \SI{10.2}{eV} per electron beyond it. BFE gives 11.5 and \SI{10.2}{eV}. At the electronic temperature of these calculations, \SI{0.136}{eV}, the gap leaves no flat plateau and instead steepens the curve around neutrality. A quadratic model carries this contribution of the gap to every further electron. A straight line through each film's own three DFT values misses the outer states by \SI{206}{meV} on average, and even the best straight line for each film leaves \SI{35}{meV}, a floor that BFE beats in 11 of the 13 films.

The DFT curves themselves have the form that BFE assumes. We fitted the eleven DFT values of each film with a single level of two bands, separated by the Kohn--Sham gap of the neutral film, in series with a constant capacitance (Methods). With four free parameters this form reproduces every monolayer to within \SI{0.36}{meV} and the two bilayers to within \SI{2.0}{meV} (root mean square). A cubic polynomial with the same number of parameters leaves a root-mean-square residual of \SI{42}{meV} over the 13 films, and the same form without a gap \SI{76}{meV}. One law of band filling thus describes the DFT charging curves of all 13 films, from strained monolayers to bilayers.

\begin{figure}[!tb]\centering
\includegraphics[width=\textwidth]{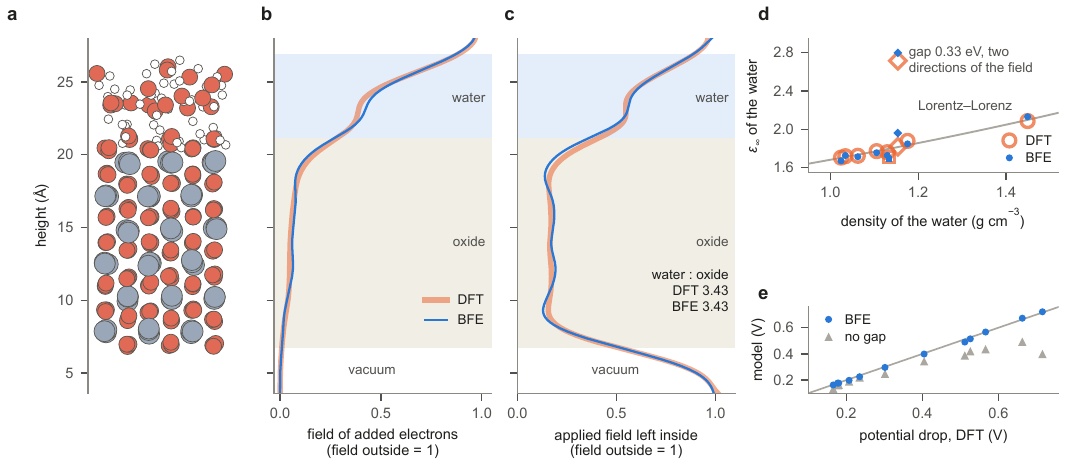}
\caption{\textbf{The dielectric response of oxide and water, predicted and confirmed.} \textbf{a}, Film G167, rutile (100) under water, held out from training. \textbf{b}, Field that added electrons leave at each height of this film, from its two charged states in DFT and from BFE. \textbf{c}, Field remaining at each height of the neutral film under a uniform applied field of \SI{0.05}{eV\,\AA$^{-1}$}. The prediction of BFE was recorded before the DFT calculation. Shading in b and c marks the oxide and water. \textbf{d}, Electronic dielectric constant $\varepsilon_\infty$ of the water in seven films against its density. Line, Lorentz--Lorenz relation with the mean constant of the DFT values. Squares, film F144, kept out of this mean. Diamonds, film K132 with a gap of \SI{0.33}{eV} in the two directions of the field. \textbf{e}, Potential drop across twelve neutral films in the same field, from BFE and from a quadratic control whose atoms have no gap. The diagonal marks exact agreement.}
\label{fig:diel}
\end{figure}
Inside a gap almost no charge moves, yet the atomic dipoles still polarize and screen an electric field. Their stiffness depends on the local environment, and the same electrostatic functional couples the dipoles and charges throughout the film. For film G167, rutile (100) under water, BFE predicted that an external field would remain 3.43 times stronger in the water than in the oxide, with no dielectric constant and no boundary between the media as input. DFT, run afterwards, gave 3.43 (Fig.~\ref{fig:diel}a,c).

The contrast between the two media is also apparent in the field produced by added electrons. In the same film this field falls in the water to 0.46 of its value outside the film (DFT 0.43) and in the oxide to 0.06 (0.05) (Fig.~\ref{fig:diel}b). Over all 36 unseen films the field of an added electron has a median root-mean-square error of $1.9\%$ of the field outside and a correlation with DFT of at least 0.991.

The training data include the response to added charge but contain no applied external field. To test whether the learned screening transfers to this new perturbation, we recorded the BFE predictions and then performed DFT calculations on twelve neutral films in fields of $\pm\SI{0.05}{eV\,\AA$^{-1}$}$. The films cover six facets of anatase and rutile, dry and hydrated, and carry up to \SI{20.5}{\AA} of water. The local field\cite{giustino2005} at each height has a root-mean-square error of 1.6--2.8\% of the applied field. The potential drop across a whole film, from its lowest to its highest atom, differs from DFT by 1.9\% on average and by at most 4.3\% (Fig.~\ref{fig:diel}e, Supplementary Table~\ref{stab:drop}).

In seven of these films the water is 6.9 to \SI{20.5}{\AA} thick, enough to determine its own dielectric constant. BFE gives values from 1.67 to 2.13 where DFT has 1.70 to 2.09, with a mean absolute error of 1.4\% and a maximum of 2.2\% (Fig.~\ref{fig:diel}d, Supplementary Table~\ref{stab:diel}). The two thickest layers, 19.5 and 20.5~\AA, belong to films that BFE had never seen. It predicted 1.85 and 1.75 for them, and DFT gave 1.88 and 1.77. The mean absolute error over the three unseen films is 1.5\%.

These predictions contain a physical law that the network was never given. In DFT the dielectric constant of the water rises with its density $\rho$ and obeys the Lorentz--Lorenz relation\cite{born1999}, $(\varepsilon_\infty-1)/(\varepsilon_\infty+2)=K\rho$, to within 2.4\% with a single constant $K=0.185$~cm$^3$\,g$^{-1}$. The BFE predictions follow the same relation to within 3.1\% with $K=0.182$~cm$^3$\,g$^{-1}$, a constant that agrees with that of DFT to within 1.4\%. The \SI{7}{\AA} layer of a further film, F144, lies below the DFT line by 4.6\% in DFT and by 6.2\% in BFE. A constant fitted to the six films between 1.02 and \SI{1.18}{g\,cm$^{-3}$} gives the DFT value of the seventh, compressed to \SI{1.45}{g\,cm$^{-3}$}, to 0.7\%, whereas a dielectric constant that grows linearly with density misses it by 3.7\%.

BFE learned from the response to added charge how easily each atom polarizes, and its electrostatic functional couples the induced dipoles to one another, which is the local-field effect that the relation describes. The polarizability that follows for a single water molecule is \SI{1.36}{\AA$^3$}. It stays within 7\% of this mean over the seven films while the density varies by 41\%, and by itself it implies $K=0.191$~cm$^3$\,g$^{-1}$.

BFE also predicted what happens when the field moves charge. A further film, K132, has a Kohn--Sham gap of only \SI{0.33}{eV}, comparable to the potential drop of \SI{0.35}{V} across it. BFE predicted that a field in one direction would transfer 0.016 electrons from a molecule at the outer edge of the water to the oxide and raise the apparent dielectric constant of the water to 2.80, whereas in the other direction it would remain at 1.96. DFT gave 2.72 and 1.82 (diamonds in Fig.~\ref{fig:diel}d). With the atomic charges held fixed, BFE returns 1.80 in both directions, against 1.81 from the Lorentz--Lorenz relation at this density.

In the oxide only 15 to 23\% of the applied field remains. BFE reproduces this remainder in every film to within 3.1\% of the applied field, which corresponds to a mean error of 6.9\% in the dielectric constant of the oxide, and 4.2\% in the eight unseen films (Supplementary Table~\ref{stab:diel}).

In all twelve films that enter these averages, the applied field changes the BFE atomic charges by less than $10^{-8}$ electrons. The induced atomic dipoles account for essentially all the calculated screening. The distinction matters because unrestricted charge transfer in charge-equilibration models can lead to excessive screening\cite{nistor2009}. A quadratic control, the same network trained on the same films with coincident band edges and equal densities of states on every atom, lets charge flow between atoms and overscreens the water and the oxide of every film. Its mean error is 18\% for the potential drop, 32\% for the dielectric constant of the water and 35\% for that of the oxide, against 1.9\%, 1.4\% and 6.9\% for BFE.

\subsection*{BFE outperforms the best quadratic fits and supplies the energy of charging}
\begin{table}[!tb]\centering\small
\caption{\textbf{Errors of BFE and the quadratic floor} (root mean square over films unless stated, weights of the last epoch). For each film, we obtain the floor by fitting a parabola to that film's own DFT values to minimize the sum of the mean squared errors in $\mu$ and $[E(q)-E(0)]/q$. The joint error is the square root of this sum. Resampling films (surface groups for TiO$_2$/water) gives 95\% intervals of 5--14, 6--21 and 82--\SI{204}{meV} for the mean absolute validation error in $\mu$.}\label{tab:bfe}
\begin{tabular}{@{}lrrrrrr@{}}
\toprule
 & \multicolumn{2}{c}{WSe$_2$} & \multicolumn{2}{c}{Bi$_2$Te$_3$} & \multicolumn{2}{c}{TiO$_2$/water} \\
 & train & valid. & train & valid. & train & valid. \\
Films & 78 & 13 & 95 & 4 & 316 & 36 \\
\midrule
Chemical potential $\mu$, mean absolute error (meV) & 3.92 & 8.93 & 3.02 & 13.4 & 49.1 & 133 \\
\quad median absolute error & 3.19 & 4.44 & 2.57 & 13.6 & 38.0 & 60.3 \\
\quad root mean square & 5.17 & 14.0 & 3.82 & 15.7 & 65.2 & 251 \\
Path-averaged chemical potential $[E(q)-E(0)]/q$ (meV) & 4.88 & 13.0 & 3.50 & 15.2 & 53.3 & 264 \\
Joint error (meV) & 7.11 & 19.1 & 5.18 & 21.8 & 84.2 & 365 \\
Force change $\mathbf F(q)-\mathbf F(0)$ (meV\,\AA$^{-1}$) & 1.55 & 2.52 & 1.07 & 1.03 & 21.1 & 39.1 \\
Potential response per electron, planar average (meV) & 2.49 & 5.21 & 6.39 & 6.34 & 66.9 & 93.0 \\
Potential response per electron, in-plane Fourier components (meV) & 0.18 & 0.18 & 0.36 & 0.33 & 2.89 & 4.44 \\
Half the electron--hole difference, planar average (meV) & 2.30 & 3.84 & 4.00 & 4.20 & 39.7 & 118 \\
Half the electron--hole difference, in-plane Fourier components (meV) & 0.11 & 0.11 & 0.02 & 0.02 & 2.87 & 4.64 \\
Neutral film: electron potential energy in the vacuum against the gate (meV) & 2.41 & 4.02 & 2.77 & 2.45 & 42.4 & 308 \\
Fermi levels from rigid filling at \SI{0.025}{eV} (meV) & 31.2 & 33.3 & 29.5 & 10.9 & 118 & 202 \\
Mulliken shares of the excess charge under rigid filling (relative) & 0.33 & 0.34 & 0.40 & 0.43 & 0.65 & 0.75 \\
\midrule
\multicolumn{7}{@{}l}{\emph{Errors of the best-fit parabola for each film}} \\
Chemical potential $\mu$ (meV) & 18.7 & 18.6 & $<1$ & $<1$ & 239 & 236 \\
Path-averaged chemical potential (meV) & 30.4 & 30.1 & $<1$ & $<1$ & 303 & 301 \\
Joint error (quadratic floor, meV) & 35.7 & 35.4 & $<1$ & $<1$ & 386 & 383 \\
\bottomrule
\end{tabular}

\end{table}
The dielectric tests prescribe the charge, whereas a simulation at fixed potential must predict it. At the DFT chemical potentials of the charged validation films, the median errors in the excess electron number are $0.3\%$ for WSe$_2$, $1.6\%$ for Bi$_2$Te$_3$ and $2.5\%$ for TiO$_2$/water (root mean square $0.9\%$, $1.9\%$ and $11\%$, Fig.~\ref{fig:train}e, Supplementary Table~\ref{stab:nmu}). At the DFT value of $\mu(0)$, a straight line through each TiO$_2$/water film's own charged states gives an electron-number error of 0.037 electrons, compared with 0.011 for BFE.

For each validation film we compared the BFE prediction with a parabola fitted directly to that film's DFT values. BFE falls below the resulting quadratic floor in 38 of the 49 gapped films, 10 of 13 for WSe$_2$ and 28 of 36 for TiO$_2$/water. BFE's median joint error is \SI{9.7}{meV} against a median floor of \SI{29}{meV} for WSe$_2$, and \SI{115}{meV} against \SI{406}{meV} for TiO$_2$/water (Fig.~\ref{fig:train}d). The mean squared joint error is $71\%$ below that of the best parabolas for WSe$_2$ and $9\%$ below it for TiO$_2$/water (Table~\ref{tab:bfe}). Three oxide films account for $79\%$ of BFE's total squared joint error, and without them the mean squared joint error is $79\%$ below that of the best parabolas.

The quadratic floor compares BFE with the best parabola for each film. To isolate the contribution of the band-filling free energy within the same architecture, we retrained the network on the TiO$_2$/water films with the same labels, loss weights, seed and schedule, setting each atom's gap and asymmetry to zero and replacing both averaged edges by their mean. This gives the quadratic control, charge equilibration with atomic dipoles. On unseen films the quadratic control predicts the chemical potential of the neutral film about as accurately as BFE (mean absolute errors in $\mu(0)$ of \SI{168}{meV} against \SI{153}{meV}), but the errors diverge on charging. Its median joint error is \SI{567}{meV}, five times that of BFE (Fig.~\ref{fig:train}d, triangles), and its force change on charging is less accurate in 34 of 36 films. The quadratic control cannot fit even the films it is trained on, where its mean absolute error in $\mu$ is \SI{213}{meV} against \SI{49}{meV} for BFE. Across these films the control's joint error grows by \SI{0.21}{eV} per eV of Kohn--Sham gap (correlation 0.89), close to the slope of the quadratic floor (0.20), whereas BFE shows almost no dependence on gap size ($-0.005$). For gaps above \SI{0.4}{eV}, BFE gives the smaller joint error in all 265 training films and 26 of 28 validation films. The quadratic control remains above the quadratic floor in all 352 films (Supplementary Table~\ref{stab:quadtio}). On the validation films the median floor is 3.5 times the median joint error of BFE. The training data and architecture are the same for both models, so the improvement comes from allowing distinct band edges and densities of states. Supplementary Table~\ref{stab:quad} gives the separate WSe$_2$ comparison and lists the differences in training.

For TiO$_2$/water, the step in $\mu$ at neutrality directly tests how well BFE learns the gap from the structure. In DFT the step follows the neutral Kohn--Sham gap with a correlation of $0.99$. Across the validation films BFE predicts a median step of \SI{1.54}{eV} (DFT \SI{1.71}{eV}), with a median absolute error of \SI{0.12}{eV} (Fig.~\ref{fig:train}c). The learned bands also reproduce the species that carry the added charge under rigid filling, in which the neutral bands stay fixed, with electrons predominantly on Ti ($93\%$, DFT $87\%$) and holes on O ($81\%$, DFT $90\%$).

We used the same BFE architecture, loss weights, training schedule and initialization rule for all three materials. The neutral DFT bands of Bi$_2$Te$_3$ overlap in all four validation films and in 80 of the 95 training films, whereas the WSe$_2$ and TiO$_2$ data include Kohn--Sham gaps up to about \SI{2.8}{eV} (Fig.~\ref{fig:train}c). For gapless Bi$_2$Te$_3$ BFE gives no plateau, recovers $\mathcal R=0.500$ as in charge equilibration and predicts $\mu$ with a mean absolute error of \SI{13}{meV}. For WSe$_2$, the electronic temperature of \SI{0.136}{eV} broadens the charging transition. At \SI{0.025}{eV}, rigid filling of the learned bands reproduces the plateau width from rigid filling of the neutral DFT bands with a median error of \SI{0.03}{eV} (Supplementary Fig.~\ref{sfig:train}). For TiO$_2$/water BFE follows $\mathcal R$ from $0.49$ to $0.70$ with an error of $0.03$ (Fig.~\ref{fig:train}f). For the 36 unseen TiO$_2$/water films the mean absolute error in $\mu$ is \SI{0.13}{eV} and the median \SI{0.06}{eV}, on neutral chemical potentials that spread over \SI{5.4}{eV}. On surfaces absent from training the median film is predicted as accurately as on known ones, with mean absolute errors of 68 and \SI{73}{meV} (Supplementary Note~8).

BFE also carries the whole dependence of the energy on charge. The charging energy is the only term in equation~(\ref{eq:total}) that depends on $n$, and it vanishes for a neutral film, so the short-range network should need no charged films at all. To test this, we trained the short-range network only on neutral TiO$_2$/water films. On charged films this neutral model, with dispersion included, gives force and energy errors of \SI{\FA}{meV\,\AA$^{-1}$} and \SI{\EA}{meV} per atom. Adding the charging energy without changing the network reduces the force error to \SI{\FB}{meV\,\AA$^{-1}$}, close to the neutral-film error of \SI{\FN}{meV\,\AA$^{-1}$}, and reduces the energy error ninefold to \SI{\EB}{meV} per atom. Of the \CTRLN\ films, \BET\ show smaller force errors and \BEE\ smaller energy errors (Fig.~\ref{fig:train}g,h). The charging energy itself has an error of \SI{0.6}{meV} per atom with BFE, compared with 6.6 using a common $\mu$ of \SI{$-5.07$}{eV} for all films and 6.3 using each film's exact DFT $\mu(0)$. The same neutral network therefore gives the short-range energy at every charge, with no further adjustment of its weights. CR-MACE\cite{luo2026} divides its energy in the same way and gives the charging energy to a second network that takes the charge as input, whereas ICTC-VoltH derives the charging energy by minimizing the BFE functional.

Because the charging energy vanishes at neutrality, the interaction of polar layers beyond the short-range cutoff must enter separately. The term $E_{\mathrm{LR}}$ supplies this interaction from the neutral BFE charges and dipoles $\mathbf y^0$, with their Gaussians widened to half the cutoff. Its force requires one additional linear solve (Methods). Latent Ewald summation\cite{cheng2025les,kim2025} learns latent charges for this purpose, whereas here the functional of BFE serves the neutral and the charged film. With all terms in place ICTC-VoltH reaches \SI{1.3}{meV} per atom and \SI{60}{meV\,\AA$^{-1}$} on the 36 validation films in all three charge states, and \SI{54}{meV\,\AA$^{-1}$} on the neutral films (Tables~\ref{tab:full} and~\ref{tab:ablation}). The BFE training labels constrain changes in energy on charging but leave the absolute neutral BFE energy unconstrained. In the training run that included the full BFE energy and used an energy-loss weight of 1, the neutral-film force error reached \SI{298}{meV\,\AA$^{-1}$} (Table~\ref{tab:ablation}).

\begin{table}[!tb]\centering\small
\caption{\textbf{Errors of ICTC-VoltH} over all three charge states (root mean square). The results for TiO$_2$/water use equation~(\ref{eq:total}), whereas those for WSe$_2$ and Bi$_2$Te$_3$ include the full BFE energy from earlier training runs. Excluding the film with a missing Se atom gives a WSe$_2$ validation force error of \SI{9.8}{meV\,\AA$^{-1}$}.}\label{tab:full}
\begin{tabular}{@{}lrrrrrr@{}}
\toprule
 & \multicolumn{2}{c}{WSe$_2$} & \multicolumn{2}{c}{Bi$_2$Te$_3$} & \multicolumn{2}{c}{TiO$_2$/water} \\
 & train & valid. & train & valid. & train & valid. \\
\midrule
Energy (meV per atom) & 0.30 & 0.49 & 4.47 & 0.73 & 1.56 & 1.31 \\
Forces (meV\,\AA$^{-1}$) & 2.43 & 25.8 & 6.89 & 21.4 & 18.2 & 59.9 \\
\bottomrule
\end{tabular}

\end{table}
\begin{table}[!tb]\centering\small
\caption{\textbf{What each term contributes} (TiO$_2$/water, validation films, root mean square). All calculations use the same BFE model and architecture with Hamiltonian features and 1,000 training epochs. The first two rows use the same network trained on neutral films, whereas the last two use networks trained on the average over the three charge states. The energy loss weight is 10 except in the last row, where it is 1. For the first row, both weights give the same neutral-film force error.}\label{tab:ablation}
\begin{tabular}{@{}lrrrr@{}}
\toprule
 & \multicolumn{2}{c}{Energy (meV per atom)} & \multicolumn{2}{c}{Forces (meV\,\AA$^{-1}$)} \\
Added to $E_{\mathrm{SR}}+E_{\mathrm{D3}}$ & neutral & charged & neutral & charged \\
\midrule
Nothing (neutral labels only) & 1.70 & 15.7 & 60.7 & 113 \\
$E^*_{\mathrm{BFE}}(n)-E^*_{\mathrm{BFE}}(0)$, same network & 1.70 & 1.73 & 60.7 & 69.3 \\
$E^*_{\mathrm{BFE}}(n)-E^*_{\mathrm{BFE}}(0)+E_{\mathrm{LR}}$, equation~(\ref{eq:total}) & 1.28 & 1.32 & 54.1 & 62.5 \\
$E^*_{\mathrm{BFE}}(n)$, full energy of BFE & 19.6 & 19.7 & 298 & 300 \\
\bottomrule
\end{tabular}

\end{table}

\subsection*{One equilibrium run predicts how the electrode charges}
\begin{figure}[!tb]\centering
\includegraphics[width=\textwidth]{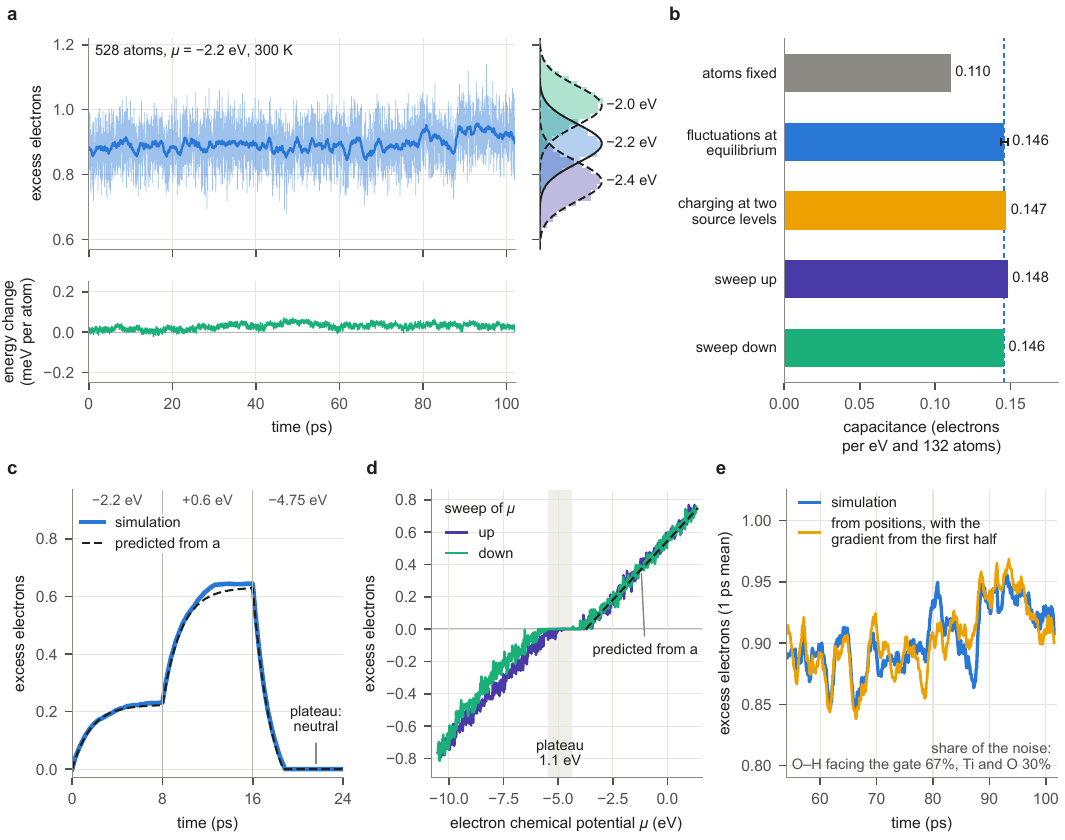}
\caption{\textbf{A TiO$_2$/water electrode at work} (ICTC-VoltH, film W112, \SI{300}{K}). \textbf{a}, Excess electrons on 528 atoms during \SI{102}{ps} at $\mu=\SI{-2.2}{eV}$, with the dark trace showing the running mean over \SI{1}{ps}. The panel also shows the change in conserved energy and the electron-number distributions in this run and two further runs at $-2.4$ and \SI{$-2.0$}{eV}. The solid curve is a normal distribution with the mean and width of the run at \SI{$-2.2$}{eV}. Dashed curves shift this distribution using the capacitance in b without fitting. \textbf{b}, Differential capacitance per 132 atoms with fixed and moving atoms. For moving atoms the estimates come from the fluctuations in a through equation~(\ref{eq:fluct}), the mean electron numbers and film chemical potentials at the two levels of the charging run in c, and the slopes of the electron branch in d. The dashed line marks the value from the fluctuations. \textbf{c}, 132 atoms connected through 70~M$\Omega$ to a source whose electron chemical potential steps from $-2.2$ to $+0.6$ and to \SI{$-4.75$}{eV}. The dashed curve gives equation~(\ref{eq:rc}) with both constants from the run in a. \textbf{d}, Cyclic sweep of $\mu$ through \SI{11.8}{eV} in \SI{30}{ps}. Shading marks the plateau on the falling sweep, where the film holds fewer than 0.005 electrons or holes. The dashed line gives $n=C(\mu-\mu_{\mathrm c})$ with the constants from a. The training films hold up to 0.49 electrons or holes on this area. \textbf{e}, Simulated and reconstructed electron numbers in the second half of the run in a (running means over \SI{1}{ps}). The reconstruction uses the atomic positions and the mean of the charge gradient $\nabla_{\mathbf x}n$ obtained from the covariance of charge and force in the first half.}
\label{fig:dyn}
\end{figure}
With the forces and charge derived from the same energy, we can follow their coupled fluctuations at constant potential. We held a TiO$_2$/water film of 528 atoms at $\mu=\SI{-2.2}{eV}$ and \SI{300}{K} for \SI{102}{ps}, completing 204,000 steps in 19 hours on one consumer GPU (NVIDIA RTX 4090). The cost per step grows slowly with system size. On one NVIDIA A100 GPU a step for \num{2112} atoms takes \SI{0.71}{s}, $3.3$ times the cost for 132 atoms (Supplementary Table~\ref{stab:cost}). In the equilibrium run the conserved energy drifts by \SI{$2\times10^{-4}$}{meV} per atom and picosecond (Fig.~\ref{fig:dyn}a). At fixed $\mu$, the charge fluctuates with the atomic positions around a mean of 0.90 excess electrons, nearly all on Ti, with a standard deviation of 0.06. During these fluctuations, protons move along hydrogen bonds between adsorbed water and surface hydroxyls \num{1,301} times. On five occasions two hydroxyls form a water molecule that splits again within \SI{0.2}{ps}.

The charge fluctuations measure how much atomic motion contributes to the electrode capacitance. At fixed $\mu$ the atomic configurations have Boltzmann weights determined by $\Omega$, and $n=-\partial\Omega/\partial\mu$. Differentiating the equilibrium mean electron number at ionic temperature $T_{\mathrm{ion}}$ gives the constant-potential fluctuation relation\cite{limmer2013,scalfi2020b}
\begin{equation}
C=\frac{\mathrm d\langle n\rangle}{\mathrm d\mu}=\Big\langle\frac{\partial n}{\partial\mu}\Big|_{\mathbf x}\Big\rangle+\frac{\langle n^2\rangle-\langle n\rangle^2}{k_{\mathrm B}T_{\mathrm{ion}}} .
\label{eq:fluct}
\end{equation}

The first term measures the electronic response at fixed atomic positions and the second the contribution of atomic motion. The run gives $0.1105+0.0354=0.146\pm0.002$ electrons per eV and 132 atoms, or 1.8~$\upmu$F\,cm$^{-2}$ against a gate \SI{4}{\AA} above the film. Atomic motion thus raises the capacitance by a third (Fig.~\ref{fig:dyn}b). Combining this capacitance with $\langle n\rangle$ per 132 atoms gives the charging threshold, the chemical potential at which the electron branch extrapolates to zero charge, $\mu_{\mathrm c}=\mu-\langle n\rangle/C=\SI{-3.735\pm0.015}{eV}$.

Using this capacitance and threshold, the equilibrium run predicts 0.779 electrons on the 528 atoms at \SI{$-2.4$}{eV} and 1.012 at \SI{$-2.0$}{eV}. Simulations at these two chemical potentials give $0.773\pm0.003$ and $1.017\pm0.005$, within $1\%$ of the predictions (Fig.~\ref{fig:dyn}a).

The same capacitance and threshold also predict how the charge evolves when the electrode is connected to a source through a resistance. Because the energy is defined for every $n$, the dynamics can run at fixed potential, at fixed charge or along any programme $\mu(t)$ or $n(t)$. In a circuit the charge has an equation of motion of its own, driven by the difference between the chemical potentials of source and film. We connected a cell of a quarter of the size through a resistance to a source, charged it at two levels and then set the source chemical potential inside the gap (Fig.~\ref{fig:dyn}c). Although the chemical potential of the source is fixed at each level, that of the film fluctuates with the atomic positions, with standard deviations of 0.22 and \SI{0.21}{eV} over the last \SI{3}{ps} of the two levels. To predict the time dependence, we approximate the electron branch by a constant capacitance $C$ above a sharp charging threshold $\mu_{\mathrm c}$. For a source at $\mu_{\mathrm s}$ connected through a resistance $R_{\mathrm s}$, the electron number evolves from $n_0$ according to
\begin{equation}
n(t)=\max\!\big\{0,\;n_\infty+(n_0-n_\infty)\,e^{-t/e^2R_{\mathrm s}C}\big\},\qquad n_\infty=C(\mu_{\mathrm s}-\mu_{\mathrm c}),
\label{eq:rc}
\end{equation}
and without a fitted parameter this follows the simulation through all \SI{24}{ps} to within 0.012 electrons (root mean square) over a swing of 0.64. Including the contribution of atomic motion is essential to this agreement. Using the mean fixed-atom capacitance increases the error by a factor of 4.7 and gives 0.53 electrons at the second level instead of 0.64. 

When the source chemical potential lies inside the gap, the sharp-threshold model of equation~(\ref{eq:rc}) predicts complete discharge in finite time (Supplementary Note~7). We tested the predicted discharge time against the finite-temperature simulation. The charge falls below $10^{-3}$ electrons \SI{2.70}{ps} after the switch in the prediction and \SI{2.85}{ps} after it in the simulation. From \SI{2.87}{ps} after the switch, the charge remains below $10^{-4}$ electrons for the remaining \SI{5.1}{ps} of the run. The equilibrium fluctuations at one chemical potential, the mean charges at the two source levels and the slopes of the electron branch in the cyclic sweep described next give the same capacitance, 0.146 to 0.148 electrons per eV and 132 atoms.

The charging plateau predicted at fixed atomic positions persisted during the cyclic sweep at \SI{300}{K} (Fig.~\ref{fig:dyn}d). As $\mu$ fell from $-4.344$ to \SI{$-5.485$}{eV}, an interval of \SI{1.14}{eV}, the film remained within 0.005 electrons of neutrality, and within $10^{-4}$ electrons in 96\% of the recorded steps. The electron branch retraces its path, whereas the hole branch accounts for $98\%$ of the hysteresis loop area. Between $-8$ and \SI{$-7.5$}{eV} the film holds 0.25 holes on the outward sweep, towards lower $\mu$, and 0.36 on the return sweep. This hysteresis accompanies a reorientation of the O--H groups facing the gate. In the field of the holes their summed projection on the surface normal rises from 2.4 to \SI{6.2}{\AA}. One molecule flips at \SI{21.5}{ps} and keeps its new orientation until the cycle ends.

We next examined how the motion of O--H groups facing the gate contributes to equilibrium charge fluctuations. Integration by parts gives the mean charge gradient for every atom from the covariance of charge and force, $\langle\nabla_{\mathbf x}n\rangle=-\langle\delta n\,\delta\mathbf F\rangle/k_{\mathrm B}T_{\mathrm{ion}}$, without another call to the model. Here $\delta$ denotes a deviation from the mean and the fixed centre of mass is projected out (Supplementary Note~7). The gradient estimated from the first half of the equilibrium run reconstructs the charge fluctuations from atomic positions in the second half, with a correlation of 0.88 over 9,691 frames (Fig.~\ref{fig:dyn}e). The reconstruction attributes $67\%$ of the charge variance to displacements of the hydrogen atoms in O--H groups facing the gate and $30\%$ to the Ti and O framework. In a separate simulation without a thermostat, the O--H stretching region contains $21\%$ of the spectral power of the hydrogen motion but only $0.2\%$ of the charge noise (Supplementary Fig.~\ref{sfig:spec}). Of the charge noise, $98.5\%$ lies below 1,200~cm$^{-1}$, a range that includes libration of the O--H groups.

\subsection*{All seven comparison frameworks miss the predicted charging plateau}
\begin{figure}[!tb]\centering
\includegraphics[width=\textwidth]{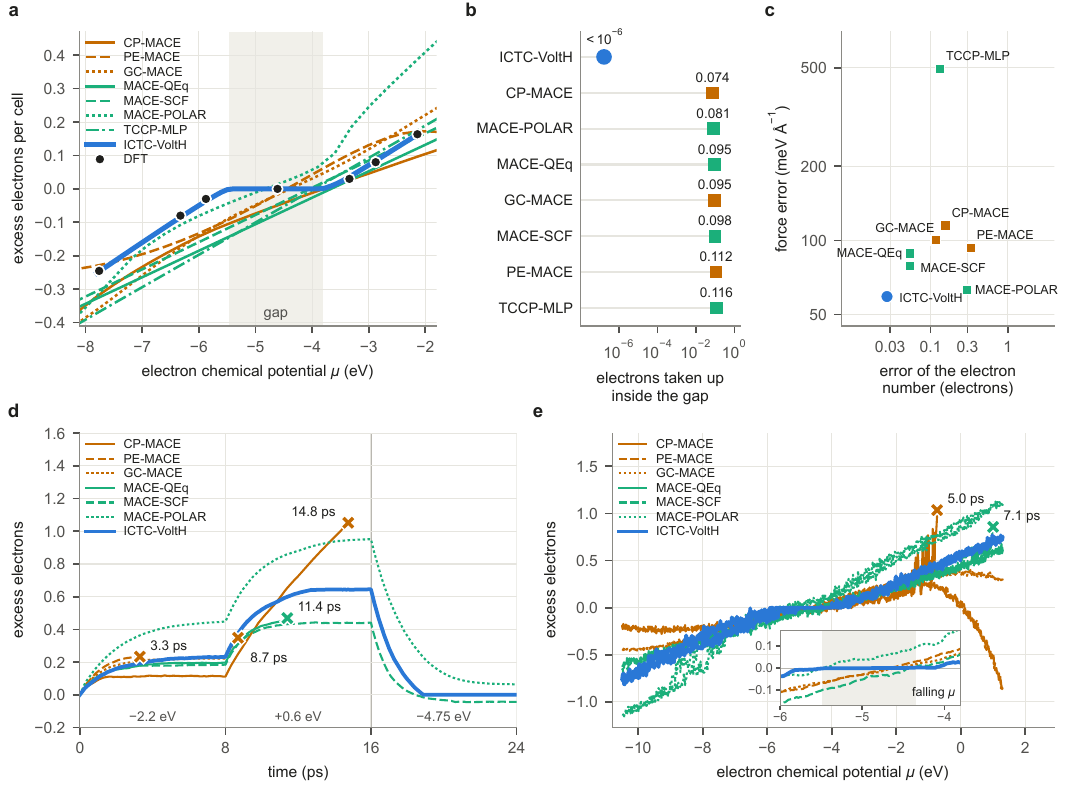}
\caption{\textbf{Published frameworks trained on the same 316 TiO$_2$/water films.} Orange denotes networks that take the electron number or chemical potential as input and green denotes models that treat charges as variables. \textbf{a}, Charging curve of film W112 with fixed atoms, and the seven DFT states of Fig.~\ref{fig:plateau}a. \textbf{b}, Electrons taken up between $\mu=-5.2$ and \SI{$-4.0$}{eV}, inside the gap. \textbf{c}, Root-mean-square errors at the DFT chemical potentials of the 36 validation films, calculated for force components in all three charge states and for electron number in the charged states. \textbf{d}, \textbf{e}, The charging run and the sweep of Fig.~\ref{fig:dyn}c,d with the same start, random numbers and programme. Crosses mark the first occurrence of a force above \SI{50}{eV\,\AA$^{-1}$}, a temperature above \SI{1000}{K}, an inaccessible chemical potential (CP-MACE) or an inaccessible electron number (PE-MACE and GC-MACE). TCCP-MLP ends within \SI{0.02}{ps} and is not drawn. The inset in e shows running means over \SI{0.28}{ps} as $\mu$ falls across the gap. Shading marks the ICTC-VoltH plateau determined from the unsmoothed charges. The MACE-QEq and CP-MACE runs ended before reaching this interval.}
\label{fig:others}
\end{figure}
We trained seven other frameworks from random weights on the same three charge states of the same 316 films as BFE, so every model faces the same eight facets and the same \SI{6.1}{eV} spread of neutral chemical potentials. Each used its own training loss (Methods). BFE also used the neutral bands, electrostatic potentials and atomic populations. CP-MACE\cite{wang2025cp} takes the electron number as input. For PE-MACE\cite{zhou2026pe} and GC-MACE\cite{pope2026} we supplied the chemical potential and obtained the electron number by differentiating the grand potential. GC-MACE also includes this derivative in its training loss. For MACE-QEq, MACE-SCF\cite{baldwin2026}, MACE-POLAR\cite{batatia2026polar} and TCCP-MLP\cite{song2026}, we included the compensating gate of the DFT calculations.

At fixed atomic positions none of the seven frameworks reproduces the plateau of W112 (Fig.~\ref{fig:others}a,b). As $\mu$ rises from $-5.2$ to \SI{$-4.0$}{eV} inside the gap, the seven frameworks predict an uptake of 0.074 to 0.116 electrons, approximately 440,000 to 690,000 times the BFE prediction of $1.7\times10^{-7}$ electrons. At the four additional DFT chemical potentials obtained after training, the electron-number error is 0.0055 for BFE and 0.070 to 0.121 for the other frameworks. Across the validation set, we also tested whether each model preserves neutrality at the DFT chemical potential of the neutral film. BFE does so to within 0.001 electrons in 23 of the 36 unseen films, compared with two cases in 252 predictions by the seven other frameworks combined.

MACE-QEq and the default linear charge update of MACE-SCF give straight charging curves at fixed geometry. The other five formulations allow nonlinear charging. TCCP-MLP gives a nearly linear response on W112, and the curvature of the other four models does not reproduce the two charging thresholds. In 21 of the 36 films, PE-MACE predicts negative differential capacitance over part of the interval between the DFT chemical potentials. For both PE-MACE and GC-MACE we obtained forces and charge from a single grand potential. This consistency does not by itself produce a plateau, since the two models take up 0.112 and 0.095 electrons inside the gap.

The quadratic floor tests whether the nonlinear response also reduces the joint error across films. BFE falls below this floor in 28 of the 36 unseen films, whereas CP-MACE, MACE-QEq, MACE-SCF, MACE-POLAR and TCCP-MLP do so in none. GC-MACE falls below it in one of the 22 films for which it gives a chemical potential at all three charge states. The best of the five, MACE-QEq, has a median joint error of \SI{643}{meV} against the \SI{115}{meV} of BFE. The curvature ratio $\mathcal R$ distinguishes two models with linear charging curves. MACE-QEq gives 0.500 in every film, as required for a quadratic energy. In MACE-SCF the chemical potential is an input to the charge update and need not equal the energy derivative. Its curvature ratio lies below $\tfrac12$ in all 36 films, with a median of 0.36. Across these 36 films the median ratio is 0.62 in DFT and 0.61 in BFE. The nonlinear charge update of MACE-POLAR also gives 0.61, yet the model takes up 0.08 electrons inside the gap. Agreement in the curvature ratio alone therefore does not locate the band edges.

At prescribed potential, ICTC-VoltH also gives the lowest errors in forces, grand potential and electron number (Fig.~\ref{fig:others}c, Supplementary Table~\ref{stab:others}). It gives the most accurate forces in 25 of the 36 unseen films, with an overall error of \SI{59}{meV\,\AA$^{-1}$} against 63 or more for the other frameworks. The grand-potential error is \SI{1.3}{meV} per atom against 1.8 or more, and the electron-number error on charged films is 0.027 against 0.054 or more. The force ranking of MACE-POLAR and ICTC-VoltH reverses when the prescribed variable changes. At fixed charge MACE-POLAR gives the smaller force error, 48 against \SI{60}{meV\,\AA$^{-1}$}, whereas at fixed potential, the condition of an electrode, ICTC-VoltH gives the smaller error, 59 against 63, and an electron-number error eleven times smaller. At fixed charge the mean absolute error in chemical potential is \SI{0.13}{eV} (median 0.06) for ICTC-VoltH and at least \SI{0.34}{eV} (median 0.27) for the others.

After including the chemical-potential output layer in the CP-MACE optimizer and adding a second training stage (Methods), we obtained a mean absolute error in $\mu$ of \SI{0.011}{eV} on the 316 training films and \SI{0.77}{eV} on the 36 validation films (Supplementary Table~\ref{stab:othertrain}). CP-MACE and MACE-SCF also differ from BFE in how they obtain $\mu$. BFE takes the derivative of the energy, whereas CP-MACE predicts the chemical potential as a separate output and MACE-SCF uses it as an input to the charge update. On W112 their chemical potentials differ from the energy derivative by up to 2.6 and \SI{1.8}{eV}, respectively. A published MACE-SCF model of vacancies in quartz shows the same mismatch\cite{geng2026}. CP-MACE also supplies every atom with the total electron number of the cell. At the same chemical potential, quadrupling the cell area leaves its predicted excess electron number unchanged, whereas BFE and the other six frameworks predict four times as many electrons. In molecular potentials that give every atom the total charge, a related error grows linearly with the number of molecules\cite{geng2026}.

We repeated both driving programmes with each framework using the same initial positions, velocities and random numbers (Fig.~\ref{fig:others}d,e). The first programme charges and discharges the film through a resistance, with the charge integrators described in Methods, and the second sweeps $\mu$ through \SI{11.8}{eV}. At the second level of the charging run ICTC-VoltH reaches 0.64 electrons, and self-consistent DFT gives 0.61 for the same frame at the chemical potential of the film (Supplementary Table~\ref{stab:frames}). The PE-MACE run ended after \SI{3.3}{ps} when the circuit required more than the maximum electron number predicted for that configuration, about 0.25 electrons. The GC-MACE run ended for the same reason after \SI{8.7}{ps}, at a predicted maximum of 0.35 electrons. MACE-QEq becomes unstable at \SI{11.4}{ps} with 0.47 electrons, within the training range. CP-MACE exceeds 1.05 electrons and the film disintegrates after \SI{14.8}{ps}.

The sweep through both charging branches exposes the reversal of the PE-MACE charge response above \SI{$-1.6$}{eV}. As $\mu$ rises, the film loses electrons until at \SI{$+1.3$}{eV} it holds 0.84 holes, whereas ICTC-VoltH gives 0.76 electrons. GC-MACE reverses as well, with a maximum of 0.42 electrons near \SI{$-0.2$}{eV} and 0.30 at the top of the sweep. CP-MACE switches between solutions twice, producing jumps of 0.33 and 0.26 electrons between successive steps. After \SI{5.0}{ps} no solution for the imposed chemical potential was found between $-2.5$ and 2.5 excess electrons. MACE-SCF and MACE-POLAR complete both programmes but differ in the charge they predict. MACE-SCF gives a metallic response as $\mu$ crosses the gap, reaches 0.44 electrons at the second source level and retains 0.04 holes when the source chemical potential enters the gap. MACE-POLAR reaches 0.95 electrons at the second level, $48\%$ more than ICTC-VoltH, and retains 0.06 electrons after discharge. ICTC-VoltH completes both programmes with its conserved energy within \SI{0.12}{meV} per atom of its initial value and returns the film to neutrality.

Four of the comparison trajectories reached the \SI{1.14}{eV} interval of the ICTC-VoltH plateau on the falling sweep (Fig.~\ref{fig:others}e, inset). The electron number varied by 0.15 electrons in MACE-SCF, 0.14 in MACE-POLAR, 0.12 in PE-MACE and 0.11 in GC-MACE. In ICTC-VoltH it stayed within 0.005 electrons of zero, with a standard deviation of only $4\times10^{-4}$ electrons, over 60 times smaller than in any of the four.

\subsection*{Shifts of the uncharged band edges account for the charging hysteresis}
\begin{figure}[!tbp]\centering
\includegraphics[width=.96\textwidth]{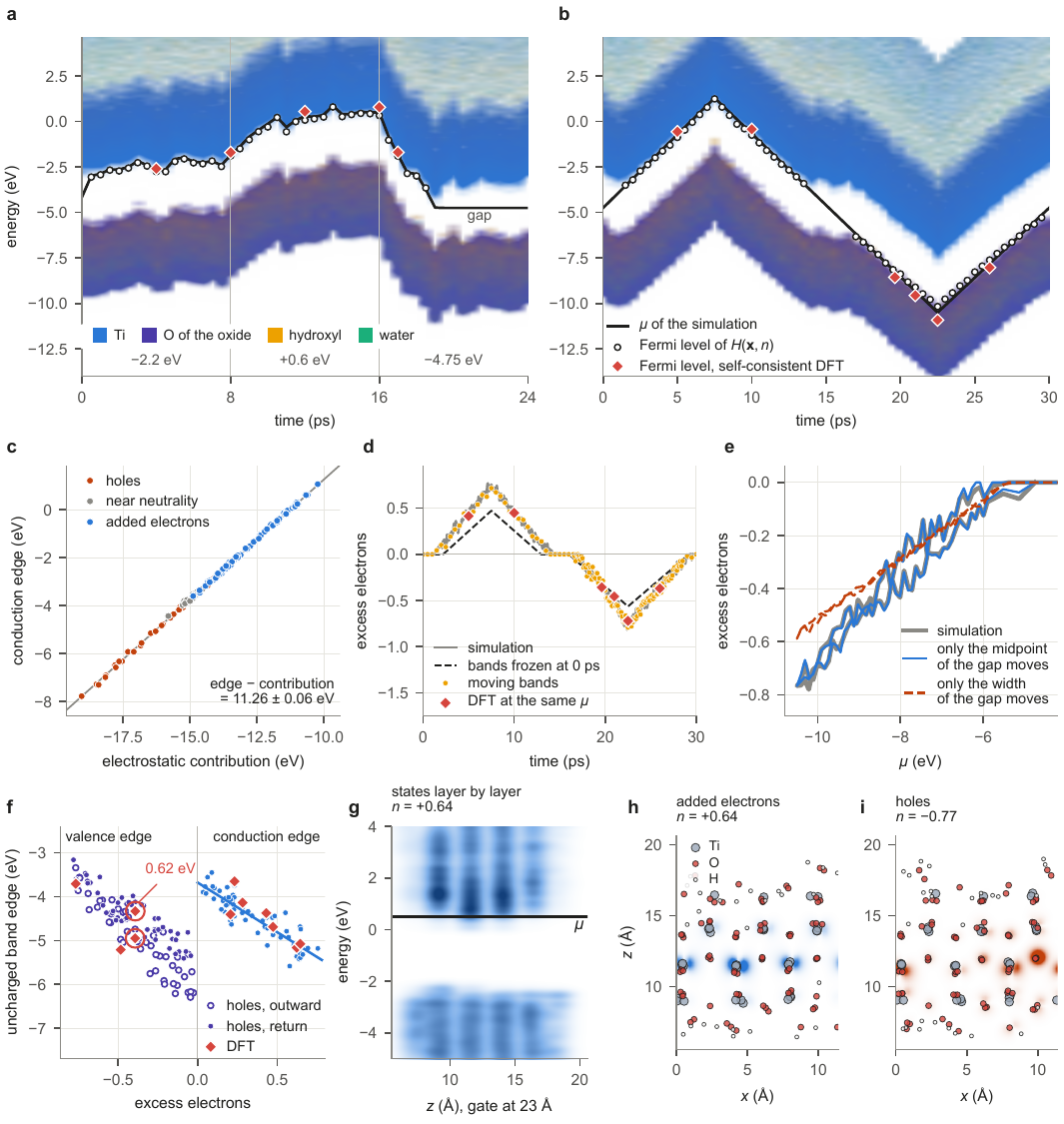}
\caption{\textbf{The electronic structure of a working electrode.} We reconstructed the Hamiltonians of saved frames using equation~(\ref{eq:hn}) and solved them without DFT. \textbf{a}, \textbf{b}, Density of states of the film during the charging run and the sweep of Fig.~\ref{fig:dyn}c,d, coloured by the atoms that carry it (energies relative to the electrostatic potential energy of an electron at the gate, one frame every \SI{0.5}{ps}). Black shows $\mu$ in the simulation and circles mark the Fermi level of the Hamiltonian at the simulated electron number for frames with more than 0.02 excess electrons or holes. The three levels marked in a are the source chemical potentials. Red diamonds in a, b, d and f denote self-consistent DFT calculations of the same frames. \textbf{c}, Conduction edge of the 110 frames against the electrostatic contribution to its energy, with a line of slope one. Grey points mark frames with at most 0.02 excess electrons or holes. \textbf{d}, Simulated electron number during the sweep and reconstructions from equation~(\ref{eq:rebuild}) using either the uncharged band edges of each frame or those of the first frame. Diamonds give the DFT electron number at the simulated $\mu$. \textbf{e}, Simulated hole branch and reconstructions from equation~(\ref{eq:rebuild}) allowing either the midpoint or the width of the gap to follow the atoms (133 frames across the full sweep). \textbf{f}, Band edges after removal of the added charge, showing the conduction edge for frames that held electrons and the valence edge for frames that held holes (the latter every \SI{0.125}{ps} between 16.5 and \SI{28.5}{ps} of the sweep). At fixed atomic positions these edges would trace horizontal lines. The blue line is a fit to the conduction edge. Red rings mark the pair of frames with nearly equal hole numbers. \textbf{g}, Density of states against height at \SI{16}{ps} of a. \textbf{h}, \textbf{i}, Where the added electrons sit in this frame, and the holes at \SI{22.5}{ps} of b (side view, summed along $y$).}
\label{fig:bands}
\end{figure}
After the simulations we reconstructed and diagonalized the Hamiltonians of 182 configurations at their instantaneous charges. We sampled 110 frames at intervals of \SI{0.5}{ps} across the charging run and the \SI{11.8}{eV} sweep (Fig.~\ref{fig:bands}a,b), with 72 additional frames on the hole branch. We then performed self-consistent DFT calculations on thirteen selected configurations, eleven of them charged (Supplementary Table~\ref{stab:frames}).

The reconstructed spectra give the band diagram of the oxide film throughout both runs. A gap of \SI{$2.49\pm0.10$}{eV} separates the oxygen $2p$ states from the titanium $3d$ states. When the film carries charge, the Fermi level follows a band edge and both bands shift with it. Across the plateau, $\mu$ moves through the gap without a corresponding shift of the bands. Filling the \num{1942} orbitals of the cell with the electrons of the neutral film plus the $n$ of the simulation gives a Fermi level within \SI{0.15}{eV} (root mean square) of $\mu$ from BFE across \SI{11.8}{eV} in the 88 frames with $|n|>0.02$. In all 20 regularly sampled frames with $|n|<0.001$, the simulation chemical potential lies inside the reconstructed Hamiltonian gap. The two-band occupations and the full orbital spectrum therefore give closely agreeing relations between electron number and chemical potential under the same BFE electrostatic potential.

To identify what moves the bands, we decomposed the energy of the normalized conduction-edge state $\psi$ into the contribution from $\varphi$ and the remaining term $\langle\psi|X+v_{\mathrm{barrier}}|\psi\rangle$. Across 110 frames the conduction edge spans \SI{8.84}{eV}. Its electrostatic contribution accounts for 99.9\% of the variance, and the remaining term is \SI{$11.26\pm0.06$}{eV} (Fig.~\ref{fig:bands}c). The electrostatic potential enters the Hamiltonian explicitly through equation~(\ref{eq:hn}). The small variation of the remaining term shows that changes in the local Hamiltonian and the orbital character of the conduction-edge state contribute little to its energy shift. The conduction edge therefore has the form that BFE assumes on every atom, a nearly constant level shifted by the electrostatic potential. Self-consistent DFT, in which neither network takes part, confirms this shift at fixed atomic positions. The conduction edge rises there by \SI{8.3}{eV} per added electron, compared with \SI{8.2}{eV} in the predicted Hamiltonian (Fig.~\ref{fig:plateau}b).

If charging shifts the bands predominantly through the electrostatic potential, the uncharged band edges should allow us to reconstruct the charge. Removing the excess charge from each frame at fixed atomic positions gives the edges $E_{\mathrm c}^0$ and $E_{\mathrm v}^0$, which depend only on the geometry. Using the mean fixed-atom capacitance $C_0=0.1105$ electrons per eV from the equilibrium run at \SI{$-2.2$}{eV}, we let electron and hole charging begin at their respective band edges,
\begin{equation}
n=C_0\big(\max\{0,\mu-E_{\mathrm c}^0\}-\max\{0,E_{\mathrm v}^0-\mu\}\big).
\label{eq:rebuild}
\end{equation}

Without fitted parameters, this expression reconstructs the electron number with a root-mean-square error of 0.015 electrons over the sweep (133 frames, Fig.~\ref{fig:bands}d) and 0.014 over the charging run. Holding the band edges at their first-frame values increases the errors by factors of 8.5 and 12, respectively. The same capacitance also relates the band edges to the DFT charging energy. Using the uncharged DFT edge $E^0$ of each frame, the conduction edge for electrons and the valence edge for holes, $E(n)-E(0)=nE^0+n^2/2C_0$ reproduces charging energies up to \SI{5.6}{eV} with an error of \SI{44}{meV} across the eleven charged frames. Using the edges of a single uncharged frame from the same run increases the error to \SI{0.80}{eV} (Supplementary Fig.~\ref{sfig:frames}d). The fixed-atom differential capacitance of these frames in DFT, $0.113\pm0.004$ electrons per eV, agrees with the value used in the reconstruction.

The same reconstruction shows which changes in the uncharged band edges account for the hysteresis. Atomic motion can shift the midpoint of the gap, $\tfrac12(E_{\mathrm c}^0+E_{\mathrm v}^0)$, or change its width. During the sweep the midpoint spans \SI{4.0}{eV} and the width spans \SI{1.1}{eV}, whereas the gap of the film at its instantaneous charge remains at \SI{$2.49\pm0.10$}{eV}. We repeated the reconstruction with equation~(\ref{eq:rebuild}), holding either the width or the midpoint at its first-frame value (Fig.~\ref{fig:bands}e). Allowing only the midpoint to move reproduces the sweep to 0.014 electrons and the hole-branch hysteresis loop area to within 0.5\%, giving \SI{0.373}{eV} against \SI{0.372}{eV} for the same simulation frames. Moving the width alone, like freezing both edges, leaves an error of 0.12 electrons and a loop of \SI{0.002}{eV}. In equation~(\ref{eq:rebuild}) the uncharged gap gives the plateau width at each fixed geometry. The difference between the outward and return branches is reproduced almost entirely by shifts of its midpoint.

The uncharged edges move in opposite directions on the two branches (Fig.~\ref{fig:bands}f). The conduction edge falls from \SI{$-3.7$}{eV} in the limit of small charge to \SI{$-5.1$}{eV} at 0.64 electrons and returns to \SI{$-3.7$}{eV} after discharge. The valence edge rises from \SI{$-5.9$}{eV} at the onset of hole charging to \SI{$-3.7$}{eV} near the turning point. Along the electron branch the Fermi level rises relative to $E_{\mathrm c}^0$ by \SI{8.64}{eV} per electron while $E_{\mathrm c}^0$ falls by \SI{$2.26\pm0.14$}{eV} per electron. This downward shift of the edge multiplies the capacitance by $8.64/(8.64-2.26)=1.35\pm0.03$, in agreement with the factor of 1.32 from equilibrium charge fluctuations and $1.4\pm0.2$ from the seven DFT frames with added electrons. On the hole branch, both uncharged edges lie \SI{$0.5\pm0.1$}{eV} higher on the return sweep than on the outward sweep at equal charge. This shift accompanies the reorientation of the water layer. At 0.2 to 0.5 holes, the summed projection of the O--H groups towards the gate is \SI{5.8}{\AA} on return compared with \SI{4.1}{\AA} on the outward sweep. With its band edges higher, the film holds more holes at the same chemical potential.

DFT confirms this upward shift. A pair of frames with nearly equal hole numbers isolates the movement of the valence edge between the two directions of the sweep. At 0.393 holes on the outward sweep and 0.392 on return, the Hamiltonians place the uncharged valence edge \SI{0.622}{eV} higher on return. Subsequent self-consistent DFT calculations of the same frames give a shift of \SI{0.620}{eV} (Fig.~\ref{fig:bands}f). The full set of thirteen DFT frames tests the predicted levels over a wider range of charge, including three frames with charge densities up to 56\% above the training maximum. Across the eleven charged frames, the Fermi level of the reconstructed Hamiltonian follows that of DFT over \SI{11.7}{eV} with a correlation of 0.99995 and a root-mean-square error of \SI{0.41}{eV} (Supplementary Fig.~\ref{sfig:frames}a). The uncharged valence and conduction edges span 3.7 and \SI{3.4}{eV}, respectively, and both follow DFT with correlations of 0.999. In the eleven charged frames the gap is \SI{$2.56\pm0.12$}{eV} in DFT and \SI{$2.49\pm0.10$}{eV} in the Hamiltonians of the runs. At the simulated chemical potentials, the DFT electron numbers agree with the trajectories to 0.027 electrons (root mean square) over a range from 0.64 electrons to 0.77 holes (Fig.~\ref{fig:bands}d, Supplementary Table~\ref{stab:frames}). The force error is \SI{57}{meV\,\AA$^{-1}$} on the thirteen frames without their added charge and 74 on the eleven with it (Supplementary Note~9).

The same Hamiltonians also show the states that fill and empty as the edges move. Averaged over frames, 95\% of added electrons occupy Ti states, mostly in the inner layers where the conduction band lies lowest (Fig.~\ref{fig:bands}g,h). Holes occupy predominantly oxide oxygen (84\%) and hydroxyl groups (10\%) (Fig.~\ref{fig:bands}i), while water holds at most 1.2\% of either carrier. DFT gives similar populations, with 96\% of the electrons on Ti and 85\% and 9\% of the holes on oxide oxygen and hydroxyl groups, respectively. The fraction of holes on surface hydroxyl groups varies sharply between configurations. It rises from 5\% at \SI{17.5}{ps} to 68\% at \SI{18}{ps} and falls to 5\% at \SI{18.5}{ps}.

\FloatBarrier
\section*{Discussion}
BFE predicted a charging plateau for a TiO$_2$ film under water, and four additional DFT calculations made after the prediction confirmed it. All seven other frameworks trained on the same films missed this plateau, although five of them allow nonlinear charging and for two we obtained forces and charge from a single grand potential. Even their smallest predicted charge change inside the gap was about 440,000 times that of BFE. At prescribed potential ICTC-VoltH also gave the lowest errors of all eight frameworks in forces, grand potential and electron number. The quadratic control isolates the effect of band filling. With the training labels and network architecture of BFE, forcing the two edges to coincide and the densities of states to be equal increased the median joint error fivefold. The gain therefore comes from filling two distinct bands.

Band filling also holds far from the training charges. For 13 unseen WSe$_2$ films BFE predicted $\mu$ at up to three times the charge per cell of any training film with a mean absolute error of \SI{11}{meV}, where the quadratic control was off by \SI{209}{meV} and even the best straight line for each film by \SI{35}{meV}. The reason lies in the DFT curves themselves. With the gap of each neutral film taken from DFT, two bands in series with a constant capacitance reproduce all eleven points per film with a root-mean-square residual of \SI{0.8}{meV}, against \SI{42}{meV} for a cubic polynomial with the same number of parameters. A network that has learned the two bands of every atom therefore knows the whole charging curve, and DFT at three charge states per film sufficed to learn them. The form is also the same for every electrode. The two bands on an atom can overlap or enclose a gap, coincident edges with equal densities of states recover charge equilibration exactly, and the same equations reproduced the linear charging of gapless Bi$_2$Te$_3$. The electrode needs no prior classification, since the band edges predicted from the elements and positions determine whether a plateau appears and how wide it is.

One charge distribution links all parts of ICTC-VoltH. It is the unique minimum of one free energy, so charge, chemical potential and forces are consistent by construction, which learned charge updates do not guarantee\cite{geng2026}. The charges and dipoles of BFE give the chemical potential, the whole dependence of the energy and forces on charge and the potential that shifts the Hamiltonian, so both other networks can learn from neutral structures alone. In a separate test a short-range network trained only on neutral films described charged films as well. With its weights unchanged, adding the BFE charging energy cut the energy error on charged films ninefold, from 15.7 to \SI{1.73}{meV} per atom. Because this energy vanishes identically at neutrality, it could be added in the same way to other neutral potentials, including foundation models. The Hamiltonian network saw neutral structures only, and yet the predicted conduction edge of the film with the plateau rose by \SI{8.2}{eV} per added electron, against \SI{8.3}{eV} in DFT.

Reconstructed for saved configurations, these Hamiltonians explain the hysteresis in the sweep of $\mu$. BFE has a unique equilibrium charge at a given geometry and chemical potential, so the outward and return branches can differ only through their atomic configurations. In the reconstruction, allowing only the midpoint of the uncharged gap to move reproduced the hole-branch loop area of \SI{0.372}{eV} to within 0.5\%, whereas the width alone gave \SI{0.002}{eV}. The hysteresis is therefore a shift of the whole gap, upward on return, which accompanied a reorientation of the water layer. For two configurations with nearly equal hole numbers, subsequent DFT calculations confirmed the predicted \SI{0.622}{eV} rise of the uncharged valence edge to within \SI{2}{meV}.

Water responds to charge not only by turning its molecules but also through their electrons, and this electronic response differs from that of the oxide. We tested it at fixed atomic positions in twelve neutral films under an applied field, which the training data did not contain. The field induced negligible changes in the BFE atomic charges, so the atomic dipoles accounted for essentially all the screening. Without dielectric constants or a prescribed boundary between the media, BFE predicted the electronic dielectric constant of water with a mean absolute error of 1.4\% against subsequent DFT calculations, in seven layers up to \SI{20.5}{\AA} thick and at densities from 1.02 to \SI{1.45}{g\,cm$^{-3}$}. The predictions follow the Lorentz--Lorenz relation with the constant of DFT to within 1.4\%. From the response to added charge BFE learned the polarizability of the water molecule, and its electrostatics turned that into a law of optics that nobody had fitted.

Once the atoms move, the plateau persists at \SI{300}{K}, because the capacitance stays exponentially small while every local level lies deep in its gap. Outside the plateau the charge fluctuates with the atoms, and in the equilibrium simulation this fluctuation raised the electrode capacitance by a third. The total capacitance and the mean charge at one chemical potential predicted the mean charge at two others to within 1\%. With no parameters fitted to the circuit trajectory, the same quantities predicted charging and discharge through a resistance over \SI{24}{ps}.

ICTC-VoltH unites constant-potential dynamics with the electronic structure. The network that helped to drive the atoms at every step revealed afterwards, through its Hamiltonians, what the electrons had done. The band edges follow the atoms, and one model was trained on films with gaps from zero to \SI{2.8}{eV}, so an electrode whose gap opens or closes as its atoms move needs no change of model. One framework now answers how fast an electrode charges through a circuit, why its charging curve depends on its history and which states hold the charge.

\section*{Methods}

\subsection*{Variables, electrostatics and the reference for the chemical potential}
Band-filling equilibration (BFE) describes a charged film atom by atom. A film with $N$ atoms at positions $\mathbf x_i$ has an excess electron number $n$ (negative for holes) per simulation cell, and atom $i$ holds $d_i$ excess electrons and a dipole $\mathbf p_i$, both represented by a normalized Gaussian $g_{\sigma_i}$ of standard deviation $\sigma_i$, so that the density of excess electrons is
\begin{equation}
\rho(\mathbf r)=\sum_i\big(d_i-\mathbf p_i\!\cdot\!\nabla\big)\,g_{\sigma_i}(\mathbf r-\mathbf x_i),\qquad \sum_i d_i=n .
\end{equation}

A plane in the vacuum (the gate)\cite{brumme2014} has an excess electron number of $-n$ to compensate the film, as in the DFT calculations that provide the labels. The gate also sets the energy reference. The electron chemical potential $\mu$ is the Fermi level measured from the electrostatic potential energy of an electron at the gate, excluding the barrier. In the DFT data this potential energy is extrapolated linearly from the two grid planes on either side of it and averaged.

We collect the charges and dipoles in $\mathbf y=(\mathbf d,\mathbf p)\in\mathbb R^{4N}$. Including the periodic images, gate charge, barrier and dipole correction, the electrostatic energy is
\begin{equation}
E_{\mathrm{es}}(\mathbf y)=\tfrac12\,\mathbf y^{\mathsf T}\mathbf C\,\mathbf y+n\,\mathbf g^{\mathsf T}\mathbf y+e_g n^2+\mathbf v^{\mathsf T}\mathbf y,\qquad
\tfrac12\,\mathbf y^{\mathsf T}\mathbf C\,\mathbf y=\frac12\sum_{\mathbf G\neq0}\frac{4\pi}{VG^2}\,|\rho(\mathbf G)|^2+\frac{2\pi}{V}\,M^2 ,
\label{eq:es}
\end{equation}
in Hartree atomic units, where $\mathbf G$ are the reciprocal lattice vectors, $V$ is the cell volume, $\rho(\mathbf G)=\sum_i(d_i-i\mathbf G\!\cdot\!\mathbf p_i)\,e^{-G^2\sigma_i^2/2}e^{-i\mathbf G\cdot\mathbf x_i}$ and $M$ is the dipole moment along the surface normal, taken with the sawtooth of the DFT code\cite{bengtsson1999,brumme2014} averaged over each Gaussian in closed form. The vector $\mathbf g$ couples the charges and dipoles to the gate sheet compensating one excess electron on the film. The sheet's self-energy is $e_g$, and $\mathbf v$ represents the external potential energy of the barrier that keeps electrons from spilling to the gate. $\mathbf C$, $\mathbf g$, $e_g$ and $\mathbf v$ follow from the input file of the DFT calculation, and the widths $\sigma_i$ are the only learned quantity in them. BFE and its labels therefore share one electrostatic boundary, in which sheet, barrier, dipole layer and periodic images are the same objects. We evaluate the product of $\mathbf C$ with a vector in $\mathcal O(N\log N)$ operations without building the matrix (Supplementary Note~2).

The quadratic part of the electrostatic energy is non-negative. The gate charge makes the combined system neutral, so we can write this part as a sum of squares,
\begin{equation}
\tfrac12\,\mathbf y^{\mathsf T}\mathbf B_{\mathrm{es}}\,\mathbf y\equiv\tfrac12\,\mathbf y^{\mathsf T}\mathbf C\,\mathbf y+n\,\mathbf g^{\mathsf T}\mathbf y+e_gn^2=\frac12\sum_{\mathbf G\ne0}\frac{4\pi}{VG^2}\,|\rho_{\mathrm{tot}}(\mathbf G)|^2+\frac{2\pi}{V}M_{\mathrm{tot}}^2\ \ge0 ,
\label{eq:psd}
\end{equation}
where $\rho_{\mathrm{tot}}=\rho-n\,\rho_{\mathrm{gate}}$ is the combined excess electron density of film and gate, with $\rho_{\mathrm{gate}}$ normalized to one, and $M_{\mathrm{tot}}$ is the moment of this density. The terms $n\,\mathbf g^{\mathsf T}\mathbf y$ and $e_gn^2$ are the cross and self terms of these squares, so $\mathbf B_{\mathrm{es}}$ is positive semidefinite for every geometry and every set of widths.

\subsection*{Learned bands and their filling}
A small equivariant message-passing network\cite{schuett2021} predicts the band and dipole parameters of BFE from elements and positions, and the Gaussian widths from the elements alone. It has $F=32$ scalar channels $\mathbf s_i$ and $F$ vector channels $\mathbf V_i\in\mathbb R^{F\times3}$ per atom, two layers and 36,722 parameters in total, and it reads neither charge nor Hamiltonian. The scalars start from a learned vector $\mathbf e_{Z_i}$ of the element, the vectors from zero. Pairs within $r_c=6$~\AA\ in the plane-periodic film carry the unit vector $\hat{\mathbf r}_{ij}$, eight radial functions $b_k(r)=\sqrt{2/r_c}\,\sin(k\pi r/r_c)/r$ and the cutoff $f_c(r)=1-28x^6+48x^7-21x^8$, $x=r/r_c$, whose value and first two derivatives vanish at $r_c$. One layer is
\begin{align}
(\mathbf a,\mathbf b,\mathbf c)_{ij}&=\Phi(\mathbf s_j)\odot\mathbf W\mathbf b(r_{ij})\,f_c(r_{ij})/\bar N ,\nonumber\\
\mathbf s_i&\leftarrow\mathbf s_i+\sum_j\mathbf a_{ij},\qquad \mathbf V_i\leftarrow\mathbf V_i+\sum_j\big(\mathbf b_{ij}\otimes\hat{\mathbf r}_{ij}+\mathbf c_{ij}\odot\mathbf V_j\big),\nonumber\\
(\boldsymbol\alpha,\boldsymbol\beta,\boldsymbol\gamma)_i&=\Psi\big(\mathbf s_i,\sqrt{1+|\mathbf Q\mathbf V_i|^2}-1\big),\nonumber\\
\mathbf V_i&\leftarrow\mathbf V_i+\boldsymbol\alpha_i\odot\mathbf P\mathbf V_i,\qquad
\mathbf s_i\leftarrow\mathbf s_i+\boldsymbol\beta_i\odot\langle\mathbf P\mathbf V_i,\mathbf Q\mathbf V_i\rangle+\boldsymbol\gamma_i ,
\end{align}
with $\bar N$ the mean number of neighbours in the training set, $\Phi$ and $\Psi$ multilayer perceptrons with one hidden layer of $F$ units and sigmoid linear unit (SiLU) activation, $\mathbf W$ a linear map to $3F$ numbers, $\mathbf P,\mathbf Q$ linear maps that mix channels, products and norms taken channel by channel over the Cartesian index, and $\langle\cdot,\cdot\rangle$ and $|\cdot|$ evaluated on the vectors before the update. The function $\sqrt{1+v^2}-1$ of a length $v$ is smooth at $v=0$, so forces are smooth at symmetric sites.

From the final features atom $i$ receives the midpoint $\varepsilon_i$ of its band edges, the gap $\Delta_i$ of either sign (a negative value is a band overlap), the stiffness $\eta_i>0$ that sets the densities of states, their asymmetry $a_i$, the vector $\boldsymbol\zeta_i$ that drives the static dipole, and the dipole stiffness
\begin{equation}
\mathbf K_i=k_i(\mathbf 1+\boldsymbol\tau_i),\qquad \boldsymbol\tau_i=\frac{0.9\,\mathbf T_i}{\sqrt{1+\|\mathbf T_i\|_F^2}},\qquad
\mathbf T_i=\operatorname{dev}\!\big[\mathbf A_i\mathbf B_i^{\mathsf T}\big]+\sum_jt_{ij}\Big(\hat{\mathbf r}_{ij}\hat{\mathbf r}_{ij}^{\mathsf T}-\tfrac13\mathbf 1\Big),
\end{equation}
where $\operatorname{dev}$ is the symmetric traceless part, $\mathbf A_i$ and $\mathbf B_i$ are linear in the vector channels and $t_{ij}$ is a perceptron of $\mathbf s_i+\mathbf s_j$ times a radial function times $f_c$. Since $\|\boldsymbol\tau_i\|_F<0.9$ and $k_i>0$, $\mathbf K_i$ is positive definite for every output of the network. Stiffnesses span orders of magnitude between a metal and a band edge, so they are learned from the network output $h_i$ on a logarithmic scale with a floor and a smooth cap,
\begin{equation}
\eta_i=0.05+\exp\!\big[12-\operatorname{softplus}(12-h_i)\big]\ \text{eV},
\end{equation}
and likewise $k_i$ in eV\,$e^{-2}a_0^{-2}$, with $a_0$ the Bohr radius. The widths, finally, are one learned number per element, $\sigma_Z=\sigma_{\min}+(\sigma_{\max}-\sigma_{\min})\operatorname{sigmoid}(\mathbf w\!\cdot\!\mathbf e_Z+w_0)$ between $\sigma_{\min}=0.6\,a_0$ and $\sigma_{\max}=2.17\,a_0$, the largest width the Ewald split resolves.

The predicted midpoint and gap define band edges for each atom, whereas the electronic states at a band edge extend over many atoms. The bare edges $\tilde E_i^{\pm}=\varepsilon_i\pm\tfrac12\Delta_i$ are therefore replaced by averages over the neighbours in the film, the atom itself and its periodic images included,
\begin{equation}
E_i^{\pm}=\frac{\sum_j w_{ij}^{\pm}\tilde E_j^{\pm}}{\sum_j w_{ij}^{\pm}},\qquad
w_{ij}^{\pm}=D_j^{\pm}\,e^{-r_{ij}^2/2\ell^2}\Big(1-\frac{r_{ij}^2}{r_{\max}^2}\Big)^{3}e^{\beta^{\pm}(Z_i,Z_j,r_{ij})},\qquad D_j^{\pm}=\frac{e^{\pm a_j}}{\eta_j},
\label{eq:edges}
\end{equation}
with $\ell=4$~\AA\ and $r_{\max}=10$~\AA. An atom with many states at an edge thus sets the level of that edge for its surroundings, as Ti does for the conduction band of TiO$_2$ and O for its valence band. The exponent $\beta^{\pm}$ is a perceptron of an 8-dimensional embedding of the central element, one of the neighbour\cite{batatia2025mh} and eight Gaussians $e^{-r^2/2s_k^2}$ of the distance ($s_k=1$ to \SI{8}{\AA}), with 16 hidden units and one output per band, zero at the start of training. $E^{+}$ is the conduction edge ($E_c$ in the main text), $E^{-}$ the valence edge ($E_v$).

At the local level $u$, an atom with these band edges holds $\nu_i(u)$ excess electrons, as given by equation~(\ref{eq:nu}). To obtain its band-filling free energy, we first integrate $\nu_i$ over the local level. With $f(x)=\int_{-\infty}^{x}\ln(1+e^{t})\,\mathrm dt=-\mathrm{Li}_2(-e^{x})$ and $\mathrm{Li}_2$ the dilogarithm,
\begin{equation}
G_i(u)=\int_{u_i^0}^{u}\nu_i\,\mathrm du'=T^2\Big[D_i^{+}f\Big(\frac{u'-E_{c,i}}{T}\Big)+D_i^{-}f\Big(\frac{E_{v,i}-u'}{T}\Big)\Big]_{u'=u_i^0}^{u'=u},\qquad \nu_i(u_i^0)=0 ,
\label{eq:G}
\end{equation}
and $A_i(d)=\max_u[ud-G_i(u)]$ is its Legendre transform. Since $\nu_i$ rises strictly, $G_i$ and $A_i$ are strictly convex and $A_i'(d_i)=u_i$. Taking the neutral level $u_i^0$ of the atom as the lower limit of integration gives $A_i(0)=0$, so a neutral atom carries no band-filling free energy. $A_i$ is a free energy at the electronic temperature $T$ of the finite-temperature DFT\cite{mermin1965} that provides the labels. Because $T$ enters in closed form, the bands of a trained BFE model can be filled at another temperature without retraining. Supplementary Note~3 evaluates $f$, the numbers of electrons and holes and $u_i^0$ accurately to rounding from the midpoint of a gap of any width to the inside of a band.

\subsection*{Four theorems}
Electrostatics, dipoles and filling add up to one energy. With $\mathbf B=\mathbf B_{\mathrm{es}}+\operatorname{diag}(0,\mathbf K)$ and $\mathbf b=\mathbf v+(0,\boldsymbol\zeta)$, the energy of BFE is
\begin{equation}
E_{\mathrm{BFE}}(\mathbf y)=\tfrac12\mathbf y^{\mathsf T}\mathbf B\,\mathbf y+\mathbf b^{\mathsf T}\mathbf y+\sum_iA_i(d_i).
\label{eq:bfeB}
\end{equation}

The first theorem is that each geometry has one state. Let $T>0$. The three terms of this energy are convex, since $\mathbf B_{\mathrm{es}}$ is positive semidefinite, $\mathbf K$ positive definite and every $A_i$ strictly convex and growing as $d_i^2$, whatever the order of $E_{v,i}$ and $E_{c,i}$. $E_{\mathrm{BFE}}$ is therefore strictly convex and coercive, also after subtracting $\mu\,\mathbf 1^{\mathsf T}\mathbf d$ or on the plane $\mathbf 1^{\mathsf T}\mathbf d=n$, and both minimizations have exactly one solution for every finite output of the network. $E^*(n)=\min_{\mathbf 1^{\mathsf T}\mathbf d=n}E_{\mathrm{BFE}}$ is strictly convex in turn, so $\mu(n)=\mathrm dE^*/\mathrm dn$ rises strictly and $n(\mu)$ is single-valued.

The second theorem bounds the capacitance, because the bands limit how fast the electron number rises with the chemical potential. At fixed geometry, with $\mathbf S=\operatorname{diag}(\sqrt{\nu_i'(u_i)},\mathbf 1)$ and $\mathbf h=(\sqrt{\nu_i'(u_i)},0)$,
\begin{equation}
\frac{\mathrm dn}{\mathrm d\mu}=\mathbf h^{\mathsf T}\mathbf M^{-1}\mathbf h\ \le\ \sum_i\nu_i'(u_i),\qquad
\nu_i'(u)=\frac{D_i^{+}}{1+e^{(E_{c,i}-u)/T}}+\frac{D_i^{-}}{1+e^{(u-E_{v,i})/T}} ,
\label{eq:bound}
\end{equation}
where $\mathbf M=\operatorname{diag}(\mathbf 1,\mathbf 0)+\mathbf S\mathbf B\mathbf S$. The bound follows from $\mathbf M=\operatorname{diag}(\mathbf 1,\mathbf K)+\mathbf S\mathbf B_{\mathrm{es}}\mathbf S\succeq\operatorname{diag}(\mathbf 1,\mathbf K)$, because inversion reverses the order and $\mathbf h$ has no dipole part. With every level at least $\delta$ inside its gap, $\mathrm dn/\mathrm d\mu\le e^{-\delta/T}\sum_i(D_i^{+}+D_i^{-})$, so the plateau is flat to exponential accuracy in $\delta/T$. The electrostatics tightens the bound to that of two capacitors in series, the quantum capacitance $\sum_i\nu_i'$ and the electrostatic one $C_{\mathrm{es}}$ (Supplementary Note~1),
\begin{equation}
\Big(\frac{\mathrm dn}{\mathrm d\mu}\Big)^{-1}\ge\Big(\sum_i\nu_i'\Big)^{-1}+C_{\mathrm{es}}^{-1},\qquad C_{\mathrm{es}}^{-1}=\min_{\mathbf 1^{\mathsf T}\mathbf t_d=1}\mathbf t^{\mathsf T}\mathbf B\,\mathbf t .
\label{eq:series}
\end{equation}

The third theorem concerns charge equilibration and the absence of a plateau. BFE recovers charge equilibration when the band edges coincide and the two densities of states are equal. If the edges of equation~(\ref{eq:edges}) coincide, $E_{c,i}=E_{v,i}\equiv\chi_i$, and $D_i^{+}=D_i^{-}=1/\eta_i$, then $\ln(1+e^{x})-\ln(1+e^{-x})=x$ gives $\nu_i(u)=(u-\chi_i)/\eta_i$ and $A_i=\chi_id_i+\tfrac12\eta_id_i^2$ at any $T$, which is charge equilibration\cite{rappe1991} with electronegativity $-\chi_i$ (since $d_i$ counts electrons) and hardness $\eta_i$, here with polarizable atoms. The straight-line charging response extends to any energy that is quadratic in all electronic variables at fixed geometry, with linear equality constraints whose right-hand sides are affine in $n$. Its stationarity equations are linear with a right-hand side affine in $n$. Where they have a solution for every $n$ there is one affine in $n$, a minimum or a saddle point, and inserting it gives $E^*(n)=E_0+m n+\tfrac12kn^2$ exactly, so that for $k>0$, $n(\mu)=(\mu-m)/k$ is a straight line.

The fourth theorem gives conservative forces from one solution. Stationarity of the unique state lets us calculate them without differentiating the solution with respect to atomic positions. At given $\mu$, $E_{\mathrm{BFE}}-\mu\mathbf 1^{\mathsf T}\mathbf d$ is stationary in $\mathbf d$ and $\mathbf p$, and at given $n$, $E_{\mathrm{BFE}}-\lambda(\mathbf 1^{\mathsf T}\mathbf d-n)$ is stationary in $\mathbf d$, $\mathbf p$ and $\lambda=\mu(n)$. The BFE force is therefore the negative position gradient of $E_{\mathrm{BFE}}$ at fixed equilibrium charges and dipoles and costs one backward pass, with no response equation. Stationarity also gives $n=-\partial\Omega/\partial\mu$ and $\partial\mathbf F/\partial\mu=\nabla_{\mathbf x}n$.

\subsection*{Solver and the long-range energy of the neutral film}
The solver finds this one state in the levels $\mathbf u$ and the dipoles $\mathbf p$, with the charges $d_i=\nu_i(u_i)$. This choice makes a gap easy, because when an atom's level lies deep in its gap, the charge becomes exponentially small but the level remains well scaled. In these variables the function to be made stationary is
\begin{equation}
\mathcal E(\mathbf u,\mathbf p,\lambda)=\tfrac12\mathbf y^{\mathsf T}\mathbf B\mathbf y+\mathbf b^{\mathsf T}\mathbf y+\sum_i\big[u_i\nu_i(u_i)-G_i(u_i)\big]-\lambda\Big(\sum_i\nu_i(u_i)-n\Big),\qquad \mathbf y=(\boldsymbol\nu(\mathbf u),\mathbf p),
\label{eq:working}
\end{equation}
where at fixed chemical potential $\lambda=\mu$ and the term $\lambda n$ is left out. The filling function $\nu_i$ is never inverted, because $A_i(\nu_i(u))=u\nu_i(u)-G_i(u)$ is explicit, and the forces are $-\partial\mathcal E/\partial\mathbf x$ at fixed $(\mathbf u,\mathbf p,\lambda)$. With $\boldsymbol\phi=(\mathbf B\mathbf y+\mathbf b)_d$ the residuals at given $\mu$ are $\mathbf r_u=\mu-\boldsymbol\phi(\mathbf y)-\mathbf u$ and $\mathbf r_p=-\partial E_{\mathrm{BFE}}/\partial\mathbf p$. The subscript $d$ selects the charge components, and $\mathbf r_u$ is the level residual. A Newton step solves
\begin{equation}
\mathbf M\begin{pmatrix}\mathbf z\\ \delta\mathbf p\end{pmatrix}=\begin{pmatrix}\sqrt{\boldsymbol\nu'}\,\mathbf r_u\\ \mathbf r_p\end{pmatrix},\qquad
\delta\mathbf u=\mathbf r_u-\big[\mathbf B(\sqrt{\boldsymbol\nu'}\,\mathbf z,\delta\mathbf p)\big]_d
\label{eq:newton}
\end{equation}
by preconditioned conjugate gradients. $\mathbf M$ is symmetric positive definite, with no eigenvalue below the smaller of 1 and the smallest dipole stiffness. An atom deep inside its gap has $\nu_i'\to0$, and its row becomes that of the unit matrix. The slope $\nu_i'$ thus multiplies and never divides, so insulating, semiconducting and metallic atoms go through the same equations. Convexity in charges and dipoles makes the exact Newton direction a descent direction. For an inexact linear solve we check for descent and halve the step as needed to obtain sufficient decrease. At given $n$ the linear system is solved on the plane $\mathbf h^{\mathsf T}(\mathbf z,\delta\mathbf p)=0$, which conserves the number of electrons to first order, and the common shift of the levels follows from the scalar equation
\begin{equation}
\ln\!\Big(\sum_iD_i^{+}T\ln\!\big(1+e^{(u_i-E_{c,i})/T}\big)+[-n]_+\Big)=\ln\!\Big(\sum_iD_i^{-}T\ln\!\big(1+e^{(E_{v,i}-u_i)/T}\big)+[n]_+\Big),
\label{eq:count}
\end{equation}
where $[\cdot]_+$ is the positive part. This equation has one root and keeps full relative accuracy where the gap leaves almost no conduction electrons or valence holes. A state is accepted when the largest absolute residual component in the energy metric is at most $\tau$ (in eV$^{1/2}$) and every absolute level residual is at most $10\,\tau$ (in eV). Several charge states of a geometry are solved together as rows of one array. In dynamics each solve starts from the quadratic extrapolation $3(\mathbf u_{k-1}-\mathbf u_{k-2})+\mathbf u_{k-3}$ of the last three steps, after which two Newton steps per state are typical. No $N\times N$ matrix is built or diagonalized in the algorithm, which Supplementary Note~4 lists line by line.

The solver also gives the neutral state $\mathbf y^0(\mathbf x)$, the solution at $n=0$. The long-range energy of equation~(\ref{eq:total}) is the electrostatic energy of these same charges and dipoles with every Gaussian widened to $\sigma_s$, less each atom's energy with itself,
\begin{equation}
E_{\mathrm{LR}}(\mathbf x)=\tfrac12\,\mathbf y^{0\mathsf T}\mathbf C_{\sigma_s}\mathbf y^{0}-\sum_i\left[\frac{(d_i^0)^2}{2\sqrt\pi\,\sigma_s}+\frac{|\mathbf p_i^0|^2}{12\sqrt\pi\,\sigma_s^3}\right].
\label{eq:lr}
\end{equation}

Two such charges interact as $\operatorname{erf}(r/2\sigma_s)/r$, while the dipole moment $M$ of equation~(\ref{eq:es}) keeps the original widths. We take $\sigma_s=r_c/2=3$~\AA, half the cutoff of the short-range network, so that the interaction is $1/r$ to $0.5\%$ at $2r_c$, the distance that two message-passing layers reach, and smooth below. The network thus learns what is short-ranged, and BFE carries what is not. The sum has no real-space part, so the energy and its gradient take one mesh product each. Because $\mathbf y^0$ does not minimize $E_{\mathrm{LR}}$, the force has the further term $-(\partial\mathbf y^0/\partial\mathbf x)^{\mathsf T}\nabla_{\mathbf y}E_{\mathrm{LR}}$, obtained exactly by implicit differentiation, from one linear solve with the matrix of equation~(\ref{eq:newton}) at $n=0$ (Supplementary Note~5).

\subsection*{Neutral Hamiltonian network}
The equivariant Hamiltonian network ($H_0$ network) predicts the neutral Hamiltonian in numerical atomic orbitals, with the electrostatic and barrier terms removed for TiO$_2$/water as described below. We use intrinsic irreducible Cartesian tensor carriers (ICTC)\cite{lin2026ictc} for the features, their tensor products and the spinor readout. Each feature of degree $l$ has $2l+1$ real coefficients in a basis of homogeneous harmonic polynomials in Cartesian coordinates. The three message-passing layers follow the layout and widths of the Bi$_2$Te$_3$ model of DeepH-E3\cite{gong2023}. We add channels of the degrees and parities required by $f$ shells, reaching degree 7. All features of an atom or pair share one normalization factor. Its square is half the mean square of the even scalars plus half the average of the mean squares of the other carriers, with $10^{-4}$ added. This prevents a carrier that vanishes by symmetry from amplifying its own rounding noise. We add a nonlinear correction to the linear readout of DeepH-E3. Invariants of each pair gate its feature channels. Where a carrier of degree $l$ has fewer than $2l+1$ channels, tensor products of pairs of features supply additional directions. The network predicts on-site blocks and blocks for all overlapping atom pairs within $8$~\AA. Quintic switches take the predicted pair blocks to zero between 6.4 and $8$~\AA, messages to atoms between 6.4 and $8.5$~\AA\ and messages to pairs between 8 and $8.5$~\AA. The first two derivatives of each switch vanish at both ends. The learned matrix blocks and the atom features entering $E_{\mathrm{SR}}$ therefore retain two continuous derivatives in the atomic positions across both cutoffs.

Following Passaro and Zitnick\cite{passaro2023}, we evaluate the tensor products with bond harmonics in a frame aligned with each bond, where only their $m=0$ components survive. In ICTC we combine the coupling paths for each $|m|$ into one channel matrix. In a basis adapted to reflection through a plane containing the bond, the two real components of each nonzero order share this matrix. One kernel rotates the features into the bond frame and groups them by order. After the matrix multiplications, a second kernel rotates the result back and applies the gates and radial weights. We timed the ICTC implementation of the original DeepH-E3 Bi$_2$Te$_3$ layout on one A100 GPU. Each batch contained independent copies of a fixed 90-atom film with \num{3420} spinor orbitals (Supplementary Table~\ref{stab:speed}). Relative to the original DeepH-E3 code, training throughput rose by a factor of 4.6 to 7.6 for batches of 90 to 360 atoms and prediction throughput by a factor of 5.5 to 40 for batches of 90 to \num{2700} atoms. At 360 atoms in training and \num{2700} in prediction, the original code used 11.7 and 9.5 times as much peak tensor memory, respectively. ICTC predicted all 160 Hamiltonians in a batch of \num{14400} atoms in \SI{0.63}{s}, using \SI{19.4}{GiB}. The original code ran out of memory at \num{2790} atoms. ICTC overtakes the compiled JAX version of the Sparrow model in DeepH-pack\cite{li2026pack} from 180 atoms in prediction and from 360 atoms in training, and reaches seven times its prediction throughput at \num{11520} atoms.

To describe spin--orbit coupling, we couple each orbital carrier to spin $\tfrac12$, which gives the spin-coupled carriers of ICTC\cite{lin2026ictc}. A shell of orbital angular momentum $l$ contains $2(2l+1)$ spinor orbitals of parity $(-1)^l$. For active rotations the anti-Hermitian generators of $SU(2)$, the double cover of $SO(3)$, are
\begin{equation}
K^{(l)}_a=J^{(l)}_a\otimes I_2+I_{2l+1}\otimes\big(-\tfrac{\mathrm i}{2}\sigma_a\big),\qquad a=x,y,z,
\label{eq:spingen}
\end{equation}
where $J^{(l)}_a$ generates rotations about axis $a$ in the degree-$l$ ICTC basis and $-\mathrm i\sigma_a/2$ generates the corresponding spin rotation, with $\sigma_a$ the Pauli matrices. The eigenspaces of $-\sum_a(K^{(l)}_a)^2$ are the spinor carriers of the shell, with total angular momentum $j=l\pm\tfrac12$ (only $\tfrac12$ for $l=0$). Following the coupling order of DeepH-E3\cite{gong2023}, we expand the block between shells $l$ and $l'$ on the same or different atoms as
\begin{equation}
H^{ll'}=\sum_{L=|l-l'|}^{l+l'}\ \sum_{s=0}^{1}\ \sum_{J=|L-s|}^{L+s}\ \sum_{q=1}^{2J+1}c^{Ls J}_q\,T^{Ls J}_q,\qquad K^{(l)}_aT^{Ls J}_q-T^{Ls J}_qK^{(l')}_a=\sum_p\big(J^{(J)}_a\big)_{pq}T^{Ls J}_p.
\label{eq:socblock}
\end{equation}

In the fixed matrices $T^{Ls J}_q$, the row and column orbital indices couple to rank $L$. In spin space the identity is a scalar ($s=0$) and the three Pauli matrices form an axial vector ($s=1$). Coupling $L$ and $s$ gives total angular momentum $J$. By the second relation, the block rotates covariantly exactly when each coefficient vector $c^{Ls J}$ transforms as a carrier of integer degree $J$. Its inversion parity is the product $(-1)^{l+l'}$ of the shell parities. The network supplies the real and imaginary parts of each vector as two real edge features of the same degree and parity. The highest degree is $J=7$, reached for two $f$ shells. The $4(2l+1)(2l'+1)$ matrices are mutually orthogonal under the Frobenius inner product and hence form a complete basis for each block, including the $14\times14$ blocks between two $f$ shells. Coupling each row carrier $j$ directly to the dual of each column carrier $j'$ spans the same space. For fixed $J$, the change between the two orthonormal coupling schemes mixes the copies of $J$ by the same unitary matrix for every $q$. Averaging each block with the conjugate transpose of its reverse makes $H_0$ Hermitian. For films without spin--orbit coupling we train the same readout on spinless blocks multiplied by the identity in spin space. We compare the real part of $(H_{\uparrow\uparrow}+H_{\downarrow\downarrow})/2$ with the spinless labels. All three materials thus share one network architecture. Before training, we tested equivariance in single precision on all 99 Bi$_2$Te$_3$ films. We applied a rotation of $52^\circ$ about $(0.5,0.3,0.7)$ and inversion separately to the first film and together to the other 98. Every prediction agreed with the transformed prediction to within $3\times10^{-6}$ in relative Frobenius norm.

The network is trained on neutral structures only, all validation films of BFE held out, with a loss over \num{8192} sampled matrix blocks per update and one frame per update. We sample blocks according to the angular momenta of their rows and columns and whether they are on-site or off-site. We always include the diagonal on-site blocks and weight each sampled block by its inverse sampling probability, so the expected loss equals the full loss. The optimizer is AdamW without weight decay, with the gradient norm clipped at 10 per family of parameters and a peak learning rate of $2\times10^{-3}$, halved when an exponential average of the held-out loss stalls. We use the parameters with the lowest held-out error for TiO$_2$/water and those of the last epoch for WSe$_2$ and Bi$_2$Te$_3$. For WSe$_2$ and Bi$_2$Te$_3$ the network learns the Hamiltonian itself. For TiO$_2$/water it learns the matrix
\begin{equation}
X_{ab}=H_{ab}-\langle a|v_{\mathrm{barrier}}|b\rangle-\tfrac12\big(\bar\phi_{A(a)}+\bar\phi_{A(b)}\big)S_{ab},
\end{equation}
$\bar\phi_A$ being the DFT potential energy of an electron at nucleus $A$, counted from the gate and smoothed over $1$~\AA. The subtraction removes from each matrix element the several electronvolts that the dipole of the water layer adds in proportion to the overlap $S_{ab}$, and bands follow from $X$ after the subtracted terms are added again.

To assess how errors in the predicted matrix elements affect the bands, we solve the generalized eigenvalue problem twice, using the same overlap matrix with the predicted blocks and with the DFT blocks (Fig.~\ref{fig:ham}a,b and Supplementary Table~\ref{stab:bands}). Levels are matched in order of energy on the $2\times2$ mesh of the cell. The level error is the standard deviation of the differences between matched levels (Supplementary Table~\ref{stab:bands}) over all levels from \SI{1}{eV} below the valence edge to \SI{1}{eV} above the conduction edge, and along the 49 wave vectors of the paths of Fig.~\ref{fig:ham}a,b it is 2.35 and \SI{3.56}{meV}. For TiO$_2$/water the range is \SI{1.5}{eV} and the median of the absolute mean shift \SI{49}{meV}. The densities of states of Fig.~\ref{fig:ham}d are compared from $-4.5$ to \SI{5}{eV} by the integral of the smaller of the two curves over that of DFT. In the unfolded bands the spectral weight of a state at the wave vector $\mathbf k$ of the primitive cell is $\sum_{\alpha}\bar c_\alpha(\mathbf k)^*\,\overline{Sc}_\alpha(\mathbf k)/M^2$ for a supercell of $M\times M$ primitive cells, where $c$ are the coefficients of the state, $Sc$ their product with the overlap matrix, and the bar sums an orbital $\alpha$ of the primitive cell over its $M^2$ copies at the lattice vectors $\mathbf R$ with the phase $e^{-\mathrm i\mathbf k\cdot\mathbf R}$. The dynamics, by contrast, uses the network's internal features and never diagonalizes $H_0$.

\subsection*{Hamiltonians and DFT calculations of charged frames and of films in a field}
The BFE electrostatic potential gives the Hamiltonian its charge dependence. For a saved frame with $n$ excess electrons at positions $\mathbf x$ the Hamiltonian $H(n)$ is put together from equation~(\ref{eq:hn}) without a DFT run, with $\varphi_A=\varphi^{\mathrm{BFE}}_A(\mathbf x,n)+\delta\varphi_A(\mathbf x)$. Of its other terms, $X$ comes from the $H_0$ network, the overlap $S$ is computed from the orbital tables by two-centre integrals and agrees with that of the DFT code to $5\times10^{-5}$, and the barrier of the gate is a known function of $z$. The first part, $\varphi^{\mathrm{BFE}}_A$, is the potential energy of an electron in the field of the BFE charges and dipoles at the electron number $n$, with the gate and the periodic images, averaged over a Gaussian of $1$~\AA\ at nucleus $A$ as in the labels and referred to the gate, so that the levels of $H(n)$ and $\mu$ have the same zero. At fixed positions, the Hamiltonian responds to changes in the imposed $\mu$ through the resulting charge and its electrostatic potential. The atomic positions enter every term. The core term $\delta\varphi_A$ is independent of $n$ and captures the part of the DFT potential inside the atom's cloud that Gaussian charges and dipoles cannot represent. It is a linear function, one per element, of the \num{3824} rotation-invariant node features of the $H_0$ network and of the atom's BFE charge and dipole at neutrality and its Gaussian width, fitted by ridge regression to the neutral states of the 316 training films, with the strength chosen by fivefold cross-validation over whole surface terminations.

With all terms in place, the generalized eigenvalue problem is solved on the $2\times2$ mesh of the cell (\num{1942} orbitals for 132 atoms), and the Fermi level follows from filling the levels with the neutral number of electrons plus $n$ at the electronic temperature of the labels. An atom's excess electron number is its Mulliken share of the change in occupation. For the edges of the uncharged film the same atoms are taken with $n=0$. We read out every \SI{0.5}{ps} of the charging run and of the sweep of Fig.~\ref{fig:dyn}, 110 frames, and for Fig.~\ref{fig:bands}d--f another 72 frames of the hole branch. A frame takes half a minute on eight processor cores, outside the simulation. Statistics of charged frames use $|n|>0.02$ and those of uncharged ones $|n|<0.001$. To compare the outward and return sweeps at equal charge, we fit each band edge as a linear function of $n$ with a common slope for both directions and an offset for the return sweep (97 frames, errors estimated from blocks of six). We average the atomic shares of the added charge over frames. Levels are matched to those of DFT in order of energy at each $\mathbf k$, within \SI{1.5}{eV} of the edges. The densities of states of Fig.~\ref{fig:bands} are sums over the mesh of Gaussians of width \SI{0.08}{eV} weighted by the Mulliken weights of the atoms, summed for Ti, for the oxygen of the oxide and for the atoms of hydroxyl groups and of water. In Fig.~\ref{fig:bands}g the width is \SI{0.1}{eV}, and an atom is spread along $z$ by \SI{0.55}{\AA}.

To identify what shifts the conduction edge, we decompose the energy of its state exactly into $\langle\psi|X+v_{\mathrm{barrier}}|\psi\rangle+\sum_Aw_A\varphi_A$, where $w_A$ is the state's Mulliken weight on atom $A$ (Fig.~\ref{fig:bands}c). We average $\partial n/\partial\mu|_{\mathbf x}$ over the 528-atom run and normalize the result to 132 atoms. Equation~(\ref{eq:rebuild}) uses this mean fixed-atom capacitance, $C_0=0.1105$ electrons per eV, for electrons and holes alike. For Fig.~\ref{fig:bands}e either the gap midpoint $\tfrac12(E_{\mathrm c}^0+E_{\mathrm v}^0)$ or the width $E_{\mathrm c}^0-E_{\mathrm v}^0$ is held at its value in the first frame. For both the simulation and the reconstructions, we calculate the area of the hole-branch hysteresis loop, $|\oint\min\{n,0\}\,\mathrm d\mu|$, by the trapezoidal rule over the same saved frames of the sweep. The error of the slope of $E_{\mathrm c}^0$ is that of the least-squares line through the 62 electron frames. The projection of the O--H groups is $\sum(z_{\mathrm H}-z_{\mathrm O})$ over the 16 hydrogen atoms above the middle of the film.

Thirteen of these frames were then calculated in self-consistent DFT, those at 4, 8, 12, 16, 17 and \SI{22}{ps} of the charging run and at 5, 10, 15.5, 19.625, 21, 22.5 and \SI{26}{ps} of the sweep. They cover both levels of the source and the discharge, both directions of each branch, the turning point of the holes, one uncharged frame of each run, and one pair with nearly equal holes ($n=-0.3928$ and $-0.3919$) on the way out and on the way back. The list was fixed before any of them was calculated, the pair by its electron numbers, and none was left out. Settings, gate and barrier are those of the training films. Each frame was first converged without charge from atomic densities, and each of the eleven charged frames then with the $n$ of the run from its own neutral density. A third point at $n+0.111\,(\mu_{\mathrm{run}}-\mu_{\mathrm{DFT}}(n))$, with $n$ in electrons and $\mu$ in eV, lies within \SI{0.01}{eV} of the $\mu$ of the run, and the straight line through the two charged points gives the electron number of DFT at $\mu_{\mathrm{run}}$ and the differential capacitance. All 35 calculations converged. $\mu$ and band edges are taken from the DFT output by the definitions used for the labels and for $H(n)$. The states that fill or empty are weighted by their Mulliken populations with the levels of the charged frame filled at the simulated and neutral electron numbers, whereas the screened response is the change of the self-consistent Mulliken populations between the charged and the uncharged frame. With $\delta q_i$ and $\delta p_{z,i}$ the changes of an atom's population and dipole, the centre of the added charge along $z$ is $\sum_iz_i\,\delta q_i/n$ from these populations in DFT and $\sum_i(z_i\,\delta q_i+\delta p_{z,i})/n$ in BFE. In DFT we measure the screening displacement along $z$ from the centre of the carriers to the centre of the self-consistent charge response. In BFE the displacement is $\sum_i\delta p_{z,i}/n$. We average the displacements separately over the seven frames with electrons and the four with holes. The charging energy is $E(n)-E(0)$ at fixed atoms, and the force change on charging is $\mathbf F(n)-\mathbf F(0)$. The fixed DFT band edges come from the uncharged frames at 22 and \SI{15.5}{ps} of the charging run and sweep, respectively. We estimate the uncertainty in the capacitance enhancement factor of 1.4 by leaving out one electron frame at a time.

The wide charge range of Fig.~\ref{fig:plateau}c,d was tested on all 13 validation films of WSe$_2$. BFE was solved at $-0.45$, $-0.30$, $-0.10$, $-0.05$, $+0.05$, $+0.10$, $+0.225$ and $+0.30$ electrons per cell, and the predictions for each film were stored with their checksum before its DFT calculations began. DFT used the settings of the three charge states already in the data set and started from the neutral density of the film. All 104 calculations converged. The training films of WSe$_2$ hold at most 0.15 excess electrons or holes per cell, which is $0.66\times10^{-3}$ per \AA$^2$ in monolayers and $1.0\times10^{-3}$ per \AA$^2$ in bilayers. The test reaches 0.45 per cell, $2.0\times10^{-3}$ per \AA$^2$ in monolayers and $3.0\times10^{-3}$ per \AA$^2$ in bilayers. The chemical potential of the quadratic control is exactly linear in the electron number and therefore follows at every charge from its values at 0 and $\pm0.15$ electrons.

The fit of a single level to the DFT curve of a film is $\mu(n)=\mu_0+n/C+u(n)$, where $u(n)$ solves equation~(\ref{eq:nu}) for the charge $n$ with the Kohn--Sham gap of the neutral film and the electronic temperature of the DFT calculations. The gaps are those on the $2\times2$ mesh of the cell. The midpoint of the gap is part of $\mu_0$. The free parameters are $\mu_0$, the capacitance $C$ and the densities of states of the two bands. We fitted them by least squares to the eleven DFT values of $\mu$, with equal weights. With the gap set to zero the fit leaves root-mean-square residuals of 21 to \SI{130}{meV}. Above about \SI{1}{eV} it no longer depends on the gap, so it tests the form of the curve and not the size of the gap. The slope of $\mu$ beyond the training range is the sum of its rises from $-0.45$ to $-0.15$ and from $+0.15$ to $+0.30$ electrons, divided by 0.45 electrons.

A uniform field tests BFE against DFT without any added charge. The field adds $F\sum_i(z_id_i+p_{z,i})$ to the energy of BFE, with $F$ the potential-energy gradient of an electron along the surface normal in eV per unit length. We solve the same equations at $n=0$ without refitting. The predictions for all 36 validation films at $F=\pm0.05$ and $\pm\SI{0.1}{eV\,\AA$^{-1}$}$ and for the films with thick water layers were stored with their checksums before the DFT calculation of the respective film was submitted. We ran DFT at the lower field magnitude for twelve films with Kohn--Sham gaps of 1.6 to \SI{2.5}{eV}. Six are validation films of BFE, namely anatase (001) with water and hydroxyl groups on both faces (W112, W107), dry anatase (100) (D175), rutile (100) with adsorbed water (M138, G139) and rutile (100) under a layer of water (G167). The other six carry 12.5 to \SI{20.5}{\AA} of water. K103 and K134, on anatase (101), are validation films of the Hamiltonian network for which no charged state was calculated, and BFE never used them. K117 on rutile (011), K120 and K108 on rutile (110) and K114 on anatase (101) belong to the training films, whose charged states contain no applied field. Their water lies on the side of the oxide away from the gate, where the field of the added charge, averaged over the water layer, is in either charged state at most 7.1\% of its value between the film and the gate. Four further films have gaps below \SI{0.9}{eV}, across which the field can move charge, and we keep them out of the averages. These are F144 (\SI{0.87}{eV}) and K132 (\SI{0.33}{eV}), listed separately in Supplementary Table~\ref{stab:diel}, and G102 (\SI{0.11}{eV}) and K106 (no gap), for which the DFT self-consistency cycle did not converge within 100 steps in one (G102) or both directions of the field. In the other direction DFT gives 2.55 for the water of G102 and BFE, which moves no charge in this film, 1.67. The test thus covers all three BFE validation films with more than \SI{6}{\AA} of water, all five BFE training films with more than \SI{12}{\AA} and three further films, K103, K106 and K134. For the fixed-charge response of K132 we widened all BFE gaps by \SI{6}{eV} and solved the same equations. The settings, gate plane, barrier and dipole correction are those of the training films, with the amplitude of the sawtooth potential as the only change. The mean of the plane-averaged potentials at $+F$ and $-F$ reproduces the potential without field to \SI{$2\times10^{-4}$}{eV} in the twelve films and in F144. In K132, where the response depends on the direction of the field, it differs by \SI{0.06}{eV}. Let $U(z)=[V_{+F}(z)-V_{-F}(z)]/2$ be the change of the plane-averaged potential energy of an electron, applied field included, and $s$ its slope in the vacuum below the film. For both BFE and DFT, $U-sz$ is smoothed with a Gaussian of standard deviation \SI{1}{\AA} and $sz$ is put back. The local inverse dielectric constant along the normal is $U'(z)/s$, and that of a layer from $a$ to $b$ is $[U(b)-U(a)]/s(b-a)$. The oxide runs from \SI{1}{\AA} above the lowest Ti to \SI{1}{\AA} below the highest. The water begins \SI{3}{\AA} from the outermost Ti and ends \SI{1.5}{\AA} before the last atom, and we evaluate it in the films whose water is thicker than \SI{6}{\AA}. The potential drop of a film is $U(b)-U(a)$ between its lowest and its highest atom. The density of the water is the mass of the hydrogen and oxygen atoms per volume, smoothed along $z$ in the same way and averaged over the same layer. The polarizability of a water molecule in BFE is one third of the trace of its response to a uniform field, computed for its three Gaussian dipoles alone with their stiffnesses $\mathbf K_i$, their electrostatic self-energies and their mutual interaction, and averaged over the molecules of the layer. A polarizability $\alpha$ corresponds to $K=4\pi N_{\mathrm A}\alpha/3M$ with the molar mass $M$ of water. For comparison, the refractive index of liquid water, 1.333, corresponds to $K=0.206$~cm$^3$\,g$^{-1}$. All nuclei are fixed, so these are electronic dielectric constants, written $\varepsilon_\infty$. The field of added electrons is the slope of the difference between the potentials of the two charged states of a film, divided by the difference of their electron numbers, in units of the field between the film and the gate.

\subsection*{Short-range network and training of BFE}
The third trained part, $E_{\mathrm{SR}}$, is a MACE model\cite{batatia2022} (64 channels, two layers, correlation order three and thus four-body products in each layer, spherical harmonics and hidden features up to degree 3, eight radial functions, $r_c=6$~\AA). After the first layer it receives the equivariant node features of the frozen $H_0$ network in the form of 16 scalars (leading principal components of the standardized scalar features over the training atoms) through a two-layer perceptron, and 4 tensors each of degree 1, 2 and 3 (leading principal combinations of the channels, a rotation-invariant choice) through linear maps. The last map of the scalars and the maps of the tensors start at zero, so that at the first update the network is the plain MACE model. Each block $\mathbf q$ of features enters bounded, $\mathbf q\,(1+|\mathbf q|^2/b^2)^{-1/2}$ with $b$ twice its largest norm in the training set, and with the weight $c_i/\langle c\rangle$, $c_i=\sum_jf_c(r_{ij})$, so an isolated atom has a constant energy.

For TiO$_2$/water we subtract the other contributions in equation~(\ref{eq:total}) from the DFT energies and forces and average the residuals over the three charge states. The neutral-only comparison uses the residuals at neutrality alone. For WSe$_2$ and Bi$_2$Te$_3$ we subtract the full energy and forces of earlier runs of BFE and average in the same way. In each case the short-range network takes no charge as input, and all charge response comes from BFE. Of these terms, the dispersion energy $E_{\mathrm{D3}}$ is the analytic two-body D3 expression with coordination-dependent coefficients and Becke--Johnson damping, D3(BJ)\cite{grimme2010,grimme2011}. With $(s_6,s_8,a_1,a_2)=(1,0.7875,0.4289,4.4407)$ and cutoffs of 95 and $40\,a_0$ for energy and coordination it is evaluated in closed form, with images as in the DFT code for the labels and with images in the plane and quintic switches over the last 5 and $2\,a_0$ in dynamics. Reference energies of the elements are fitted to the training labels by least squares of minimum norm and corrected by a trainable offset per element. Training uses Adam with batches of four films, a peak learning rate of $2\times10^{-3}$, a warm-up of 20 epochs, a cosine decay to $10^{-5}$, a gradient norm clipped at $2.5$ and the loss $w_E\langle(\Delta E/N)^2\rangle+w_F\langle|\Delta\mathbf F|^2\rangle$ (Supplementary Table~\ref{stab:net}). The features and their derivatives in the positions are computed once per film, and the forces of a training step are $-\partial E_{\mathrm{SR}}/\partial\mathbf x-(\partial\mathbf q/\partial\mathbf x)^{\mathsf T}\partial E_{\mathrm{SR}}/\partial\mathbf q$, which leaves the $H_0$ network out of the loop.

\begin{table}[tb]\centering\small
\caption{\textbf{Terms of the BFE loss.} Each term is the mean squared error of a quantity expressed in the unit shown. All three systems use the same weights.}\label{tab:loss}
\begin{tabular}{@{}llr@{}}
\toprule
Label & Unit & Weight \\
\midrule
Chemical potential of the three charge states & eV & 1 \\
Path-averaged chemical potentials $[E(q_\pm)-E(0)]/q_\pm$ & eV & 1 \\
Force change $\mathbf F(q_\pm)-\mathbf F(0)$ & eV\,\AA$^{-1}$ & 300 \\
Response of electron potential energy per excess electron, planar average & eV & 1 \\
The same, in-plane Fourier components & eV & 625 \\
Half the difference of the responses to electrons and to holes, planar average & eV & 1 \\
The same, in-plane Fourier components & eV & 625 \\
Neutral film: electron potential energy in the vacuum against the gate & eV & 1 \\
Fermi levels from rigid filling of neutral DFT bands at \SI{0.025}{eV}, six electron numbers & eV & 0.1 \\
Mulliken shares of the excess charge under rigid filling at two temperatures & relative & 0.001 \\
\bottomrule
\end{tabular}
\end{table}

BFE learns the differences between charge states that are averaged out in the short-range targets. We train it from random weights on three charge states per film and on the bands of the neutral film (Table~\ref{tab:loss}), with
\begin{equation}
\mathcal L=\Big\langle\sum_kw_k\,\big\langle\big|\hat y_k-y_k\big|^2\big\rangle_{\text{entries of }k}\Big\rangle_{\text{films}} .
\end{equation}

Here $\hat y_k$ is the prediction for the label $y_k$ and $w_k$ its weight. Unless stated otherwise we quote errors in $\mu$ as mean absolute errors over films and charge states, together with medians, and list the root mean squares in Table~\ref{tab:bfe} and Supplementary Tables~\ref{stab:quad}, \ref{stab:wide} and~\ref{stab:othertrain}. The chemical-potential labels are derivatives of the free energies used for the path averages. We use the Kohn--Sham free energies at the electronic temperature of the DFT calculation, including the electronic entropy term $-TS$ and the gate and barrier terms. We obtain $\mu$ by subtracting the plane-averaged potential energy of an electron, extrapolated to the gate from both sides, from the Fermi level. The DFT data obey this relation, and in the 99 Bi$_2$Te$_3$ films $[E(q)-E(-q)]/2q$ agrees with $\mu(0)$ within \SI{0.5}{meV}. In a gap the Fermi level of a neutral film is computed from the DFT levels by equating the logarithms of the numbers of conduction electrons and valence holes, which fixes it to rounding. The planar responses are compared after Gaussian smoothing of \SI{1}{\AA}. Fourier components, whose errors enter as squared moduli, are those with $\mathbf G_\parallel\ne0$ and $|\mathbf G|\le0.6\,a_0^{-1}$. The potential of the neutral film, with the barrier, is compared relative to the gate on all planes at least \SI{3.5}{\AA} from any atom and \SI{0.25}{\AA} from the corners of the barrier. The bands of the neutral film enter through the level at which they hold $n=\tfrac13q_\pm,\tfrac23q_\pm,q_\pm$ excess electrons when filled at \SI{0.025}{eV}, and through the Mulliken shares of the atoms in that filling at two temperatures, that of the labels and \SI{0.025}{eV} (squared error over both charged states divided by the squared label, averaged over the two temperatures). In BFE the same quantities come from the local levels $u_i^{(0)}$ of the neutral film shifted together, $\sum_i\nu_i(u_i^{(0)}+c;T)=n$.

The predicted charges, levels, dipoles and force differences depend on the converged state. We differentiate their combined loss implicitly, with one adjoint solve using the matrix of equation~(\ref{eq:newton}), regardless of the number of loss terms (Supplementary Note~5). We use Adam ($\epsilon=2.5\times10^{-11}$, the loss being in eV$^2$) with peak learning rates of $2\times10^{-3}$ and, for the parameters of gap, asymmetry and edge average, $3\times10^{-3}$, a warm-up of five epochs, a cosine decay to $1\%$ over 300 epochs, batches of four films and a gradient norm clipped at $0.025$. Weights of the last epoch are used. Training takes 0.8 hours for WSe$_2$, 0.8 hours for Bi$_2$Te$_3$ and 3.0 hours for the 316 TiO$_2$/water films.

For all three systems we initialize the midpoint and gap of the band edges from the neutral training films. The bias of $\varepsilon_i$ starts at the mean $\mu$ of the neutral training films ($-4.46$, $-4.80$ and \SI{$-5.07$}{eV} for WSe$_2$, Bi$_2$Te$_3$ and TiO$_2$/water), and $\Delta_i$ of all atoms starts at the median DFT gap of the training films (\SI{1.32}{eV} for WSe$_2$, \SI{1.48}{eV} for TiO$_2$/water, $0$ for Bi$_2$Te$_3$), with zero weights in its last layer. The asymmetry starts at $a_i=0$, the bias of $\eta_i$ gives 1.36~eV, and the last layers of all other outputs are scaled by $0.1$. A film with a gap then begins with electrons that stay on their atoms, and static dipoles are learned as dipoles. Besides the electronic temperature of the labels, the mean $\mu$, the median gap and the mean number of neighbours $\bar N$ (33.1, 22.0 and 68.7) are the only settings that differ between the systems, and all are computed from the training films. The average of equation~(\ref{eq:edges}) is switched on over the first 200 updates by the factor $s^2(3-2s)$, with $s$ rising linearly from 0 to 1.

\subsection*{Dynamics at fixed potential, fixed charge and in a circuit}
Once trained, the three parts give one energy for the dynamics. At fixed potential the atoms move on the grand potential $\Omega(\mathbf x;\mu)=\min_n[E(\mathbf x,n)-\mu n]$, at fixed charge on $E(\mathbf x,n)$, with velocity Verlet or, at given temperature, the BAOAB splitting of the Langevin equation. Either control, $\mu(t)$ or $n(t)$, can follow any programme (ramp, cyclic sweep, step). In a circuit the film is instead connected to a source at chemical potential $\mu_{\mathrm s}(t)$ through a resistance $R_{\mathrm s}$,
\begin{equation}
\frac{\mathrm dn}{\mathrm dt}=\frac{\mu_{\mathrm s}(t)-\mu(\mathbf x,n)}{e^2R_{\mathrm s}} ,
\label{eq:circuit}
\end{equation}
and $n$ becomes a dynamical variable. One time step advances it by
\begin{equation}
n_1=n_0+\frac{\Delta t}{e^2R_{\mathrm s}}\big[(1-w)f_0+w f_1\big],\qquad f=\mu_{\mathrm s}-\mu,\qquad w(z)=\frac1{1-e^{-z}}-\frac1z,\quad z=\frac{\Delta t}{e^2R_{\mathrm s}C},
\end{equation}
with $C=\mathrm dn/\mathrm d\mu$ the fixed-atom capacitance at the positions of the step, equation~(\ref{eq:bound}). For constant $C$ and a drive $\mu_{\mathrm s}(t)-\mu(\mathbf x(t),0)$ linear in time this is the exact exponential relaxation, with the time constant $e^2R_{\mathrm s}C$, at any $\Delta t$, and in the gap, where $C\to0$, it becomes backward Euler. The implicit equation and the state of BFE are solved together, by the same Newton iteration, in which the resistance adds the rank-one term $r\,\mathbf h\mathbf h^{\mathsf T}$, $r=e^2R_{\mathrm s}/w\Delta t$, to $\mathbf M$. To account for this rank-one term, we solve for two right-hand sides together and combine the solutions using the Sherman--Morrison formula. Each of the three modes conserves one quantity,
\begin{align}
\mathcal H_\mu&=K+\Omega+\int n\,\mathrm d\mu ,\qquad \mathcal H_n=K+E-\int\mu\,\mathrm dn ,\nonumber\\
\mathcal H_{\mathrm{circuit}}&=K+E-\int\mu_{\mathrm s}\,\mathrm dn+\int e^2R_{\mathrm s}\dot n^2\,\mathrm dt ,
\end{align}
that is, the kinetic energy $K$ of the atoms and the potential energy, less the work of the source, plus the Joule heat. With a thermostat the kinetic energy that it removes in each step is added. At prescribed $\mu$ or $n$ the electrical integrals are trapezoidal sums, whereas in the circuit heat and work are those of the exponential step (Supplementary Note~6). They are recorded at every step, which gives the electrical work and the dissipation of a charging process directly. Neighbour lists are rebuilt at each step (those of the dispersion term have a skin of \SI{1}{\AA}), geometry and all sums over atoms are in double precision, the electrostatic products in single precision with an Ewald tolerance of $10^{-6}$, and a solve that single precision cannot finish continues in double precision (Supplementary Note~6).

All runs of Fig.~\ref{fig:dyn} apply these schemes to film W112, anatase (001) with water and hydroxyl groups on both faces, in its cell of $11.41\times11.41$~\AA$^2$ or repeated $2\times2$, with a time step of \SI{0.5}{fs}, a solver tolerance of $10^{-6}$~eV$^{1/2}$ and the electronic temperature of the labels. The centre of mass is held. The runs of 528 atoms, the charging run and the sweep use a Langevin thermostat at \SI{300}{K} with a friction of 2~ps$^{-1}$ (10~ps$^{-1}$ in the first \SI{2}{ps} of each run of 528 atoms), whereas the runs for the spectrum last \SI{10}{ps} and have no thermostat. In the circuit $R_{\mathrm s}=7\times10^7~\Omega$ per cell, without thermal noise of its own, and the source holds each level for \SI{8}{ps}. The sweep runs linearly from $-4.75$ to $+1.3$, to $-10.5$ and back to \SI{$-4.75$}{eV} in 7.5, 15 and \SI{7.5}{ps}. We exclude the first \SI{5}{ps} from averages of the 528-atom runs and obtain the mean fixed-atom capacitance $C_0$ by averaging $\partial n/\partial\mu|_{\mathbf x}$ over 49 frames. The control with fixed atoms puts $\langle\partial n/\partial\mu|_{\mathbf x}\rangle$ in place of $C$ in equation~(\ref{eq:rc}), in $\mu_{\mathrm c}=\mu-\langle n\rangle/C$ as well. The runs at $-2.4$ and \SI{$-2.0$}{eV} start from the last frame of the run at \SI{$-2.2$}{eV} with new velocities. We average them from 5 to 40 and from 5 to \SI{102}{ps}, respectively. The first run ends when a water molecule rotates far enough for a hydrogen atom to enter the barrier before the gate. Their predicted means are $\langle n\rangle\mp4C\times\SI{0.2}{eV}$, where $\langle n\rangle$ is the mean number of excess electrons of the full cell and $C$ the capacitance per 132 atoms, both from the run at \SI{$-2.2$}{eV}. We estimate standard errors by jackknife over five blocks of \SI{19}{ps} for the central run and over three and ten blocks for the runs at $-2.4$ and \SI{$-2.0$}{eV}, respectively. The blocks are longer than the slowest motion observed in $n(t)$. In the charging run and in the sweep one water molecule splits near \SI{3}{ps}. The spectra are Welch averages of the power spectra of the electron number and of the mass-weighted velocities of Ti, O and H, over windows of \SI{2.5}{ps} sampled every \SI{2.5}{fs}. A proton counts as transferred when another oxygen atom has been its nearest for \SI{50}{fs}. Supplementary Table~\ref{stab:runs} lists the runs, and Supplementary Note~7 derives equations~(\ref{eq:fluct}) and~(\ref{eq:rc}).

\subsection*{Other frameworks}
To compare charge response on the same films, we trained the seven other frameworks from random weights on the three charge states of the same 316 films and evaluated them on the 36 validation films. We used a cutoff of \SI{6}{\AA}, double precision and the authors' settings except where specified below. Energies, forces and, where the loss has a term for it, the chemical potential or the electron number are the labels, with $z$ measured from the gate and $\mu$ from the potential energy of an electron at the gate, as for BFE. The code of MACE-QEq and MACE-SCF treats a film with an open boundary and a uniform background, which we replaced by the sheet of opposite charge at the gate. The given $n$ or $\mu$ is the only label that enters an evaluation. BFE is also trained on the bands, potentials and populations of the neutral films, and the short-range network of ICTC-VoltH reads the features of the Hamiltonian network and runs 1,000 epochs. With the same training labels, BFE also gives a straight charging curve at fixed geometry when the band edges coincide and the two densities of states are equal (Supplementary Table~\ref{stab:quadtio}).

CP-MACE, the CP-MLFF of ref.~\citenum{wang2025cp}, was trained with the public code, $128\times0e+128\times1o$ features (degree and parity), weights of energy, force and chemical potential of 1:100:10, batches of four states and 300 epochs. The public code excludes the final layer predicting the chemical potential from the optimizer. We include this layer and add the second stage of MACE for the last quarter of the epochs (energy weight 1000, learning rate $10^{-3}$). As published, the errors at given $n$ are \SI{129}{meV\,\AA$^{-1}$} and \SI{67}{meV} per atom instead of 107 and 3.0. The predicted chemical potential does not always rise with the electron number. Between $-1.3$ and 1.3 electrons (roots bracketed at intervals of 0.05) the DFT chemical potential of a charged validation film belongs to two electron numbers in 20 of 72 cases and to none in 8. We select the solution of smallest magnitude, which is also the one nearest to DFT in every case. With the published code these two choices agree in 98 of 100 cases, and the table reports the solution nearest to DFT. Errors at given $\mu$ cover the 100 states with a solution, on which those of ICTC-VoltH are \SI{60}{meV\,\AA$^{-1}$}, \SI{1.3}{meV} per atom and 0.029 electrons. The dynamics follows the solution from step to step and, where it ends, goes on from the nearest one between $-2.5$ and 2.5 electrons. As published, the model completes the charging run, with up to 1.12 electrons at the second level and a conserved energy that drifts by \SI{54}{meV} per atom.

PE-MACE\cite{zhou2026pe} uses the public code with the same features and the chemical potential as a scalar on every atom, and is trained on $\Omega$ and forces for 300 epochs, with a weight of the energy of 1000 after $15\%$ of them. It has no output for the charge, so we take $n=-\partial\Omega/\partial\mu$ by automatic differentiation. On nine frames of the charging run $n$ has its maximum, 0.23 to 0.27 electrons, near \SI{$-1.6$}{eV}, and at \SI{$+0.6$}{eV} the model gives 0.31 to 0.38 holes.

GC-MACE\cite{pope2026} was rewritten after the paper in the code of MACE v0.3.10, with $128\times0e+128\times1o+128\times2e$ features and two layers. The electron chemical potential passes through two linear layers of width 1,024 with a SiLU between them, followed by a projection to 128 channels and a second SiLU. The resulting embedding is added to the first scalar features of every atom. GC-MACE derives both $\mathbf F$ and $n=-\partial\Omega/\partial\mu$ from the same $\Omega$. Loss weights and learning rates are those of the paper's model of acidified water, with $\Omega$ per atom, force and electron number per atom weighted $1:10:1.613\times10^5$ in the first 150 epochs and $1:100:1.613\times10^6$ in another 150, at learning rates of $5\times10^{-3}$ and $10^{-3}$. We gave the embedding of the chemical potential a tenth of these rates and used batches of two. For 16 of the 72 charged validation states, no chemical potential between $-14$ and \SI{4}{eV} reproduces the DFT electron number. The charging run ends at \SI{8.7}{ps} because the circuit requires more than the maximum of 0.35 electrons that GC-MACE predicts for that geometry.

MACE-QEq\cite{baldwin2026} uses the public code with $128\times0e+128\times1o$ features and Gaussian charges of width \SI{1.0}{\AA} with learned hardness. The weights of energy per atom, force and $\mu$ are 10:100:10 and, in the last third of 300 epochs, 1000:100:10, at learning rates of $5\times10^{-3}$ and $10^{-3}$.

MACE-SCF, the fixed-point model of ref.~\citenum{baldwin2026}, named after its code, uses the public code with $64\times0e+64\times1o$ features, charges and dipoles of width \SI{1.5}{\AA}, field features of widths 1.5 and \SI{3.0}{\AA}, and the loss and schedule of MACE-QEq. It was trained on its self-consistent state, with the gradient through the linearized fixed point and no label at the start. The charge update of the public default is linear in the potential, so the fixed point is one linear system, which we solve to $10^{-9}$ by the generalized minimal residual method, with forces from the adjoint system.

MACE-POLAR, the architecture of MACE-POLAR-1\cite{batatia2026polar}, uses the public code of MACE v0.3.17 with the gate of our DFT calculations and starts from random weights, with $128\times0e+128\times1o$ features, two layers, charges and dipoles of width \SI{1.5}{\AA}, field features of widths 1.5 and \SI{3.0}{\AA}, two field updates and the non-local energy. The weights of energy per atom and force are 10:100 and, in the last third of 300 epochs, 1000:100, at learning rates of $5\times10^{-3}$ and $10^{-3}$ and with batches of four. We train the model on energies and forces at given electron number and obtain its chemical potential by automatic differentiation, $\mu=\partial E/\partial n$. At given $\mu$ we solve this equation for the electron number.

TCCP-MLP\cite{song2026} was rewritten in PyTorch after the paper and the published TiO$_2$ network, which the rewrite evaluates on the authors' 198 DFT frames to \SI{0.9}{meV} per atom and \SI{78}{meV\,\AA$^{-1}$}. It keeps their fingerprints, network size (96, 16), loss (energy and force 100:1) and optimizer (the quasi-Newton method L-BFGS over all states, \num{20000} iterations).

For each framework we repeat the charging run and sweep of film W112 with the same initial positions, velocities, random numbers, time step, thermostat and driving programme. The charging runs also share the same source and resistance. We advance the circuit charge by the two-step Adams--Bashforth formula for the seven comparison frameworks and by the implicit step below equation~(\ref{eq:circuit}) for ICTC-VoltH. The runs of \SI{10}{ps} at $n=0$ and at \SI{$-2.2$}{eV} use the same thermostat, whereas those of ICTC-VoltH are the equilibrated runs without one. We stop a run when the temperature exceeds \SI{5000}{K}, when no electron number gives the imposed chemical potential or, in the circuit, when no chemical potential gives the required electron number. We report the first occurrence of a force above \SI{50}{eV\,\AA$^{-1}$}, a temperature above \SI{1000}{K}, an inaccessible chemical potential or an inaccessible electron number.

\subsection*{DFT calculations}
All labels, for every framework, come from ABACUS\cite{li2016}, version 3.10.1 for TiO$_2$/water and 3.8.3 for WSe$_2$ and Bi$_2$Te$_3$, with the Perdew--Burke--Ernzerhof (PBE) functional\cite{perdew1996}, optimized norm-conserving Vanderbilt pseudopotentials\cite{hamann2013}, numerical atomic orbitals (cutoff radius $8\,a_0$, and $7\,a_0$ for O, with $4s2p2d1f$ for W and Ti, $2s2p2d1f$ for Se, Bi and Te, $2s2p1d$ for O and $2s1p$ for H), an energy cutoff of \SI{100}{Ry} for the real-space grid and Fermi--Dirac smearing. The excess charge is compensated by the gate, a charged plane in the vacuum, with a potential barrier of \SI{0.2}{Ry} in front of it and a dipole correction\cite{bengtsson1999,brumme2014}. For WSe$_2$ we omit spin--orbit coupling and use a smearing of \SI{0.01}{Ry} and $2\times2\times1$ $k$ points. The DFT calculations include D3(BJ) dispersion for some films and omit it for others. In both cases the short-range network learns energies without dispersion, and we add $E_{\mathrm{D3}}$ analytically. Bi$_2$Te$_3$ has spin--orbit coupling and no dispersion correction, with a smearing of \SI{0.01}{Ry} and $2\times2\times1$ $k$ points. TiO$_2$/water uses the PBE$+U$ method\cite{dudarev1998} with an effective Hubbard parameter $U=4.2$~eV on Ti $3d$, D3(BJ), a smearing of \SI{0.0015}{Ry} and $\Gamma$-centred meshes from $1\times2\times1$ to $2\times3\times1$ according to the cell. The labels at \SI{0.025}{eV} use the neutral Hamiltonian on a denser mesh, without a new self-consistent calculation, with its bands filled rigidly. The atoms' shares are Mulliken populations of the change from the neutral occupation at the smearing of the calculation, and for the gapless Bi$_2$Te$_3$ films most of this change comes from the change of temperature.

\section*{Data and code availability}
The code of ICTC-VoltH, the trained models, the DFT data and the trajectories are available from the corresponding authors on reasonable request.

\setlength{\bibsep}{4pt plus 1pt}

\clearpage
\section*{Supplementary Information}
\setcounter{table}{0}\setcounter{figure}{0}\renewcommand{\tablename}{Supplementary Table}\renewcommand{\figurename}{Supplementary Figure}\renewcommand{\theHtable}{S\arabic{table}}\renewcommand{\theHfigure}{S\arabic{figure}}

\begin{table}[!htb]\centering\small
\caption{\textbf{Predicted Hamiltonians of unseen films.} The table covers all WSe$_2$ and Bi$_2$Te$_3$ films held out from training the $H_0$ network. Elements gives the root-mean-square error of matrix elements within \SI{8}{\AA}. Levels gives the standard deviation of the level errors about their mean shift on the $2\times2$ mesh of the cell, from \SI{1}{eV} below the valence edge to \SI{1}{eV} above the conduction edge. Shift is the mean level error before alignment. Gap is the predicted band gap. A negative gap indicates band overlap on this mesh. The Bi$_2$Te$_3$ calculations include spin--orbit coupling and use spinor orbitals.}\label{stab:bands}
\begin{tabular}{@{}rlrrrrrrr@{}}\toprule
 & Film & Atoms & Orbitals & Elements & Levels & Shift & DFT gap & Gap \\
 & & & & (meV) & (meV) & (meV) & (eV) & (eV) \\ \midrule
1 & WSe$_2$, corrugated & 75 & 1925 & 1.31 & 6.1 & 29 & 1.733 & 1.732 \\
2 & WSe$_2$, strained & 75 & 1925 & 1.82 & 4.4 & 6 & 1.659 & 1.658 \\
3 & WSe$_2$, strained & 75 & 1925 & 1.31 & 3.7 & $-$2 & 1.589 & 1.590 \\
4 & WSe$_2$, strained & 75 & 1925 & 1.49 & 3.3 & 4 & 1.286 & 1.271 \\
5 & WSe$_2$, strained & 75 & 1925 & 1.14 & 3.1 & $-$9 & 1.691 & 1.692 \\
6 & WSe$_2$, dynamics & 75 & 1925 & 1.46 & 2.6 & 1 & 1.489 & 1.489 \\
7 & WSe$_2$, dynamics & 75 & 1925 & 1.35 & 2.5 & 8 & 1.514 & 1.510 \\
8 & WSe$_2$, dynamics & 75 & 1925 & 1.53 & 2.7 & 11 & 1.489 & 1.493 \\
9 & WSe$_2$, dynamics & 75 & 1925 & 1.56 & 2.5 & 6 & 1.368 & 1.368 \\
10 & WSe$_2$, stretched & 75 & 1925 & 1.95 & 4.1 & 11 & 1.154 & 1.147 \\
11 & WSe$_2$, missing Se & 74 & 1900 & 2.09 & 6.1 & 0 & 1.064 & 1.091 \\
12 & WSe$_2$, bilayer & 96 & 2464 & 1.68 & 3.5 & 29 & 1.450 & 1.435 \\
13 & WSe$_2$, bilayer & 96 & 2464 & 2.75 & 5.6 & $-$20 & 1.120 & 1.134 \\
14 & Bi$_2$Te$_3$, displaced & 90 & 4500 & 1.35 & 3.5 & 46 & $-$0.183 & $-$0.183 \\
15 & Bi$_2$Te$_3$, displaced & 90 & 4500 & 2.66 & 3.5 & 110 & $-$0.108 & $-$0.107 \\
16 & Bi$_2$Te$_3$, displaced & 90 & 4500 & 1.67 & 2.9 & 61 & $-$0.151 & $-$0.147 \\
17 & Bi$_2$Te$_3$, displaced & 90 & 4500 & 2.00 & 2.9 & 76 & $-$0.135 & $-$0.135 \\ \bottomrule
\end{tabular}
\end{table}

\begin{table}[!htb]\centering\small
\caption{\textbf{Time and peak GPU memory for complete spinor Hamiltonians.} Each batch contains disconnected copies of one fixed Bi$_2$Te$_3$ film with 90 atoms, \num{3420} spinor orbitals, \num{3532} directed edges and a hard cutoff of \SI{7.2}{\AA}. Atom and orbital counts are batch totals. Each program returns the complete Hamiltonian on one \SI{40}{GB} A100 GPU. Times are medians after warm-up, excluding setup and compilation. DeepH-E3 and ICTC used ten warm-up calls and nine timed calls. JAX used three warm-up calls and seven timed calls in each of two independent processes. A training step includes prediction, evaluation of the loss over all labelled Hamiltonian elements, backpropagation and an Adam step. The timing runs used a learning rate of zero for DeepH-E3 and ICTC and $2\times10^{-3}$ for JAX. For JAX we differentiated the Hamiltonian output using the same masked mean squared modulus of the error as for ICTC. Memory is the peak allocated to tensors by PyTorch for DeepH-E3 and ICTC and the peak occupied by live buffers over the full JAX process. These figures exclude unused allocator reserves. JAX preallocated 75\% of device memory. Ratios use the unrounded measurements. The columns compare the original DeepH-E3 code\cite{gong2023}, the natively initialized Sparrow model in DeepH-pack\cite{li2026pack} compiled with JAX, and our optimized eager ICTC implementation of the DeepH-E3 Bi$_2$Te$_3$ reference layout. Dashes indicate unavailable timings. DeepH-E3 ran out of memory during training at 450 atoms and on the first prediction at \num{2790} atoms. With its default memory pool, JAX failed to allocate memory at \num{1440} atoms in training and \num{14400} in prediction. We did not time JAX at \num{2700} atoms.}\label{stab:speed}
\begin{tabular}{@{}lrrrrrrrr@{}}\toprule
 & & & \multicolumn{2}{c}{DeepH-E3} & \multicolumn{2}{c}{DeepH-pack, JAX} & \multicolumn{2}{c}{ICTC} \\
 & Atoms & Orbitals & (ms) & (GiB) & (ms) & (GiB) & (ms) & (GiB) \\ \midrule
Training step & \num{90} & \num{3420} & \num{556} & 7.1 & 75.4 & 2.5 & \num{122} & 0.63 \\
 & \num{180} & \num{6840} & \num{705} & 14.0 & \num{107} & 4.3 & \num{128} & 1.2 \\
 & \num{360} & \num{13680} & \num{1199} & 27.5 & \num{220} & 7.9 & \num{157} & 2.4 \\
 & \num{720} & \num{27360} & -- & -- & \num{444} & 17.2 & \num{244} & 4.7 \\ \midrule
Prediction & \num{90} & \num{3420} & \num{127} & 1.2 & 19.3 & 0.44 & 23.3 & 0.16 \\
 & \num{180} & \num{6840} & \num{176} & 2.4 & 32.3 & 0.82 & 23.3 & 0.29 \\
 & \num{360} & \num{13680} & \num{362} & 4.8 & 78.5 & 1.3 & 27.2 & 0.53 \\
 & \num{720} & \num{27360} & \num{885} & 9.5 & \num{187} & 2.2 & 39.3 & 1.0 \\
 & \num{1440} & \num{54720} & \num{2176} & 19.0 & \num{403} & 4.2 & 61.1 & 2.0 \\
 & \num{2700} & \num{102600} & \num{4444} & 35.5 & -- & -- & \num{111} & 3.8 \\
 & \num{5760} & \num{218880} & -- & -- & \num{1666} & 14.1 & \num{233} & 7.9 \\
 & \num{11520} & \num{437760} & -- & -- & \num{3405} & 25.8 & \num{487} & 15.6 \\
 & \num{14400} & \num{547200} & -- & -- & -- & -- & \num{633} & 19.4 \\
\bottomrule\end{tabular}\end{table}

\begin{table}[!htb]\centering\small
\caption{\textbf{Convergence of the solver} from a cold start (each local level at the midpoint between the atom's band edges, no dipoles), for all validation films, each at its three electron numbers and at the three DFT values of $\mu$, with a tolerance of $10^{-6}$ eV$^{1/2}$. Iterations and products with the electrostatic matrix are given as median / largest.}\label{stab:solve}
\begin{tabular}{@{}lrrrrrr@{}}\toprule
& solves & failures & Newton steps & products & solves with a shortened step & largest level residual (eV) \\ \midrule
WSe$_2$ & 78 & 0 & 4.0 / 6 & 30.5 / 45 & 18 & $5.2\times10^{-6}$ \\
Bi$_2$Te$_3$ & 24 & 0 & 6.5 / 9 & 61.5 / 78 & 1 & $2.5\times10^{-6}$ \\
TiO$_2$/water & 216 & 0 & 7.0 / 14 & 45.0 / 106 & 89 & $4.7\times10^{-6}$ \\
\bottomrule\end{tabular}\end{table}

\begin{table}[!htb]\centering\small
\caption{\textbf{Forces against finite differences.} We compare the negative directional derivative of the energy at given $n$ or of the grand potential at given $\mu$ with a central difference along the same random unit vector in coordinate space. The step is \SI{0.01}{\AA}, and both values are in meV\,\AA$^{-1}$. The discrepancies arise mainly from rounding in the single-precision networks. For D159, the largest discrepancy in the BFE calculations falls in double precision as the square of the step, reaching \SI{$1\times10^{-3}$}{meV\,\AA$^{-1}$} at \SI{0.005}{\AA}.}\label{stab:fd}
\begin{tabular}{@{}llrrr@{}}\toprule
Film & Condition & $n$ & force & finite difference \\ \midrule
\multicolumn{5}{@{}l}{\emph{BFE with the long-range term of equation~(\ref{eq:lr})}} \\
TiO$_2$/water, W112 & $\mu=-4.6$ eV & $0.000$ & $14.766$ & $14.767$ \\
TiO$_2$/water, W112 & $\mu=-3.75$ eV & $0.004$ & $15.480$ & $15.481$ \\
TiO$_2$/water, W112 & $n=0.1$ & $0.100$ & $19.137$ & $19.136$ \\
TiO$_2$/water, G102 & $\mu=-3$ eV & $0.112$ & $-29.876$ & $-29.877$ \\
TiO$_2$/water, G102 & $n=0$ & $0.000$ & $-24.739$ & $-24.742$ \\
TiO$_2$/water, D159 & $\mu=-3$ eV & $0.433$ & $121.014$ & $121.048$ \\
TiO$_2$/water, D159 & $n=-0.1$ & $-0.100$ & $-11.087$ & $-11.090$ \\
WSe$_2$, W085 & $\mu=-4.5$ eV & $0.009$ & $0.651$ & $0.651$ \\
WSe$_2$, W085 & $\mu=-3.9$ eV & $0.066$ & $4.893$ & $4.892$ \\
WSe$_2$, W085 & $n=0.1$ & $0.100$ & $7.715$ & $7.714$ \\
Bi$_2$Te$_3$, S077 & $\mu=-4.7$ eV & $0.009$ & $-12.799$ & $-12.800$ \\
Bi$_2$Te$_3$, S077 & $n=0.1$ & $0.100$ & $-9.611$ & $-9.612$ \\
\midrule
\multicolumn{5}{@{}l}{\emph{ICTC-VoltH, equation~(\ref{eq:total})}} \\
TiO$_2$/water, W112 & $\mu=-4.6$ eV & $0.000$ & $-1206.78$ & $-1206.75$ \\
TiO$_2$/water, W112 & $\mu=-3.75$ eV & $0.004$ & $-1206.06$ & $-1206.09$ \\
TiO$_2$/water, W112 & $n=0.1$ & $0.100$ & $-1202.41$ & $-1202.49$ \\
TiO$_2$/water, G102 & $\mu=-3$ eV & $0.112$ & $268.86$ & $268.96$ \\
TiO$_2$/water, G102 & $n=0$ & $0.000$ & $274.00$ & $273.84$ \\
TiO$_2$/water, D159 & $\mu=-3$ eV & $0.433$ & $141.60$ & $141.62$ \\
\bottomrule\end{tabular}\end{table}

\begin{table}[!htb]\centering\footnotesize\setlength{\tabcolsep}{3.5pt}
\caption{\textbf{Electronic dielectric constants of the oxide and the water in fourteen neutral TiO$_2$ films in an external field of \SI{0.05}{eV\,\AA$^{-1}$}.} A, anatase, R, rutile. Training marks films whose charged states without applied field BFE was trained on. Thickness and density $\rho$ refer to the water. The quadratic control uses the same network with coincident band edges and equal densities of states. The BFE predictions were recorded before the DFT calculations. Errors are the signed deviations of BFE from DFT. The last two films have gaps of 0.87 and \SI{0.33}{eV}, across which the field moves charge, and do not enter the means. Their values combine both directions of the field. For the water of K132 the two directions give 1.82 and 2.72 in DFT, 1.96 and 2.80 in BFE and 2.73 for both in the quadratic control.}\label{stab:diel}
\begin{tabular}{@{}lllrrrrrrrrrrr@{}}\toprule
 & & & & \multicolumn{4}{c}{$\varepsilon_\infty$ of the oxide} & \multicolumn{6}{c}{water} \\ \cmidrule(lr){5-8}\cmidrule(l){9-14}
Film & Face & Set & Atoms & DFT & BFE & quadr. & error (\%) & (\AA) & $\rho$ (g\,cm$^{-3}$) & DFT & BFE & quadr. & error (\%) \\ \midrule
W112 & A(001) & unseen & 132 & 5.14 & 5.44 & 6.44 & 5.8 & -- & -- & -- & -- & -- & -- \\
W107 & A(001) & unseen & 132 & 5.19 & 5.45 & 6.36 & 4.9 & -- & -- & -- & -- & -- & -- \\
D175 & A(100) & unseen & 135 & 5.39 & 5.34 & 7.10 & $-$0.9 & -- & -- & -- & -- & -- & -- \\
M138 & R(100) & unseen & 189 & 5.96 & 5.87 & 7.19 & $-$1.5 & -- & -- & -- & -- & -- & -- \\
G139 & R(100) & unseen & 189 & 5.98 & 6.00 & 6.91 & 0.3 & -- & -- & -- & -- & -- & -- \\
G167 & R(100) & unseen & 243 & 6.04 & 5.91 & 7.84 & $-$2.1 & 6.9 & 1.13 & 1.76 & 1.73 & 2.08 & $-$1.9 \\
K103 & A(101) & unseen & 300 & 5.60 & 5.13 & 8.64 & $-$8.4 & 19.5 & 1.18 & 1.88 & 1.85 & 2.43 & $-$1.7 \\
K134 & A(101) & unseen & 300 & 5.74 & 5.18 & 10.58 & $-$9.7 & 20.5 & 1.11 & 1.77 & 1.75 & 3.27 & $-$0.9 \\
K117 & R(011) & training & 300 & 6.71 & 6.20 & 7.71 & $-$7.5 & 12.5 & 1.06 & 1.72 & 1.71 & 2.01 & $-$0.6 \\
K120 & R(110) & training & 273 & 4.30 & 4.96 & 5.47 & 15.3 & 13.7 & 1.02 & 1.70 & 1.67 & 2.15 & $-$2.0 \\
K108 & R(110) & training & 276 & 4.91 & 5.58 & 6.48 & 13.6 & 14.4 & 1.03 & 1.72 & 1.73 & 2.25 & 0.4 \\
K114 & A(101) & training & 312 & 5.68 & 4.96 & 9.27 & $-$12.7 & 17.8 & 1.45 & 2.09 & 2.13 & 2.48 & 2.2 \\
\midrule
mean $|$error$|$ (\%) & & & & & 6.9 & 35.1 & & & & & 1.4 & 32.2 & \\ \midrule
F144 & R(100) & unseen & 243 & 6.30 & 6.60 & 7.80 & 4.9 & 7.2 & 1.13 & 1.71 & 1.68 & 1.78 & $-$1.6 \\
K132 & R(011) & training & 291 & 7.26 & 7.98 & 8.36 & 9.9 & 12.6 & 1.15 & 2.18 & 2.31 & 2.73 & 5.9 \\
\bottomrule
\end{tabular}
\end{table}

\begin{table}[!htb]\centering\small
\caption{\textbf{Potential drop across the films of Supplementary Table~\ref{stab:diel} in the same field.} The bounds give the extent of each medium along the surface normal. The drop is taken between the lowest and the highest atom. The last two columns give the root-mean-square error of the local field as a percentage of the applied field.}\label{stab:drop}
\begin{tabular}{@{}lccrrrrrrr@{}}\toprule
 & \multicolumn{2}{c}{bounds (\AA)} & \multicolumn{3}{c}{drop (V)} & \multicolumn{2}{c}{error (\%)} & \multicolumn{2}{c}{local field (\%)} \\ \cmidrule(lr){2-3}\cmidrule(lr){4-6}\cmidrule(lr){7-8}\cmidrule(l){9-10}
Film & oxide & water & DFT & BFE & quadr. & BFE & quadr. & BFE & quadr. \\ \midrule
W112 & 9.77--15.39 & -- & 0.207 & 0.198 & 0.190 & $-$4.3 & $-$8.2 & 2.2 & 3.1 \\
W107 & 10.41--15.84 & -- & 0.235 & 0.226 & 0.221 & $-$3.9 & $-$5.9 & 2.4 & 2.8 \\
D175 & 7.60--18.80 & -- & 0.166 & 0.163 & 0.134 & $-$1.5 & $-$19.2 & 1.9 & 5.1 \\
M138 & 9.67--19.63 & -- & 0.177 & 0.178 & 0.162 & 0.2 & $-$8.7 & 1.6 & 3.0 \\
G139 & 8.09--17.91 & -- & 0.180 & 0.177 & 0.166 & $-$1.7 & $-$7.8 & 1.8 & 2.5 \\
G167 & 8.69--18.57 & 22.57--25.00 & 0.302 & 0.297 & 0.248 & $-$1.6 & $-$17.8 & 2.1 & 6.0 \\
K103 & 26.72--39.78 & 7.73--22.72 & 0.663 & 0.672 & 0.493 & 1.4 & $-$25.7 & 2.3 & 10.2 \\
K134 & 27.84--40.72 & 7.85--23.84 & 0.716 & 0.721 & 0.400 & 0.8 & $-$44.2 & 2.5 & 19.2 \\
K117 & 20.46--23.76 & 8.44--16.46 & 0.405 & 0.399 & 0.343 & $-$1.4 & $-$15.1 & 1.9 & 7.1 \\
K120 & 21.25--27.32 & 8.01--17.25 & 0.526 & 0.515 & 0.420 & $-$2.1 & $-$20.1 & 2.5 & 9.9 \\
K108 & 22.15--27.41 & 8.30--18.15 & 0.512 & 0.490 & 0.388 & $-$4.2 & $-$24.1 & 2.8 & 11.5 \\
K114 & 25.42--38.94 & 8.10--21.42 & 0.566 & 0.567 & 0.436 & 0.1 & $-$23.0 & 2.6 & 8.2 \\
\midrule
mean $|$error$|$ & & & & & & 1.9 & 18.3 & 2.2 & 7.4 \\ \midrule
F144 & 14.71--24.51 & 8.02--10.71 & 0.312 & 0.304 & 0.280 & $-$2.6 & $-$10.2 & 1.9 & 3.4 \\
K132 & 19.66--22.90 & 7.55--15.66 & 0.348 & 0.320 & 0.280 & $-$8.2 & $-$19.5 & 3.4 & 7.8 \\
\bottomrule
\end{tabular}
\end{table}

\begin{table}[!htb]\centering\small
\caption{\textbf{Excess electron number at fixed chemical potential.} We solve the BFE equations at the DFT chemical potentials $\mu(q_-)$, $\mu(0)$, $\mu(q_+)$ of every validation film, and the error is taken against the electron number of the DFT calculation. Percentages refer to $|q_\pm|$ of the film, and RMS is the root mean square.}\label{stab:nmu}
\begin{tabular}{@{}lrrrrrrr@{}}\toprule
& & \multicolumn{4}{c}{charged films} & \multicolumn{2}{c}{neutral films} \\
& films & RMS ($e$) & largest ($e$) & RMS (\%) & median (\%) & below $0.001\,e$ & largest ($e$) \\ \midrule
WSe$_2$ & 13 & 0.0014 & 0.005 & 0.9 & 0.3 & 11 & 0.003 \\
Bi$_2$Te$_3$ & 4 & 0.0028 & 0.005 & 1.9 & 1.6 & 1 & 0.004 \\
TiO$_2$/water & 36 & 0.0273 & 0.109 & 11.1 & 2.5 & 23 & 0.045 \\
\bottomrule\end{tabular}

\end{table}

\begin{table}[!htb]\centering\small
\caption{\textbf{The same network with and without a gap, TiO$_2$/water.} Both models were trained from random weights on the same 316 films with the same seed, labels, loss weights, batch and 300 epochs. In the quadratic control $\Delta_i=0$ and $a_i=0$ on every atom, and both averaged edges are replaced by their mean, so the total energy $E(n)$ is an exact parabola (checked to $4\times10^{-6}$~eV up to 0.4 electrons). Errors are root mean squares over films unless otherwise stated.}\label{stab:quadtio}
\begin{tabular}{@{}lrrrr@{}}\toprule
 & \multicolumn{2}{c}{316 training films} & \multicolumn{2}{c}{36 validation films} \\
 & quadratic control & BFE & quadratic control & BFE \\ \midrule
Neutral film, $\mu(0)$, mean absolute error (meV) & 126 & 51 & 168 & 153 \\
Chemical potential $\mu$, mean absolute error (meV) & 213 & 49 & 300 & 133 \\
\quad median absolute error & 143 & 38 & 178 & 60 \\
\quad root mean square & 297 & 65 & 442 & 251 \\
Path-averaged chemical potential (meV) & 348 & 53 & 436 & 264 \\
Joint error, median over the films (meV) & 438 & 71 & 567 & 115 \\
Force change (meV\,\AA$^{-1}$) & 40.8 & 21.1 & 58.5 & 39.1 \\
Curvature ratio $\mathcal R$, median & 0.500 & 0.601 & 0.500 & 0.612 \\
Films below the quadratic floor & 0 & 293 & 0 & 28 \\
\midrule
DFT, $\mathcal R$, median & \multicolumn{2}{c}{0.610} & \multicolumn{2}{c}{0.619} \\
\bottomrule
\end{tabular}
\end{table}

\begin{table}[!htb]\centering\small
\caption{\textbf{Quadratic control and BFE on the same 78 training and 13 validation films of WSe$_2$.} Both were trained from random weights with the same seed, network size, electrostatics, batch and learning rates. The table lists the settings that differ and reports root-mean-square errors over films unless stated otherwise. The electronic temperature of the labels rounds the charging plateau of WSe$_2$. The quadratic control trained on $\mu$ is nearly as accurate as BFE in $\mu$ at these charges but three times less accurate in the path-averaged chemical potential.}\label{stab:quad}
\begin{tabular}{@{}lrr@{}}\toprule
 & quadratic control & BFE \\ \midrule
Epochs & 150 & 300 \\
Weight of the force change & 1111 & 300 \\
Labels $\bar\mu_\pm$, half the electron--hole response difference, low-temperature rigid filling & no & yes \\
Bond term between charges & yes & no \\ \midrule
Validation: $\mu$, mean absolute error (meV) & 10.8 & 8.9 \\
Validation: $\mu$, root mean square (meV) & 14.5 & 14.0 \\
Validation: $\bar\mu_\pm$ (meV) & 40.4 & 13.0 \\
Validation: force change (meV\,\AA$^{-1}$) & 2.40 & 2.52 \\ \bottomrule
\end{tabular}
\end{table}

\begin{table}[!htb]\centering\small
\caption{\textbf{Data.} Every film has three DFT charge states with $q_-<0$, $0$ and $q_+>0$ excess electrons, and in 217 of the TiO$_2$/water films $q_+\ne-q_-$. For RMS forces we average squared components within each film, then average over films and take the square root. We group the TiO$_2$/water structures of ref.~\citenum{zeng2023} by facet, termination and thickness. There are 110 groups in training and 13 in validation, of which 11 groups comprising 31 films are absent from training. A test set was set aside before training and stays sealed.}\label{tab:data}
\begin{tabular}{@{}lrrr@{}}
\toprule
 & WSe$_2$ & Bi$_2$Te$_3$ & TiO$_2$/water \\
\midrule
Films, training / validation & 78 / 13 & 95 / 4 & 316 / 36 \\
Atoms per cell & 73--96 & 90 & 72--327 \\
Excess electrons $|q|$ per cell & 0.15 & 0.15 & 0.10--0.84 \\
Largest areal density of excess carriers ($10^{13}$ cm$^{-2}$) & 1.0 & 1.0 & 3.8 \\
$\mu$ of the neutral films (eV) & $-4.75$ to $-4.33$ & $-4.95$ to $-4.37$ & $-7.59$ to $-1.53$ \\
RMS force, neutral (eV\,\AA$^{-1}$) & 1.07 & 0.71 & 0.94 \\
RMS force change on charging (meV\,\AA$^{-1}$) & 4.1 & 6.6 & 109 \\
Electronic temperature (eV) & 0.136 & 0.136 & 0.020 \\
Spin--orbit coupling & no & yes & no \\
\bottomrule
\end{tabular}
\end{table}

\begin{table}[!htb]\centering\small
\caption{\textbf{Unseen WSe$_2$ films at up to three times the charge per cell of any training film.} The training films hold 0 or $\pm0.15$ excess electrons per cell. The density is that of 0.45 holes per cell in $10^{-3}$ per \AA$^2$. Errors in $\mu$ are mean absolute errors over the electron numbers 0 and $\pm0.15$ (trained), $\pm0.05$ and $\pm0.10$ (between) and $-0.45$, $-0.30$, $+0.225$ and $+0.30$ (beyond), for BFE (B) and for the quadratic control of Supplementary Table~\ref{stab:quad} (Q). The fits describe the eleven DFT values of each film by two bands with constant densities of states in series with a capacitance (bands) and by a straight line (line), with root-mean-square residuals. The last columns give the root-mean-square change of the force components against the neutral film at the four charges beyond the training range, and its error in BFE. The BFE predictions of each film were stored before its DFT calculations began. The last two rows give the means over the films and the root mean squares over all their states.}\label{stab:wide}
\setlength{\tabcolsep}{4pt}\begin{tabular}{@{}llrrrrrrrrrrr@{}}\toprule
 & & & \multicolumn{6}{c}{error in $\mu$ (meV)} & \multicolumn{2}{c}{fit to DFT} & \multicolumn{2}{c}{force change} \\
 & & & \multicolumn{2}{c}{trained} & \multicolumn{2}{c}{between} & \multicolumn{2}{c}{beyond} & \multicolumn{2}{c}{(meV)} & \multicolumn{2}{c}{(meV\,\AA$^{-1}$)} \\
\cmidrule(lr){4-5}\cmidrule(lr){6-7}\cmidrule(lr){8-9}\cmidrule(lr){10-11}\cmidrule(l){12-13}
Film & kind & density & B & Q & B & Q & B & Q & bands & line & DFT & error \\ \midrule
W015 & corrugated & 1.92 & 2.2 & 20.7 & 2.0 & 88 & 2.8 & 425 & 0.20 & 141 & 7.9 & 2.2 \\
W041 & strained & 1.95 & 5.7 & 6.2 & 5.7 & 79 & 5.2 & 314 & 0.20 & 116 & 10.2 & 3.6 \\
W042 & strained & 1.95 & 1.5 & 15.6 & 1.2 & 52 & 5.0 & 287 & 0.14 & 93 & 8.4 & 2.8 \\
W043 & strained & 1.95 & 2.8 & 8.4 & 3.3 & 20 & 3.2 & 96 & 0.13 & 39 & 8.4 & 3.6 \\
W044 & strained & 1.93 & 4.4 & 6.8 & 4.0 & 73 & 7.9 & 320 & 0.17 & 113 & 8.5 & 2.6 \\
W066 & dynamics & 1.90 & 2.2 & 3.8 & 2.6 & 48 & 4.6 & 205 & 0.15 & 77 & 8.9 & 3.0 \\
W067 & dynamics & 1.90 & 8.0 & 9.0 & 8.3 & 56 & 5.3 & 230 & 0.18 & 87 & 10.8 & 3.5 \\
W068 & dynamics & 1.90 & 8.2 & 5.5 & 8.5 & 50 & 5.3 & 231 & 0.16 & 83 & 10.1 & 3.1 \\
W069 & dynamics & 1.90 & 10.1 & 2.3 & 13.3 & 38 & 12.9 & 184 & 0.21 & 67 & 11.8 & 4.4 \\
W078 & stretched & 1.81 & 2.2 & 2.1 & 1.9 & 8 & 2.8 & 88 & 0.13 & 29 & 9.4 & 4.7 \\
W085 & Se missing & 1.90 & 33.5 & 24.4 & 32.3 & 23 & 37.1 & 65 & 0.35 & 28 & 10.4 & 10.3 \\
W090 & bilayer & 3.02 & 17.7 & 18.7 & 18.2 & 46 & 18.7 & 202 & 1.99 & 78 & 9.2 & 2.8 \\
W094 & bilayer & 3.02 & 17.4 & 17.2 & 13.3 & 21 & 36.2 & 66 & 1.89 & 32 & 10.8 & 4.1 \\
\midrule
Mean & & & 8.9 & 10.8 & 8.8 & 46 & 11.3 & 209 & & & & \\
RMS & & & 14.0 & 14.5 & 13.3 & 54 & 19.7 & 264 & 0.78 & 83 & 9.7 & 4.4 \\
\bottomrule
\end{tabular}
\end{table}

\begin{table}[!htb]\centering\small
\caption{\textbf{Wall time of a complete step at fixed potential} (W112 repeated in the plane, $\mu=\SI{-2.2}{eV}$): neighbour lists, $H_0$ features and their derivatives, short-range network, two states of BFE, long-range term, dispersion and all forces, on one GPU.}\label{stab:cost}
\begin{tabular}{@{}lrrrrrr@{}}\toprule
Atoms & 132 & 264 & 528 & 792 & 1188 & 2112 \\ \midrule
NVIDIA RTX 4090 (ms) & 268 & 287 & 321 & 364 & 453 & \\
NVIDIA A100 (ms) & 214 & 229 & 287 & 347 & 446 & 712 \\ \bottomrule
\end{tabular}
\end{table}

\begin{table}[!htb]\centering\footnotesize\setlength{\tabcolsep}{3.4pt}
\caption{\textbf{Published frameworks trained on the same 316 TiO$_2$/water films.} Errors on the 36 validation films in three charge states, root mean squares except for $\mu$: forces $F$ (meV\,\AA$^{-1}$), energy at given $n$ and grand potential at given $\mu$ (meV per atom), $\mu$ at given $n$ (mean absolute error, eV), $n$ at given $\mu$ (electrons, charged states). For W112 we report the error in $n$ at the seven DFT states and the electrons taken up between $\mu=-5.2$ and \SI{$-4.0$}{eV}. For the two models whose chemical potential is not the derivative of their energy, we also report the largest difference between the finite-difference slope $\Delta E/\Delta n$ and $\mu$ from $-8.1$ to \SI{$-1.8$}{eV}. A 0 indicates consistency by construction. The dynamics columns give the time of the first failure defined in Methods, with c denoting completion of the full 24, 30, 10 and \SI{10}{ps}, respectively. At given $\mu$, CP-MACE has a solution for 100 of the 108 states. As published, the output layer predicting its chemical potential is not trained.}\label{stab:others}
\begin{tabular}{@{}l@{\hspace{5pt}}rrr@{\hspace{8pt}}rrr@{\hspace{8pt}}rrr@{\hspace{8pt}}rrrr@{}}\toprule
 & \multicolumn{3}{c}{given $n$} & \multicolumn{3}{c}{given $\mu$} & \multicolumn{3}{c}{W112, fixed atoms} & \multicolumn{4}{c}{dynamics (ps)} \\
 & $F$ & $E$ & $\mu$ & $F$ & $\Omega$ & $n$ & 7 states & in gap & $\frac{\Delta E}{\Delta n}-\mu$ & charging & sweep & $n=0$ & $-2.2$ eV \\ \midrule
ICTC-VoltH & 59.9 & 1.3 & 0.13 & 59.2 & 1.3 & 0.027 & 0.004 & $1.7\times10^{-7}$ & 0 & c & c & c & c \\
CP-MACE & 107.3 & 3.0 & 0.77 & 114.8 & 3.3 & 0.156 & 0.067 & 0.074 & 2.6 & 14.8 & 5.0 & c & c \\
\quad as published & 128.7 & 67.4 & 0.74 & 134.0 & 65.9 & 0.233 & 0.072 & 0.082 & 10.0 & c & 21.7 & -- & -- \\
PE-MACE & -- & -- & -- & 93.3 & 1.8 & 0.330 & 0.058 & 0.112 & 0 & 3.3 & c & c & c \\
GC-MACE & -- & -- & -- & 100.0 & 9.9 & 0.117 & 0.075 & 0.095 & 0 & 8.7 & c & c & c \\
MACE-QEq & 89.6 & 2.9 & 0.38 & 88.4 & 2.9 & 0.054 & 0.086 & 0.095 & 0 & 11.4 & 7.1 & c & c \\
MACE-SCF & 74.8 & 1.8 & 0.34 & 78.9 & 1.9 & 0.054 & 0.067 & 0.098 & 1.8 & c & c & c & c \\
MACE-POLAR & 48.2 & 1.1 & 0.70 & 63.1 & 2.0 & 0.295 & 0.127 & 0.081 & 0 & c & c & c & c \\
TCCP-MLP & 493.5 & 6.0 & 0.81 & 493.8 & 6.1 & 0.132 & 0.098 & 0.116 & 0 & 0.01 & 0.01 & 0.01 & 0.01 \\
\bottomrule
\end{tabular}
\end{table}

\begin{table}[!htb]\centering\small
\caption{\textbf{Published frameworks on seen and unseen films.} We report errors on the 316 training films (948 charge states) and the 36 validation films (108), root mean squares for forces and energies. We evaluate the models at the DFT electron number, except for PE-MACE and GC-MACE, which we evaluate at the DFT chemical potential with $\Omega$ in place of $E$. For $\mu$ we list the mean absolute error (MAE) and, over the 108 validation states, also the median absolute error and the root mean square. A single film, G102, holds half of the squared error of ICTC-VoltH in $\mu$.}\label{stab:othertrain}
\setlength{\tabcolsep}{4.5pt}\begin{tabular}{@{}lrrrrrrrr@{}}\toprule
 & \multicolumn{3}{c}{training films} & \multicolumn{5}{c}{validation films} \\
 & Forces & Energy & $\mu$, MAE & Forces & Energy & $\mu$, MAE & median & RMS \\
 & (meV\,\AA$^{-1}$) & (meV per atom) & (eV) & (meV\,\AA$^{-1}$) & (meV per atom) & (eV) & (eV) & (eV) \\ \midrule
ICTC-VoltH & 18.2 & 1.6 & 0.049 & 59.9 & 1.3 & 0.13 & 0.06 & 0.25 \\
CP-MACE & 47.4 & 2.9 & 0.011 & 107.3 & 3.0 & 0.77 & 0.53 & 1.09 \\
\quad as published & 101.7 & 82.2 & 0.40 & 128.7 & 67.4 & 0.74 & 0.55 & 0.97 \\
PE-MACE (given $\mu$) & 50.0 & 1.3 & -- & 93.3 & 1.8 & -- & -- & -- \\
GC-MACE (given $\mu$) & 58.2 & 12.6 & -- & 100.0 & 9.9 & -- & -- & -- \\
MACE-QEq & 59.2 & 3.4 & 0.16 & 89.6 & 2.9 & 0.38 & 0.28 & 0.50 \\
MACE-SCF & 55.5 & 2.0 & 0.12 & 74.8 & 1.8 & 0.34 & 0.27 & 0.44 \\
MACE-POLAR & 23.8 & 1.3 & 0.77 & 48.2 & 1.1 & 0.70 & 0.55 & 0.84 \\
TCCP-MLP & 482.4 & 4.5 & 0.81 & 493.5 & 6.0 & 0.81 & 0.64 & 1.03 \\ \bottomrule
\end{tabular}
\end{table}

\begin{table}[!htb]\centering\footnotesize\setlength{\tabcolsep}{2.9pt}
\caption{\textbf{Frames of the simulations in self-consistent DFT.} The frames come from the charging run and sweep of W112 in Fig.~\ref{fig:dyn}c,d. The $n$ columns compare the simulated electron number with that of DFT at the simulated $\mu$. At the simulated electron number, the $\mu$ columns compare the DFT and BFE chemical potentials with the Fermi level of the reconstructed Hamiltonian $H(n)$. The $E_{\mathrm v}^0$ and $E_{\mathrm c}^0$ columns compare DFT and reconstructed band edges after removing the charge at fixed positions. The charging energy is $\Delta E=E(n)-E(0)$. Energies are in eV, with the potential energy of an electron at the gate as reference. The last columns give the root-mean-square errors of the ICTC-VoltH force components without and with the charge (meV\,\AA$^{-1}$). The training films hold up to 0.49 electrons or holes on this area.}\label{stab:frames}
\begin{tabular}{@{}lrrrrrrrrrrrr@{\hspace{8pt}}rr@{}}\toprule
 & $t$ & \multicolumn{2}{c}{$n$ ($e$)} & \multicolumn{3}{c}{$\mu$} & \multicolumn{2}{c}{$E_{\mathrm v}^0$} & \multicolumn{2}{c}{$E_{\mathrm c}^0$} & \multicolumn{2}{c}{$\Delta E$} & \multicolumn{2}{c}{force error} \\
Run & (ps) & run & DFT & DFT & BFE & $H(n)$ & DFT & model & DFT & model & DFT & model & 0 & $n$ \\ \midrule
Charging & 4 & $+0.206$ & $+0.195$ & $-2.59$ & $-2.69$ & $-2.75$ & $-6.91$ & $-6.90$ & $-4.40$ & $-4.55$ & $-0.73$ & $-0.77$ & 57 & 59 \\
Charging & 8 & $+0.232$ & $+0.214$ & $-1.70$ & $-1.85$ & $-1.89$ & $-6.04$ & $-6.06$ & $-3.65$ & $-3.75$ & $-0.63$ & $-0.67$ & 56 & 60 \\
Charging & 12 & $+0.622$ & $+0.594$ & $0.55$ & $0.30$ & $0.08$ & $-7.44$ & $-7.67$ & $-5.16$ & $-5.36$ & $-1.46$ & $-1.56$ & 66 & 81 \\
Charging & 16 & $+0.645$ & $+0.613$ & $0.78$ & $0.50$ & $0.33$ & $-6.72$ & $-6.85$ & $-5.08$ & $-5.39$ & $-1.41$ & $-1.54$ & 58 & 78 \\
Charging & 17 & $+0.282$ & $+0.267$ & $-1.69$ & $-1.82$ & $-1.90$ & $-6.65$ & $-6.68$ & $-4.14$ & $-4.24$ & $-0.83$ & $-0.87$ & 55 & 66 \\
Charging & 22 & 0 & -- & -- & -- & -- & $-5.96$ & $-5.96$ & $-3.62$ & $-3.64$ & -- & -- & 54 & -- \\
Sweep & 5 & $+0.431$ & $+0.414$ & $-0.56$ & $-0.72$ & $-0.87$ & $-6.83$ & $-6.83$ & $-4.37$ & $-4.48$ & $-1.07$ & $-1.12$ & 59 & 78 \\
Sweep & 10 & $+0.474$ & $+0.448$ & $-0.43$ & $-0.67$ & $-0.75$ & $-7.12$ & $-7.19$ & $-4.69$ & $-4.87$ & $-1.22$ & $-1.32$ & 57 & 67 \\
Sweep & 15.5 & 0 & -- & -- & -- & -- & $-6.40$ & $-6.38$ & $-3.92$ & $-3.91$ & -- & -- & 57 & -- \\
Sweep & 19.625 & $-0.393$ & $-0.357$ & $-8.56$ & $-8.24$ & $-8.12$ & $-4.95$ & $-4.74$ & $-2.52$ & $-2.28$ & $2.66$ & $2.49$ & 58 & 68 \\
Sweep & 21 & $-0.483$ & $-0.455$ & $-9.56$ & $-9.32$ & $-9.11$ & $-5.21$ & $-4.97$ & $-2.64$ & $-2.40$ & $3.57$ & $3.43$ & 52 & 74 \\
Sweep & 22.5 & $-0.766$ & $-0.720$ & $-10.92$ & $-10.50$ & $-10.17$ & $-3.71$ & $-3.34$ & $-1.80$ & $-1.36$ & $5.63$ & $5.27$ & 54 & 103 \\
Sweep & 26 & $-0.392$ & $-0.369$ & $-8.03$ & $-7.82$ & $-7.61$ & $-4.33$ & $-4.12$ & $-2.06$ & $-1.72$ & $2.42$ & $2.32$ & 53 & 73 \\ \bottomrule
\end{tabular}
\end{table}

\begin{table}[!htb]\centering\small
\caption{\textbf{Networks of the neutral film.} $H_0$: error over all matrix elements of held-out structures. The held-out structures contain all validation films of BFE, and no test film was used. Three WSe$_2$ films with exact symmetry were left out of the $H_0$ training. The TiO$_2$/water set contains bulk water as well as films. The short-range networks are MACE models with $H_0$ features. We train them with Adam, a peak learning rate of $2\times10^{-3}$, cosine decay to $10^{-5}$, batches of four films, loss weights $w_E:w_F$ on energy per atom and force, and one seed. The WSe$_2$ and Bi$_2$Te$_3$ networks use earlier runs of their respective BFE models.}\label{stab:net}
\begin{tabular}{@{}lrrr@{}}\toprule
 & WSe$_2$ & Bi$_2$Te$_3$ & TiO$_2$/water \\ \midrule
$H_0$: training / held-out structures & 75 / 13 & 95 / 4 & 408 / 49 \\
$H_0$: RMS / mean absolute error (meV) & 1.76 / 0.88 & 1.97 / 0.43 & 5.67 / 2.31 \\
$H_0$: epochs & 1500 & 1500 & 500 \\ \midrule
Short range: epochs & 2000 & 1000 & 1000 \\
Short range: $w_E:w_F$ & $10:100$ & $1:100$ & $10:100$ \\
Energy from BFE at neutrality & full energy & full energy & $E_{\mathrm{LR}}$ only \\
Dispersion term & yes & no & yes \\
BFE & \multicolumn{2}{c}{earlier run} & that of Table~\ref{tab:bfe} \\ \bottomrule
\end{tabular}
\end{table}

\begin{table}[!htb]\centering\small
\caption{\textbf{Simulations of film W112.} The time step is \SI{0.5}{fs}. Drift gives the slope of a straight line fitted to the conserved energy, and Largest gives its maximum absolute deviation from the initial value. For the number of excess electrons $n$ we report the mean and standard deviation or the range.}\label{stab:runs}
\begin{tabular}{@{}lrrrrrr@{}}\toprule
Run & atoms & time & $\langle T_{\mathrm{ion}}\rangle$ & drift & largest & $n$ ($e$) \\
 & & (ps) & (K) & (meV per atom per ps) & (meV per atom) & \\ \midrule
Neutral, no thermostat & 132 & 10 & 295 & $-0.0005$ & 0.05 & 0 \\
$\mu=-2.2$ eV, no thermostat & 132 & 10 & 326 & $-0.0004$ & 0.05 & $0.225\pm0.035$ \\
$\mu=-2.2$ eV, \SI{300}{K} & 528 & 102 & 300 & $0.0002$ & 0.07 & $0.896\pm0.060$ \\
$\mu=-2.4$ eV, \SI{300}{K} & 528 & 40 & 299 & $0.0009$ & 0.06 & $0.773\pm0.060$ \\
$\mu=-2.0$ eV, \SI{300}{K} & 528 & 102 & 299 & $0.0002$ & 0.06 & $1.017\pm0.060$ \\
Circuit, three source levels, \SI{300}{K} & 132 & 24 & 299 & $-0.0008$ & 0.12 & 0 to 0.65 \\
Cyclic sweep, \SI{300}{K} & 132 & 30 & 296 & $0.0039$ & 0.12 & $-0.85$ to $0.77$ \\ \bottomrule
\end{tabular}
\end{table}

\begin{figure}[!htb]\centering
\includegraphics[width=\textwidth]{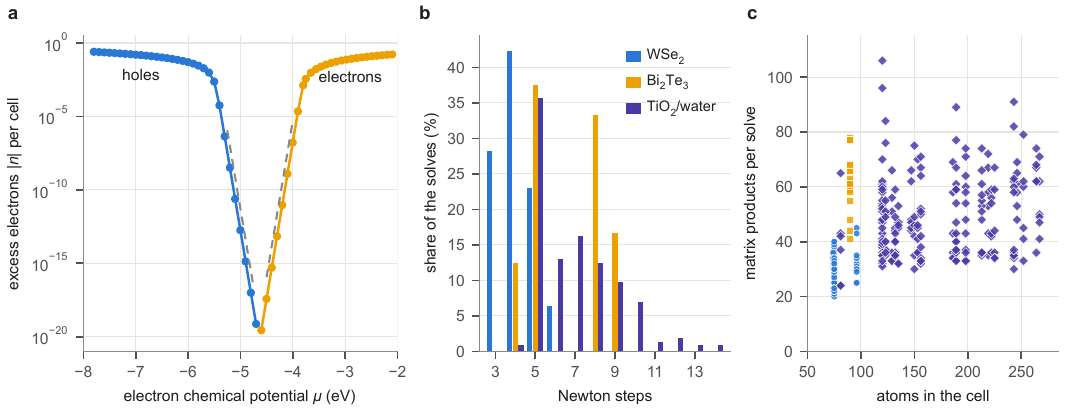}
\caption{\textbf{The solver in a gap.} \textbf{a}, Each point gives the magnitude of the excess electron number of the film of Fig.~\ref{fig:plateau}a from a solution at fixed $\mu$, plotted on a logarithmic scale. In the gap it falls as $e^{-|\mu-E|/T}$, $E$ being the nearer band edge, with the electronic temperature of the labels, $T=\SI{0.0204}{eV}$ (dashed). \textbf{b}, Newton steps of the 318 solves from a cold start. \textbf{c}, Products with the electrostatic matrix in one solve against the size of the film, with colours as in b.}\label{sfig:solve}
\end{figure}

\begin{figure}[!htb]\centering
\includegraphics[width=\textwidth]{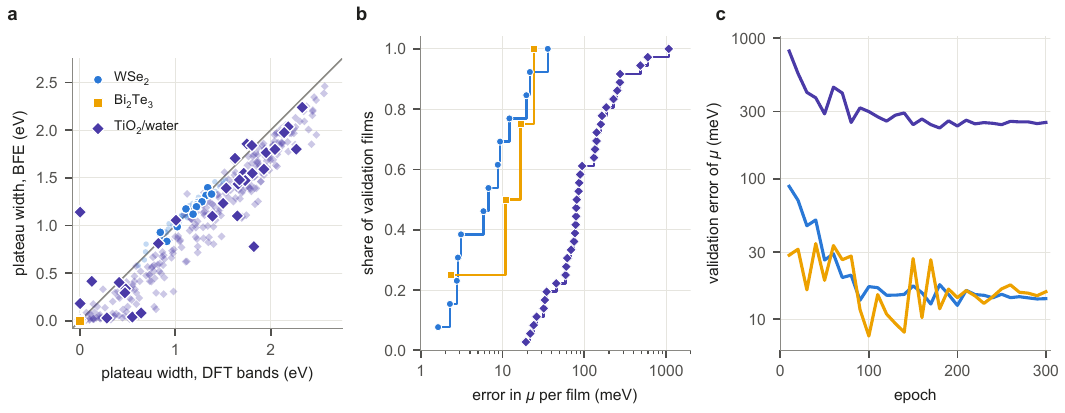}
\caption{\textbf{Learned bands and convergence of the training.} \textbf{a}, Plateau width, $\mu(+0.01\,e)-\mu(-0.01\,e)$, for rigid filling of the neutral film's bands at \SI{0.025}{eV}, in DFT and in BFE. Large symbols are validation films, small pale symbols training films. The Bi$_2$Te$_3$ films, with widths of at most \SI{24}{meV} in DFT, lie next to the origin. \textbf{b}, Share of the validation films whose error in $\mu$ (root mean square over the three charge states) is below a given value. \textbf{c}, Root-mean-square validation error of $\mu$ during training. Colours in b and c are as in a.}\label{sfig:train}
\end{figure}

\begin{figure}[!htb]\centering
\includegraphics[width=.62\textwidth]{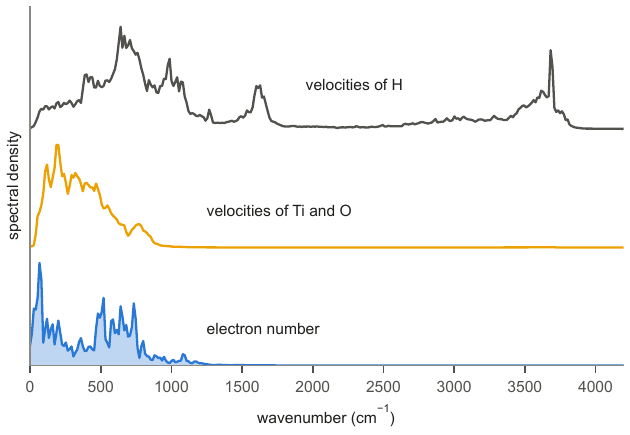}
\caption{\textbf{Spectrum of the charge noise.} The spectra of the electron number and mass-weighted atomic velocities come from a simulation of 132 atoms at $\mu=\SI{-2.2}{eV}$ for \SI{10}{ps} without a thermostat. The mean temperature was \SI{326}{K}. Each curve is scaled to its maximum. $98.5\%$ of the charge noise lies below 1,200~cm$^{-1}$, and the region of the O--H stretch, 2,800 to 3,900~cm$^{-1}$, holds $0.2\%$.}\label{sfig:spec}
\end{figure}

\begin{figure}[!htb]\centering
\includegraphics[width=\textwidth]{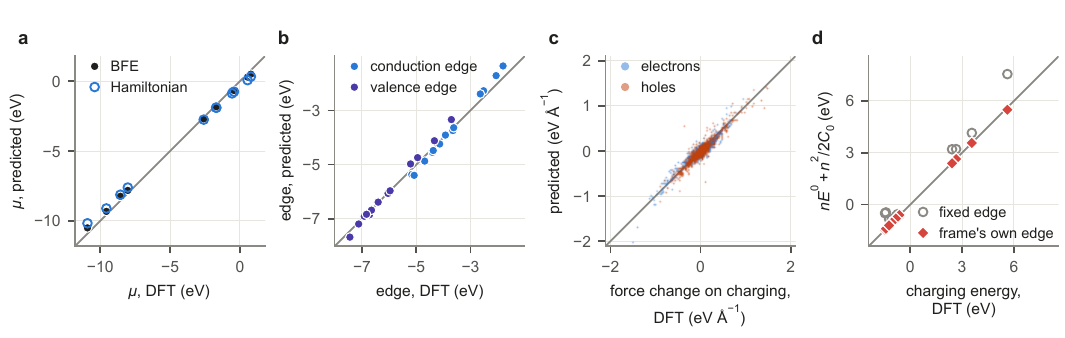}
\caption{\textbf{DFT of the frames of the simulations.} Thirteen frames of the runs in Fig.~\ref{fig:dyn}c,d, eleven of them with charge (Supplementary Table~\ref{stab:frames}). \textbf{a}, BFE chemical potential and Fermi level of the reconstructed Hamiltonian at the simulated electron number, both against DFT, with root-mean-square errors of 0.24 and \SI{0.41}{eV}. For BFE the error is \SI{0.21}{eV} in the eight frames inside the range of the training charges and \SI{0.32}{eV} in the three beyond it. \textbf{b}, Band edges of the uncharged frames, with a median error of the gap of \SI{0.07}{eV}. \textbf{c}, Change of the force components when the charge is added at fixed atoms (4,356 components, root mean square \SI{0.18}{eV\,\AA$^{-1}$}, error \SI{0.06}{eV\,\AA$^{-1}$}). \textbf{d}, Charging energy in DFT and from a capacitor that starts to charge at a band edge, taken from the uncharged DFT calculation of the frame itself (frame's own edge) or of the uncharged frame of the same run (fixed edge), both with $C_0$ from the equilibrium run.}\label{sfig:frames}
\end{figure}

\clearpage

\section*{Supplementary Notes}

\subsection*{Supplementary Note 1: convexity and the bound on the capacitance}
\emph{Positive semidefiniteness.} In equation~(\ref{eq:psd}) the gate has excess electron number density $-n\rho_{\mathrm{gate}}$, where $\rho_{\mathrm{gate}}$ is a normalized sheet at height $z_g$ with coefficients $\rho_{\mathrm{gate}}(\mathbf G)=e^{-iG_zz_g}$ on the line $\mathbf G_\parallel=0$ and sawtooth moment $M_{\mathrm{gate}}$. Expanding the squares with $\rho_{\mathrm{tot}}=\rho-n\rho_{\mathrm{gate}}$ and $M_{\mathrm{tot}}=M-nM_{\mathrm{gate}}$ gives
\begin{align}
\mathbf g^{\mathsf T}\mathbf y&=-\sum_{\mathbf G\neq0}\frac{4\pi}{VG^2}\operatorname{Re}\big[\rho(\mathbf G)\rho_{\mathrm{gate}}^*(\mathbf G)\big]-\frac{4\pi}{V}MM_{\mathrm{gate}},\nonumber\\
e_g&=\frac12\sum_{\mathbf G\neq0}\frac{4\pi}{VG^2}|\rho_{\mathrm{gate}}(\mathbf G)|^2+\frac{2\pi}{V}M_{\mathrm{gate}}^2 .
\end{align}

These are the gate terms of equation~(\ref{eq:es}), and the quadratic form is a sum of squares with positive weights. The $\mathbf G=0$ term is absent because the charge of film and gate is zero. For a sheet of zero width the sum over the line has the closed form $\sum_{l\ge1}2\cos(2\pi ld)/(2\pi l)^2=\tfrac12\big(d^2-d+\tfrac16\big)$ at the fractional distance $d$.

\emph{Uniqueness.} The band-filling free energies add strict convexity. Since $\nu_i'>0$, $G_i$ is strictly convex and smooth on the whole real line with $\nu_i(\pm\infty)=\pm\infty$, and its Legendre transform $A_i$ is then finite, strictly convex and differentiable, with $A_i(d)\sim d^2/2D_i^{\pm}$ for $d\to\pm\infty$. Adding the positive semidefinite electrostatic form in $\mathbf d$ and $\mathbf p$ and the positive definite dipole stiffness term gives a strictly convex, coercive energy. It has one minimizer on every nonempty closed convex set, in particular on $\mathbf 1^{\mathsf T}\mathbf d=n$.

\emph{Capacitance.} Here $E$ denotes the BFE energy. Differentiating the stationarity conditions, $\mathbf u=\mu-\boldsymbol\phi(\mathbf y)$, $\partial E/\partial\mathbf p=0$ and $\mathbf d=\boldsymbol\nu(\mathbf u)$, in $\mu$ and scaling the charges by $\sqrt{\nu'}$ gives $\mathbf M\mathbf z=\mathbf h$ and $\mathrm dn/\mathrm d\mu=\mathbf h^{\mathsf T}\mathbf z$. $\mathbf M\succeq\operatorname{diag}(\mathbf 1,\mathbf K)$ implies $\mathbf M^{-1}\preceq\operatorname{diag}(\mathbf 1,\mathbf K^{-1})$ and hence $\mathrm dn/\mathrm d\mu\le|\mathbf h|^2=\sum_i\nu_i'(u_i)$. 

\emph{Capacitors in series.} A variational form keeps the electrostatic part that this bound drops. Minimizing the second variation of the energy over perturbations $\mathbf t$ of charges and dipoles with unit change in electron number, $\mathbf 1^{\mathsf T}\mathbf t_d=1$, gives
\begin{equation}
\Big(\frac{\mathrm dn}{\mathrm d\mu}\Big)^{-1}=\min_{\mathbf 1^{\mathsf T}\mathbf t_d=1}\Big[\sum_i\frac{t_{d,i}^2}{\nu_i'}+\mathbf t^{\mathsf T}\mathbf B\,\mathbf t\Big]\ \ge\ \frac1{\sum_i\nu_i'}+\frac1{C_{\mathrm{es}}} ,
\end{equation}
because the minimum of a sum is at least the sum of the minima, and the first minimum is $1/\sum_i\nu_i'$ by the Cauchy--Schwarz inequality, at $t_{d,i}=\nu_i'/\sum_j\nu_j'$. The bound is that of the quantum and the electrostatic capacitance in series\cite{luryi1988}, with equality when the response that minimizes the electrostatic term distributes the charge in proportion to $\nu_i'$. Deep in a gap the quantum capacitance becomes exponentially small and limits the total capacitance.

\emph{Quadratic floor.} At fixed geometry, a quadratic model with charge-independent coefficients and the linear constraints of Methods has constant capacitance. By equation~(\ref{eq:parabola}), one pair $(m,k)$ determines its charging response for each film, whatever network predicts the coefficients and whatever data it was trained on. The DFT data alone therefore bound its error. For a film with charge states $q_-,0,q_+$ the square of the quadratic floor is
\begin{equation}
\min_{m,k}\ \frac13\sum_{q\in\{q_-,0,q_+\}}\big[\mu(q)-m-kq\big]^2+\frac12\sum_{\pm}\big[\bar\mu_\pm-m-\tfrac12kq_\pm\big]^2 ,
\label{eq:floor}
\end{equation}
a linear least-squares problem in two unknowns, solved exactly with the DFT values of the film. The sum of the squared quadratic floors is therefore a lower bound on the sum of the squared joint errors of every such model.

\emph{Lower bound on the maximum chemical-potential error.} The bound uses the four charge states calculated after the prediction. With $\Delta_q=\mu(q)-\mu(-q)$ every straight line obeys $8\Delta_{0.03}=3\Delta_{0.08}$. If a line misses none of the four chemical potentials of Fig.~\ref{fig:plateau}a by more than $\epsilon$, then $|8\Delta_{0.03}-3\Delta_{0.08}|\le(8+8+3+3)\,\epsilon$ for the DFT values. DFT gives $\Delta_{0.03}=\SI{2.534}{eV}$ and $\Delta_{0.08}=\SI{3.448}{eV}$, hence $\epsilon\ge\SI{0.451}{eV}$. The largest error of BFE at these points is \SI{0.063}{eV}.

\subsection*{Supplementary Note 2: the electrostatic operator in $\mathcal O(N\log N)$}
The solver needs the electrostatic matrix of these proofs only as a product with a vector. For this product the interaction of two Gaussians, with $\gamma_{ij}^2=2(\sigma_i^2+\sigma_j^2)$, is separated by an Ewald split with common width $\Gamma$, real-space cutoff $r_{\mathrm{cut}}$ and tolerance $\epsilon$,
\begin{equation}
\frac{\operatorname{erf}(r/\gamma_{ij})}{r}=\underbrace{\frac{\operatorname{erf}(r/\Gamma)}{r}}_{\text{mesh}}+\underbrace{\frac{\operatorname{erf}(r/\gamma_{ij})-\operatorname{erf}(r/\Gamma)}{r}}_{\text{pairs}},\qquad
\Gamma=\frac{r_{\mathrm{cut}}}{\sqrt{L+\ln L}},\quad L=\ln\frac1\epsilon ,
\end{equation}
and the $\mathbf G=0$ part of the pair term, $-\tfrac{\pi}{2V}\sum_{ij}d_id_j(\Gamma^2-\gamma_{ij}^2)$, is added in closed form. With $r_{\mathrm{cut}}=\SI{12}{\AA}$ and $\epsilon=10^{-10}$ (training) $\Gamma=4.43\,a_0$ and the largest reciprocal vector is $2\sqrt L/\Gamma=2.16\,a_0^{-1}$. The bound $\sigma_{\max}=0.98\,\Gamma/2$ keeps every pair term short-ranged for any widths the network can produce.

\emph{Mesh.} The first term is summed by smooth particle-mesh Ewald\cite{essmann1995} with cardinal B-splines of order 8. Along the lattice vector $\mathbf a_j$ the grid has the smallest even number of points that has no prime factor above 5 and is at least $2\lceil2G_{\max}|\mathbf a_j|/2\pi\rceil+8$, twice the density that $G_{\max}$ requires. Charges and the three dipole components are spread on four grids. After a real fast Fourier transform they are combined with the factors $(1,-i\mathbf G)$ and the B-spline deconvolution, multiplied by $4\pi e^{-G^2\Gamma^2/4}/VG^2$, and transformed back with the conjugate factors, which gives potentials and fields at the atoms. The operator is symmetric to rounding by construction, and its relative error on a triclinic test cell is $2.4\times10^{-10}$.

\emph{Pairs.} The second term is short-ranged and summed directly. With $\mathbf R=\mathbf x_i-\mathbf x_j$ and $B_0(r)=[\operatorname{erf}(r/\gamma_{ij})-\operatorname{erf}(r/\Gamma)]/r$, $B_{k+1}=-B_k'/r$, atom $j$ acts on atom $i$ with
\begin{equation}
\phi_i\mathrel{+}=B_0d_j+B_1\,\mathbf p_j\!\cdot\!\mathbf R,\qquad
\frac{\partial E}{\partial\mathbf p_i}\mathrel{+}=\mathbf p_jB_1-\mathbf R\,\big(B_1d_j+B_2\,\mathbf p_j\!\cdot\!\mathbf R\big),
\end{equation}
and with the finite limits $B_0(0)$ and $B_1(0)$ on itself. Pairs come from a cell list.

\emph{Boundary.} To impose the electrostatic boundary conditions of the DFT calculation, we supplement the mesh and pair sums with the dipole correction, gate and barrier. The moment $M=L_z\sum_i[d_iS_i+p_{z,i}S_i'/L_z]$ uses the sawtooth function $S$ of fractional height $u$ in the dipole correction, with slope one and a return ramp over the layer $[z_0,z_0+w]$ of the DFT input. Its average over a Gaussian of fractional width $s$ is closed,
\begin{equation}
\bar S(u)=S(u)+s\sum_{\text{kinks }k}\delta_k\big[a_k\Phi(a_k)+\varphi(a_k)-\max(a_k,0)\big],\qquad a_k=\frac{u-u_k}{s},\quad\delta=\mp\frac1w ,
\end{equation}
with $\Phi$ and $\varphi$ the standard normal cumulative distribution function and probability density, respectively. Each kink counts with its nearest image and the two next to it. Gate and barrier act on the planar line $\mathbf G_\parallel=0$ and are summed there directly, over the harmonics up to $\lceil L_z\sqrt{2L}/(2\pi\min_i\sigma_i)\rceil+1$, the barrier through the exact Fourier coefficients of its piecewise-linear profile.

\subsection*{Supplementary Note 3: filling functions to rounding}
The solver also needs the filling functions of Methods, accurate deep in a gap. For $x\le0$ and $y=\ln(1+e^{x})$,
\begin{equation}
f(x)=-\mathrm{Li}_2(-e^{x})\simeq y+\frac{y^2}4+\sum_{k=1}^{8}\frac{B_{2k}}{(2k+1)!}\,y^{2k+1},\qquad f(-x)=\frac{\pi^2}6+\frac{x^2}2-f(x),
\end{equation}
with the Bernoulli numbers $B_{2k}$. Since $y\le\ln2$, the eight terms reach double precision for all arguments with one polynomial and no branch. The derivative is $\ln(1+e^{x})$ itself. The numbers of electrons and of holes are carried separately as logarithms, with $\ln\ln(1+e^{x})\to x$ below $x=-36$, so that they can be compared in a gap of many electronvolts, where both underflow. The neutral level $u_i^0$ of an atom solves $\ln(D^+/D^-)+\ln\ln(1+e^{(u-E_c)/T})-\ln\ln(1+e^{(E_v-u)/T})=0$ by Newton steps inside a bracket, started from $\tfrac12(E_c+E_v)-\tfrac T2\ln(D^+/D^-)$, the root in the Boltzmann limit of a wide gap. Only its first-order dependence on the parameters is needed, because $G'(u^0)=0$.

\subsection*{Supplementary Note 4: the solver}
At each Newton iteration the filling functions give the charges from the local levels. Here $\boldsymbol\phi=\mathbf B\mathbf y+\mathbf b$ collects the local shifts $\boldsymbol\phi_d$ of Methods and the dipole gradients $\boldsymbol\phi_p$.

\noindent\fbox{\parbox{0.965\textwidth}{\small
\textbf{Algorithm 1: states of band-filling equilibration (BFE)} for given $\mu$, given $n$, or behind a resistance (rows: several states of one geometry)\\[2pt]
\textbf{Input:} $\mathbf B$ as a matrix-free product, $\mathbf b$, bands $(E_v,E_c,D^\pm)_i$, $T$, tolerance $\tau$, and optionally $(\mathbf u,\mathbf p)$ of a similar geometry.\\
1.\; Cold start: $u_i=\tfrac12(E_{v,i}+E_{c,i})$, $\mathbf p=0$. At given $n$ shift all levels by the root of equation~(\ref{eq:count}).\\
2.\; $\mathbf d=\boldsymbol\nu(\mathbf u)$, $\boldsymbol\phi=\mathbf B\mathbf y+\mathbf b$. At given $n$: $\lambda=\sum_i\pi_i(u_i+\phi_i)$ with $\pi_i=\nu_i'/\sum_j\nu_j'$ evaluated as a softmax of logarithms. At given $\mu$: $\lambda=\mu$.\\
3.\; Residuals $r_{u,i}=\lambda-\phi_i-u_i$, $\mathbf r_p=-\boldsymbol\phi_p$. With $c_i=\max\{0,\,E_{\mathrm h}/\sqrt\pi\sigma_i+2(g_i+e_g)\}$ and $P_{i\alpha}=1/(K_{i,\alpha\alpha}+E_{\mathrm h}/6\sqrt\pi\sigma_i^3)$ ($\sigma$ in $a_0$, Hartree energy $E_{\mathrm h}=\SI{27.2114}{eV}$) stop if\\
\hspace*{1.5em}$\varrho=\max\big\{\max_i|r_{u,i}|\sqrt{\nu_i'/(1+\nu_i'c_i)},\ \max_{i\alpha}|r_{p,i\alpha}|\sqrt{P_{i\alpha}}\big\}\le\tau$ and $\max_i|r_{u,i}|\le10\,\tau$, or if both have stopped falling at the rounding of their terms.\\
4.\; Solve equation~(\ref{eq:newton}) by conjugate gradients with the preconditioner $\operatorname{diag}\big(1/(1+\nu_i'c_i),\,P\big)$ to the relative tolerance $\min(0.1,\max(10^{-6},\sqrt{\varrho}))$, at given $n$ with residuals and directions projected on $\sum_i\sqrt{\nu_i'}z_i=0$.\\
5.\; $v_i=r_{u,i}-[\mathbf B(\sqrt{\boldsymbol\nu'}\,\mathbf z,\delta\mathbf p)]_{d,i}$, $h_i=\sqrt{\nu_i'}$, $a_i=1/(1+\nu_i'c_i)$. At given $n$ subtract $\sum_ia_ih_i(h_iv_i-z_i)/\sum_ia_ih_i^2$ from every $v_i$. $\delta u_i=v_i-h_ic_ia_i(h_iv_i-z_i)$, the level step corrected for the residual of the inexact linear solve. If $(\delta\mathbf u,\delta\mathbf p)$ is not a descent direction, repeat 4 at a hundredth of the tolerance.\\
6.\; Armijo backtracking: set $t=1$ and halve $t$ until $\mathcal E(\mathbf u+t\,\delta\mathbf u,\mathbf p+t\,\delta\mathbf p)\le\mathcal E+10^{-4}\,t\,\mathcal E'$, up to the rounding of $\mathcal E$. At given $n$ the electron number is restored by equation~(\ref{eq:count}) at each trial. Go to 2.
}}

\medskip

Here $\mathcal E$ is the function of equation~(\ref{eq:working}), that is, $E_{\mathrm{BFE}}$ at given $n$ and $E_{\mathrm{BFE}}-\mu n$ at given $\mu$. The step in the levels is formed from the product $\mathbf B(\sqrt{\boldsymbol\nu'}\,\mathbf z,\delta\mathbf p)$, never as $z_i/\sqrt{\nu_i'}$, so nothing is divided by the slope of a filling function. The first acceptance test weights the level residual by a factor that becomes exponentially small deep in a gap. The second tests the level residual directly and detects errors that the first can miss. Behind a resistance, with $\tilde n$ the reference electron number of Supplementary Note~6, the function is $E_{\mathrm{BFE}}-\mu_{\mathrm s}n+\tfrac r2(n-\tilde n)^2$, and its matrix $\mathbf M+r\,\mathbf h\mathbf h^{\mathsf T}$ is inverted with one more right-hand side,
\begin{equation}
(\mathbf M+r\mathbf h\mathbf h^{\mathsf T})^{-1}\mathbf a=\mathbf M^{-1}\mathbf a-\frac{r\,\mathbf h^{\mathsf T}\mathbf M^{-1}\mathbf a}{1+r\,\mathbf h^{\mathsf T}\mathbf M^{-1}\mathbf h}\,\mathbf M^{-1}\mathbf h .
\end{equation}

\emph{Performance.} Because the iteration never divides by the slope of the filling function, which is exponentially small in a gap, it treats insulating and conducting atoms alike. We tested this on all 53 validation films at three electron numbers and at three chemical potentials, each from a cold start, and 318 of 318 solves converged, in a median of 4 (WSe$_2$), 6.5 (Bi$_2$Te$_3$) and 7 (TiO$_2$/water) Newton steps and 30 to 62 products with the electrostatic matrix (Supplementary Table~\ref{stab:solve}). The number of products grows little with the size of the film, from a median of 40 below 130 atoms to 59 above 230 for TiO$_2$/water (Supplementary Fig.~\ref{sfig:solve}b,c), and one product costs $\mathcal O(N\log N)$. In dynamics, two Newton steps per state are typical. In a gap, at its edge and in a band, forces agree to the rounding of the single-precision network with finite differences of the energy at given $n$ and of the grand potential at given $\mu$ (Supplementary Table~\ref{stab:fd}). The electron number of a repeated cell grows in proportion to its area, and energies per atom are equal to within \SI{$10^{-4}$}{meV}, as they must be for an extensive model.

\subsection*{Supplementary Note 5: implicit differentiation of the converged solution}
Training and the long-range force need derivatives through the converged state. At given $n$ its unknowns $\mathbf s=(\mathbf u,\mathbf p,\lambda)$ make the residual $\mathbf F$ vanish,
\begin{equation}
\mathbf F(\mathbf s;\theta)=\begin{pmatrix}\mathbf u+\boldsymbol\phi_d-\lambda\mathbf 1\\ \boldsymbol\phi_p\\ \sum_i\nu_i(u_i)-n\end{pmatrix}=0,\qquad
\frac{\partial\mathbf F}{\partial\mathbf s}=\begin{pmatrix}\mathbf 1+\mathbf B_{dd}\mathbf D&\mathbf B_{dp}&-\mathbf 1\\ \mathbf B_{pd}\mathbf D&\mathbf B_{pp}&0\\ \boldsymbol\nu'^{\mathsf T}&0&0\end{pmatrix},\qquad \mathbf D=\operatorname{diag}(\nu_i'),
\end{equation}
where $\theta$ stands for network parameters and positions (at given $\mu$ the last row and column are absent). For a loss $\mathcal L(\mathbf s,\theta)$ one solves $(\partial\mathbf F/\partial\mathbf s)^{\mathsf T}\mathbf w=\partial\mathcal L/\partial\mathbf s$ and differentiates the scalar $\mathcal L-\mathbf w\cdot\mathbf F$ at fixed $\mathbf s$ and $\mathbf w$: $\mathrm d\mathcal L/\mathrm d\theta=\partial_\theta\mathcal L-\mathbf w^{\mathsf T}\partial_\theta\mathbf F$. The adjoint system reduces to the symmetric matrix $\mathbf M$ of equation~(\ref{eq:newton}), with $\mathbf w_u=\partial_{\mathbf u}\mathcal L+\sqrt{\boldsymbol\nu'}\,\mathbf z$ and
\begin{equation}
\mathbf M\begin{pmatrix}\mathbf z\\\mathbf w_p\end{pmatrix}+w_\lambda\mathbf h=\begin{pmatrix}0\\\partial_{\mathbf p}\mathcal L\end{pmatrix}-\mathbf S\mathbf B\begin{pmatrix}\partial_{\mathbf u}\mathcal L\\0\end{pmatrix},\qquad \mathbf h^{\mathsf T}\begin{pmatrix}\mathbf z\\\mathbf w_p\end{pmatrix}=-\partial_\lambda\mathcal L-\sum_i\partial_{u_i}\mathcal L ,
\end{equation}
solved by the projected conjugate gradients of Algorithm~1, and one solve serves all losses and all charge states. At given $\mu$ the multiplier $w_\lambda$ and the constraint are absent. Otherwise the multiplier follows as
\begin{equation}
w_\lambda=-\frac{\sum_i\sqrt{\nu_i'}\,z_i+\boldsymbol\nu'^{\mathsf T}[\mathbf B(\mathbf w_u,\mathbf w_p)]_d}{\sum_i\nu_i'} .
\end{equation}

Stationarity removes the need for an adjoint when differentiating the minimized energy. Training on force differences requires second derivatives, so we retain the computational graph of $-\partial(\mathcal E_s-\mathcal E_0)/\partial\mathbf x$ and use the same adjoint solve. The force of $E_{\mathrm{LR}}$ is the same construction with $\mathcal L=E_{\mathrm{LR}}$, $\theta=\mathbf x$, $n=0$ and $\partial_{\mathbf u}\mathcal L=\mathbf D\,\partial_{\mathbf d}E_{\mathrm{LR}}$.

\subsection*{Supplementary Note 6: integration of a charging circuit}
In a circuit each time step must also advance the electron number. With $R_e=e^2R_{\mathrm s}$, $f=\mu_{\mathrm s}-\mu$, $C=\mathrm dn/\mathrm d\mu$ constant over a step and the drive at fixed charge linear in time, $\dot n=f/R_e$ relaxes exponentially, and its exact step is $n_1-n_0=\tfrac{\Delta t}{R_e}[(1-w)f_0+wf_1]$ with $w(z)=1/(1-e^{-z})-1/z$, $z=\Delta t/R_eC$. The weight is $w=\tfrac12$ for $z\to0$ (trapezoid) and $w=1$ for $z\to\infty$ (backward Euler). For a given weight, the end point follows from one convex problem at the new positions, with source $\mu_{\mathrm s,1}$, reference excess electron number $\tilde n$ given by $n_0+\Delta t(1-w)f_0/R_e$ and quadratic penalty coefficient $R_e/w\Delta t$, denoted by $r$ in Methods and Supplementary Note~4. We first calculate the weight from the capacitance $C$ at the start of the step. If the weight calculated at the end exceeds the initial weight by more than $0.01$, as on entering a gap, we repeat the step with the final weight. If the current reverses although the chemical-potential difference $F=\mu_{\mathrm s,1}-\mu(\mathbf x_1,n_0)$ at the old charge has not ($Ff_0>0$), and $|f_1|>\max(0,|f_0|-|F|)+10\,\tau$, the step is repeated with $w=1$. The Joule heat of the exponential step is
\begin{equation}
Q=\frac{R_e(n_1-n_0)^2}{\Delta t}+\frac{\Delta t}{R_e}\,V(z)\,(f_1-f_0)^2,\qquad V(z)=\frac{\coth(z/2)}{2z}-\frac1{z^2} ,
\end{equation}
non-negative for every ratio of time step to relaxation time. If the level shifts by more than $T$ in a step, or after a repetition with $w=1$, we allow for changes in capacitance by calculating the heat from the work of the drive and the energy stored in the film. Let $E^*$ denote the minimized BFE energy. With $\delta=n_1-n_0$, the stored energy $S=E^*(\mathbf x_1,n_1)-E^*(\mathbf x_1,n_0)-(\mu_{\mathrm s,1}-F)\delta$ and the exponential step $m=\Delta t[(1-w)f_0+wF]/R_e(1+wz)$ of a constant $C$,
\begin{equation}
W=\frac{R_em^2}{\Delta t}+\frac{\Delta t}{R_e}V(z)\Big(F-\frac mC-f_0\Big)^2+\frac{m^2}{2C}+\frac{f_0+F}2(\delta-m),\qquad
Q=\max\Big\{W-S,\ \min\Big(\frac{R_e\delta^2}{\Delta t},\,h-S\Big),\ 0\Big\},
\end{equation}
where $l\le h$ are the ordered values of $f_0\delta$ and $F\delta$, $W$ is kept between them if neither drive nor current turns, and $m$ and the first three terms of $W$ vanish for $C\to0$. The work of the source is calculated as $\tfrac12(\mu_0+\mu_1)\delta+Q$. $R_{\mathrm s}$ is given per cell, with $1~\Omega=1.602\times10^{-4}$~eV\,fs\,$e^{-2}$. An electrode with an area-specific resistance $\varrho_A$ has $R_{\mathrm s}=\varrho_A/A$, so that the relaxation time does not depend on the size of the cell. A jump of $\mu_{\mathrm s}$ or $\mu$ at a step time splits the kick there, which keeps the scheme second order across a voltage step. Behind a finite resistance the charge stays the same in the jump, whereas without one the heat $\mu_{\mathrm s,1}\Delta n-\Delta E^*$ is released at once.

\emph{Precision.} Positions, neighbour vectors, spline weights, energies and every sum over atoms are in double precision, whereas the networks run in single precision. The electrostatic product runs in double precision in training and in single precision in dynamics, where conjugate gradients stop at the rounding of the product and the acceptance test of Algorithm~1 knows its size. A single-precision solve that ends above $10^{-5}$~eV$^{1/2}$ or with an absolute level residual above $10^{-4}$~eV is repeated without its starting guess and then in double precision.

\emph{Temperature.} A run may also use an electronic temperature $T$ other than $T_0$ of the labels. The energy is then $E_{\mathrm{SR}}+E_{\mathrm{LR}}(T_0)+E^*_{\mathrm{BFE}}(n;T)-E^*_{\mathrm{BFE}}(0;T)+E_{\mathrm{D3}}$, so that $T$ acts on the added charge only and the neutral film stays that of the labels.

\subsection*{Supplementary Note 7: capacitance from fluctuations and the discharge of a gapped film}
\emph{Fluctuations.} At fixed $\mu$, equilibrium charge fluctuations give the contribution of atomic motion to the capacitance. Each configuration has Boltzmann weight $e^{-\beta\Omega(\mathbf x;\mu)}$, $\beta=1/k_{\mathrm B}T_{\mathrm{ion}}$, and $n(\mathbf x;\mu)=-\partial\Omega/\partial\mu$ holds exactly for BFE at every geometry. With the configurational partition function $Z(\mu)=\int e^{-\beta\Omega}\mathrm d\mathbf x$,
\begin{equation}
\langle n\rangle=\frac1\beta\frac{\partial\ln Z}{\partial\mu},\qquad
\frac{\mathrm d\langle n\rangle}{\mathrm d\mu}=\Big\langle\frac{\partial n}{\partial\mu}\Big|_{\mathbf x}\Big\rangle+\beta\big(\langle n^2\rangle-\langle n\rangle^2\big) .
\end{equation}

Both terms are non-negative, the first by convexity of the BFE energy (Supplementary Note~1), so for every network output the capacitance is at least the mean fixed-atom value. Both terms become exponentially small when the local levels remain deep inside their gaps at every sampled geometry. The same derivative taken for the force gives, with a projector $\mathsf P$ that takes out the fixed centre of mass,
\begin{equation}
\frac{\mathrm d\langle\mathsf P\mathbf F\rangle}{\mathrm d\mu}=\Big\langle\frac{\partial\,\mathsf P\mathbf F}{\partial\mu}\Big|_{\mathbf x}\Big\rangle+\beta\,\mathrm{Cov}(n,\mathsf P\mathbf F)=0 .
\end{equation}

Both identities need an electron number that is $-\partial\Omega/\partial\mu$ of the grand potential that moves the atoms. By the Maxwell relation the first term is $\langle\mathsf P\nabla_{\mathbf x}n\rangle$, so an equilibrium run gives the mean charge gradient for every atom, $\langle\mathsf P\nabla_{\mathbf x}n\rangle=-\beta\,\mathrm{Cov}(n,\mathsf P\mathbf F)$. To first order in the displacements, $n(t)-\langle n\rangle\approx\langle\nabla_{\mathbf x}n\rangle\cdot(\mathbf x(t)-\langle\mathbf x\rangle)$. Dividing the covariance of $n$ with each atom's term by the variance of $n$ gives that atom's fractional contribution. The gradient is averaged over the four images of each atom in the repeated cell. From either half of the run it rebuilds the charge of the other with a correlation of 0.88, and the shares of all atoms add up to 1.00.

\emph{Circuit.} At each constant chemical potential of the source, the equilibrium capacitance and the charging threshold determine how the film charges through a resistance. Let the film, averaged over the motion of its atoms, start to take electrons at a sharp threshold $\mu_{\mathrm c}$ with a constant capacitance $C$, that is, $\mu=\mu_{\mathrm c}+n/C$ for $n>0$ and any $\mu$ in the gap for $n=0$. Then $\dot n=(\mu_{\mathrm s}-\mu_{\mathrm c}-n/C)/e^2R_{\mathrm s}$, and with circuit relaxation time $\tau=e^2R_{\mathrm s}C$ and $n_\infty=C(\mu_{\mathrm s}-\mu_{\mathrm c})$ the solution is $n=n_\infty+(n_0-n_\infty)e^{-t/\tau}$ as long as it is positive. When the source chemical potential lies in the gap, $n_\infty<0$, and the charge reaches zero at the finite time
\begin{equation}
t_0=\tau\ln\!\Big(1+\frac{n_0}{C(\mu_{\mathrm c}-\mu_{\mathrm s})}\Big) .
\end{equation}

In this sharp-threshold model the film remains neutral after $t_0$ while the source chemical potential stays inside the gap. For a linear charging curve without a threshold, the exponential relaxation continues towards $n_\infty$ as $t\to\infty$. With $C=0.1459$~eV$^{-1}$ and $\mu_{\mathrm c}=-3.735$~eV from the run at $\mu=-2.2$~eV, the relaxation time is $\tau=1.64$~ps. Over the last \SI{3}{ps} of the two levels the charge is predicted as 0.219 and 0.624, and the simulation holds 0.227 and 0.644. Fits of an exponential to the two stages give relaxation times of 1.85 and \SI{1.70}{ps}.

\subsection*{Supplementary Note 8: band edges and surface dipoles govern transfer}
W112, the film used in the simulations, has a surface represented in training. To assess transfer to new surfaces, we compare the 31 TiO$_2$/water films whose combination of facet, termination and thickness is absent from training with the five whose combination occurs in training. The medians of their mean absolute errors in $\mu$ are similar, \SI{68}{meV} and \SI{73}{meV}, respectively, whereas over all states of the two groups the mean absolute errors are 140 and \SI{90}{meV} and the root-mean-square errors 266 and \SI{123}{meV}. What varies from film to film is the potential that the dipoles of the surface and of its water layer set up in the vacuum. Its median error is \SI{139}{meV} on the far side of the neutral film. Three films account for most of the squared error in the neutral $\mu$. Excluding them reduces the root-mean-square error to \SI{125}{meV} from \SI{243}{meV}. The vacuum potential is off by 1.5 and \SI{0.6}{eV} in two of these films, and the predicted step in $\mu$ is too small by \SI{1.0}{eV} in the third. Accuracy on unseen surfaces is thus a matter of band alignment and surface polarization, two quantities that neutral DFT calculations supply.

\subsection*{Supplementary Note 9: forces, chemical potentials and screening in the frames of the simulations}
The thirteen frames of W112 in Supplementary Table~\ref{stab:frames} test how accurately BFE follows changes in chemical potential as the atoms move and the film charges. At the simulated electron number of each of the eleven charged frames, the chemical potentials of BFE and DFT correlate to 0.99996 over \SI{11.7}{eV}, with a root-mean-square error of \SI{0.24}{eV}. Measured from the corresponding band edge of the uncharged frame, the two chemical potentials agree with a root-mean-square error of \SI{0.05}{eV} over \SI{13}{eV} (Supplementary Fig.~\ref{sfig:frames}). The force error of ICTC-VoltH is \SI{57}{meV\,\AA$^{-1}$} over all thirteen frames with the charge removed (54 on the validation films) and \SI{74}{meV\,\AA$^{-1}$} over the eleven charged frames. Within the range of charge densities in training, the latter error is 69 (63 on the validation films).

\emph{Screening.} DFT also shows how the film screens the carriers. Within \SI{4}{\AA} of the surface facing the gate lies 87\% of the self-consistent change in atomic populations for electrons and 85\% for holes. Screening brings the centre of this response 4 to \SI{5}{\AA} closer to the gate than the centre of the carriers. BFE represents the carriers through its atomic charges, with more than 99\% on Ti for electrons or on oxygen for holes, and represents screening through its dipoles. They move the centre of the added charge towards the gate by \SI{3.9}{\AA} for electrons and \SI{5.5}{\AA} for holes, and in DFT the film moves it by 4.2 and \SI{5.1}{\AA}. Including the dipoles reduces the error in the centre of the added charge to \SI{0.35}{\AA} from \SI{4.3}{\AA} with charges alone and improves the prediction in every one of the eleven frames.


\begin{thebibliography}{73}
\providecommand{\natexlab}[1]{#1}
\providecommand{\url}[1]{\texttt{#1}}
\expandafter\ifx\csname urlstyle\endcsname\relax
  \providecommand{\doi}[1]{doi: #1}\else
  \providecommand{\doi}{doi: \begingroup \urlstyle{rm}\Url}\fi

\bibitem[Luryi(1988)]{luryi1988}
Serge Luryi.
\newblock Quantum capacitance devices.
\newblock \emph{Appl. Phys. Lett.}, 52:\penalty0 501--503, 1988.

\bibitem[Perdew et~al.(1982)Perdew, Parr, Levy, and Balduz]{perdew1982}
John~P. Perdew, Robert~G. Parr, Mel Levy, and Jose~L. Balduz.
\newblock Density-functional theory for fractional particle number: derivative
  discontinuities of the energy.
\newblock \emph{Phys. Rev. Lett.}, 49:\penalty0 1691--1694, 1982.

\bibitem[Lozovoi et~al.(2001)Lozovoi, Alavi, Kohanoff, and
  Lynden-Bell]{lozovoi2001}
A.~Y. Lozovoi, A.~Alavi, J.~Kohanoff, and R.~M. Lynden-Bell.
\newblock {\it Ab initio} simulation of charged slabs at constant chemical
  potential.
\newblock \emph{J. Chem. Phys.}, 115:\penalty0 1661--1669, 2001.

\bibitem[Otani and Sugino(2006)]{otani2006}
M.~Otani and O.~Sugino.
\newblock First-principles calculations of charged surfaces and interfaces: a
  plane-wave nonrepeated slab approach.
\newblock \emph{Phys. Rev. B}, 73:\penalty0 115407, 2006.

\bibitem[Bonnet et~al.(2012)Bonnet, Morishita, Sugino, and Otani]{bonnet2012}
Nic{\'e}phore Bonnet, Tetsuya Morishita, Osamu Sugino, and Minoru Otani.
\newblock First-principles molecular dynamics at a constant electrode
  potential.
\newblock \emph{Phys. Rev. Lett.}, 109:\penalty0 266101, 2012.

\bibitem[Sundararaman et~al.(2017)Sundararaman, Goddard, and
  Arias]{sundararaman2017}
Ravishankar Sundararaman, William~A. Goddard, III, and Tomas~A. Arias.
\newblock Grand canonical electronic density-functional theory: algorithms and
  applications to electrochemistry.
\newblock \emph{J. Chem. Phys.}, 146:\penalty0 114104, 2017.

\bibitem[Behler and Parrinello(2007)]{behler2007}
J{\"o}rg Behler and Michele Parrinello.
\newblock Generalized neural-network representation of high-dimensional
  potential-energy surfaces.
\newblock \emph{Phys. Rev. Lett.}, 98:\penalty0 146401, 2007.

\bibitem[Batatia et~al.(2022)Batatia, Kov{\'a}cs, Simm, Ortner, and
  Cs{\'a}nyi]{batatia2022}
Ilyes Batatia, D{\'a}vid~P{\'e}ter Kov{\'a}cs, Gregor N.~C. Simm, Christoph
  Ortner, and G{\'a}bor Cs{\'a}nyi.
\newblock {MACE}: higher order equivariant message passing neural networks for
  fast and accurate force fields.
\newblock In \emph{Adv. Neural Inf. Process. Syst.}, volume~35, pages
  11423--11436, 2022.

\bibitem[Sulpizi and Behler(2026)]{sulpizi2026}
Marialore Sulpizi and J{\"o}rg Behler.
\newblock Atomistic simulations of electrochemical systems with machine
  learning potentials.
\newblock \emph{Preprint at arXiv:2611.15939}, 2026.

\bibitem[Chen et~al.(2023)Chen, El~Khatib, Lindgren, Willard, Medford, and
  Peterson]{chen2023}
Xi~Chen, Muammar El~Khatib, Per Lindgren, Adam Willard, Andrew~J. Medford, and
  Andrew~A. Peterson.
\newblock Atomistic learning in the electronically grand-canonical ensemble.
\newblock \emph{npj Comput. Mater.}, 9:\penalty0 73, 2023.

\bibitem[Zhou et~al.(2025)Zhou, Fu, Liu, and Liu]{zhou2025eep}
Jingwen Zhou, Yunsong Fu, Ling Liu, and Chungen Liu.
\newblock Constant-potential machine learning molecular dynamics simulations
  reveal potential-regulated {Cu} cluster formation on {MoS$_2$}.
\newblock \emph{J. Phys. Chem. C}, 129:\penalty0 6414--6422, 2025.

\bibitem[Zhou et~al.(2026{\natexlab{a}})Zhou, Yu, Liu, and Liu]{zhou2026pe}
Jingwen Zhou, Yawen Yu, Xuwei Liu, and Chungen Liu.
\newblock Explicit electric potential-embedded machine learning framework: a
  unified description from atomic to electronic scales.
\newblock \emph{Preprint at arXiv:2604.07322}, 2026{\natexlab{a}}.

\bibitem[Ren et~al.(2026)Ren, Qiu, and Xiao]{ren2026}
Zhenyu Ren, Yun-Ze Qiu, and Hai Xiao.
\newblock {PILAR}: potential-informed local atomic representations for
  constant-potential machine-learning force fields.
\newblock \emph{Preprint at ChemRxiv, doi:10.26434/chemrxiv.15014020/v1}, 2026.

\bibitem[Zhang and Jiang(2023)]{zhang2023}
Yaolong Zhang and Bin Jiang.
\newblock Universal machine learning for the response of atomistic systems to
  external fields.
\newblock \emph{Nat. Commun.}, 14:\penalty0 6424, 2023.

\bibitem[Feng and Jiang(2025)]{feng2025}
Chaoqiang Feng and Bin Jiang.
\newblock Machine learning accelerated finite-field simulations for
  electrochemical interfaces.
\newblock \emph{JACS Au}, 5:\penalty0 5939--5947, 2025.

\bibitem[Bianchi et~al.(2027)Bianchi, Re~Fiorentin, Risplendi, Pirri,
  Parrinello, Bonati, and Cicero]{bianchi2026}
Michele~Giovanni Bianchi, Michele Re~Fiorentin, Francesca Risplendi,
  Candido~Fabrizio Pirri, Michele Parrinello, Luigi Bonati, and Giancarlo
  Cicero.
\newblock Electrified metal--water interfaces at constant potential:
  data-efficient transfer learning for machine-learning-based molecular
  dynamics.
\newblock \emph{eScience}, 7:\penalty0 100642, 2027.

\bibitem[Sun et~al.(2025)Sun, Jin, Yang, and Xu]{sun2025}
Menglin Sun, Bin Jin, Xiaolong Yang, and Shenzhen Xu.
\newblock Probing nuclear quantum effects in electrocatalysis via a
  machine-learning enhanced grand canonical constant potential approach.
\newblock \emph{Nat. Commun.}, 16:\penalty0 3600, 2025.

\bibitem[Wang et~al.(2025)Wang, Fang, Huang, and Liu]{wang2025cp}
Ruoyu Wang, Shaoheng Fang, Qixing Huang, and Yuanyue Liu.
\newblock Constant-potential machine learning force field for the
  electrochemical interface.
\newblock \emph{J. Chem. Theory Comput.}, 21:\penalty0 7628--7635, 2025.

\bibitem[Chen et~al.(2025)Chen, Qi, Zhu, Li, Jiang, Li, and Liu]{chenjl2025}
Jia-Lan Chen, Xin-Ze Qi, Jinze Zhu, Jin Li, Xue-Chun Jiang, Wei-Xue Li, and
  Jin-Xun Liu.
\newblock Grand-canonical equivariant neural potentials for electrochemical
  interfaces.
\newblock \emph{J. Chem. Theory Comput.}, 21:\penalty0 11039--11048, 2025.

\bibitem[Bergmann et~al.(2025)Bergmann, Bonnet, Marzari, Reuter, and
  H{\"o}rmann]{bergmann2025}
Nicolas Bergmann, Nic{\'e}phore Bonnet, Nicola Marzari, Karsten Reuter, and
  Nicolas~G. H{\"o}rmann.
\newblock Machine learning the energetics of electrified solid--liquid
  interfaces.
\newblock \emph{Phys. Rev. Lett.}, 135:\penalty0 146201, 2025.

\bibitem[Pope et~al.(2026)Pope, Berkelbach, and Kapil]{pope2026}
Phillip~E. Pope, Timothy~C. Berkelbach, and Venkat Kapil.
\newblock Differentiable electronic grand canonical learning for
  electrochemistry.
\newblock \emph{Preprint at arXiv:2610.40338}, 2026.

\bibitem[Luo and Ou(2026)]{luo2026}
Tao Luo and Pengfei Ou.
\newblock Constant-potential machine learning force field with explicit
  charging response.
\newblock \emph{Preprint at arXiv:2612.42846}, 2026.

\bibitem[Geng and Cao(2026)]{geng2026}
Jianrui Geng and Xiao-Ming Cao.
\newblock Charge and spin inconsistencies limit size extrapolation in
  machine-learned potentials.
\newblock \emph{Preprint at arXiv:2612.07113}, 2026.

\bibitem[de~Kam et~al.(2026)de~Kam, Rinke, Stein, and Loche]{dekam2026}
Lucas B.~T. de~Kam, Patrick Rinke, Christopher~J. Stein, and Philip Loche.
\newblock Bias conditioning and long-range electrostatics for consistent
  machine-learning potentials of electrified interfaces.
\newblock \emph{Preprint at arXiv:2611.21026}, 2026.

\bibitem[Siepmann and Sprik(1995)]{siepmann1995}
J.~Ilja Siepmann and Michiel Sprik.
\newblock Influence of surface topology and electrostatic potential on
  water/electrode systems.
\newblock \emph{J. Chem. Phys.}, 102:\penalty0 511--524, 1995.

\bibitem[Rapp{\'e} and Goddard(1991)]{rappe1991}
Anthony~K. Rapp{\'e} and William~A. Goddard, III.
\newblock Charge equilibration for molecular dynamics simulations.
\newblock \emph{J. Phys. Chem.}, 95:\penalty0 3358--3363, 1991.

\bibitem[Scalfi et~al.(2020{\natexlab{a}})Scalfi, Dufils, Reeves, Rotenberg,
  and Salanne]{scalfi2020}
Laura Scalfi, Thomas Dufils, Kyle~G. Reeves, Benjamin Rotenberg, and Mathieu
  Salanne.
\newblock A semiclassical {Thomas--Fermi} model to tune the metallicity of
  electrodes in molecular simulations.
\newblock \emph{J. Chem. Phys.}, 153:\penalty0 174704, 2020{\natexlab{a}}.

\bibitem[Goloviznina et~al.(2024)Goloviznina, Fleischhaker, Binninger,
  Rotenberg, Ers, Ivanistsev, et~al.]{goloviznina2024}
Kateryna Goloviznina, Johann Fleischhaker, Tobias Binninger, Benjamin
  Rotenberg, Heigo Ers, Vladislav Ivanistsev, et~al.
\newblock Accounting for the quantum capacitance of graphite in constant
  potential molecular dynamics simulations.
\newblock \emph{Adv. Mater.}, 36:\penalty0 2405230, 2024.

\bibitem[Ghasemi et~al.(2015)Ghasemi, Hofstetter, Saha, and
  Goedecker]{ghasemi2015}
S.~Alireza Ghasemi, Albert Hofstetter, Santanu Saha, and Stefan Goedecker.
\newblock Interatomic potentials for ionic systems with density functional
  accuracy based on charge densities obtained by a neural network.
\newblock \emph{Phys. Rev. B}, 92:\penalty0 045131, 2015.

\bibitem[Ko et~al.(2021)Ko, Finkler, Goedecker, and Behler]{ko2021}
Tsz~Wai Ko, Jonas~A. Finkler, Stefan Goedecker, and J{\"o}rg Behler.
\newblock A fourth-generation high-dimensional neural network potential with
  accurate electrostatics including non-local charge transfer.
\newblock \emph{Nat. Commun.}, 12:\penalty0 398, 2021.

\bibitem[Dufils et~al.(2023)Dufils, Knijff, Shao, and Zhang]{dufils2023}
Thomas Dufils, Lisanne Knijff, Yunqi Shao, and Chao Zhang.
\newblock {PiNNwall}: heterogeneous electrode models from integrating machine
  learning and atomistic simulation.
\newblock \emph{J. Chem. Theory Comput.}, 19:\penalty0 5199--5209, 2023.

\bibitem[Hu et~al.(2025)Hu, Huang, Zhou, Wang, Zhu, Cheng, et~al.]{hu2025}
Taiping Hu, Haichao Huang, Guobing Zhou, Xinyan Wang, Jiaxin Zhu, Zheng Cheng,
  et~al.
\newblock Observation of dendrite formation at {Li} metal-electrolyte interface
  by a machine-learning enhanced constant potential framework.
\newblock \emph{Nat. Commun.}, 16:\penalty0 7379, 2025.

\bibitem[Zhu and Cheng(2025)]{zhu2025}
Jia-Xin Zhu and Jun Cheng.
\newblock Machine learning potential for electrochemical interfaces with hybrid
  representation of dielectric response.
\newblock \emph{Phys. Rev. Lett.}, 135:\penalty0 018003, 2025.

\bibitem[Wang et~al.(2026)Wang, Chen, Zeng, Stein, Lim, and Cheng]{wangx2026}
Xiaoyu Wang, Junmin Chen, Zezhu Zeng, Frederick Stein, Junho Lim, and Bingqing
  Cheng.
\newblock Ion-modulated structure, proton transfer, and capacitance in the
  {Pt}--water electric double layer.
\newblock \emph{npj Comput. Mater.}, 12:\penalty0 371, 2026.

\bibitem[Baldwin et~al.(2026)Baldwin, Batatia, Vondr{\'a}k, Margraf, and
  Cs{\'a}nyi]{baldwin2026}
William~J. Baldwin, Ilyes Batatia, Martin Vondr{\'a}k, Johannes~T. Margraf, and
  G{\'a}bor Cs{\'a}nyi.
\newblock Design space of self-consistent electrostatic machine learning
  interatomic potentials.
\newblock \emph{Preprint at arXiv:2603.14700}, 2026.

\bibitem[Peeketi et~al.(2026)Peeketi, Uberuaga, and Jones]{peeketi2026}
Akhil~Reddy Peeketi, Blas~P. Uberuaga, and Travis~E. Jones.
\newblock Fragment-constrained charge equilibration for charge-aware machine
  learning potentials at electrochemical interfaces.
\newblock \emph{Preprint at arXiv:2604.27910}, 2026.

\bibitem[Erhard et~al.(2026)Erhard, Sch{\"o}rghuber, Huang, Lysogorskiy,
  Comas-Vives, Drautz, and Madsen]{erhard2026}
Linus~C. Erhard, Johannes Sch{\"o}rghuber, Liangzhao Huang, Yury Lysogorskiy,
  Aleix Comas-Vives, Ralf Drautz, and Georg K.~H. Madsen.
\newblock Machine learning interatomic potentials for electrochemistry: merging
  {GRACE} with {ACKS2} charge equilibration.
\newblock \emph{Preprint at arXiv:2612.30432}, 2026.

\bibitem[Nistor et~al.(2006)Nistor, Polihronov, M{\"u}ser, and
  Mosey]{nistor2006}
Razvan~A. Nistor, Jeliazko~G. Polihronov, Martin~H. M{\"u}ser, and Nicholas~J.
  Mosey.
\newblock A generalization of the charge equilibration method for nonmetallic
  materials.
\newblock \emph{J. Chem. Phys.}, 125:\penalty0 094108, 2006.

\bibitem[Verstraelen et~al.(2013)Verstraelen, Ayers, Van~Speybroeck, and
  Waroquier]{verstraelen2013}
T.~Verstraelen, P.~W. Ayers, V.~Van~Speybroeck, and M.~Waroquier.
\newblock {ACKS2}: atom-condensed {Kohn--Sham} {DFT} approximated to second
  order.
\newblock \emph{J. Chem. Phys.}, 138:\penalty0 074108, 2013.

\bibitem[Hu et~al.(2026)Hu, Liu, Fu, Han, Liu, Zheng, Gong, Jin, Wang, Yan, Yu,
  and Xu]{hu2026}
Taiping Hu, Runze Liu, Li~Fu, Chang Han, Siyuan Liu, Tianze Zheng, Sheng Gong,
  Bin Jin, Xinyan Wang, Wen Yan, Kuang Yu, and Shenzhen Xu.
\newblock {FACTO-ACKS2}: a charge-density-informed machine learning interatomic
  potential for reactive electrode-electrolyte interfaces.
\newblock \emph{Preprint at arXiv:2612.23832}, 2026.

\bibitem[Song et~al.(2026)Song, Wang, Han, and Li]{song2026}
Zichen Song, Jiaqi Wang, Jian Han, and Lei Li.
\newblock Thermodynamically consistent machine learning potentials for
  constant-potential simulations.
\newblock \emph{Phys. Rev. Lett.}, 137:\penalty0 168001, 2026.

\bibitem[Batatia et~al.(2026)Batatia, Baldwin, Kuryla, Hart, Kasoar, Elena,
  et~al.]{batatia2026polar}
Ilyes Batatia, William~J. Baldwin, Domantas Kuryla, Joseph Hart, Elliott
  Kasoar, Alin~M. Elena, et~al.
\newblock {MACE-POLAR-1}: a polarisable electrostatic foundation model for
  molecular chemistry.
\newblock \emph{Preprint at arXiv:2602.19411}, 2026.

\bibitem[Li et~al.(2022)Li, Wang, Zou, Ye, Xu, Gong, Duan, and Xu]{li2022}
He~Li, Zun Wang, Nianlong Zou, Meng Ye, Runzhang Xu, Xiaoxun Gong, Wenhui Duan,
  and Yong Xu.
\newblock Deep-learning density functional theory {Hamiltonian} for efficient
  ab initio electronic-structure calculation.
\newblock \emph{Nat. Comput. Sci.}, 2:\penalty0 367--377, 2022.

\bibitem[Gong et~al.(2023)Gong, Li, Zou, Xu, Duan, and Xu]{gong2023}
Xiaoxun Gong, He~Li, Nianlong Zou, Runzhang Xu, Wenhui Duan, and Yong Xu.
\newblock General framework for {E(3)}-equivariant neural network
  representation of density functional theory {Hamiltonian}.
\newblock \emph{Nat. Commun.}, 14:\penalty0 2848, 2023.

\bibitem[Kaniselvan et~al.(2025)Kaniselvan, Miller, Gao, Nam, and
  Levine]{kaniselvan2025}
Manasa Kaniselvan, Benjamin~Kurt Miller, Meng Gao, Juno Nam, and Daniel~S.
  Levine.
\newblock Learning from the electronic structure of molecules across the
  periodic table.
\newblock \emph{Preprint at arXiv:2510.00224}, 2025.

\bibitem[Wakamiya and Ishikawa(2026)]{wakamiya2026}
Taishiro Wakamiya and Atsushi Ishikawa.
\newblock {CatHamIP}: a unified machine learning interatomic potential and
  electronic {Hamiltonian} model for heterogeneous catalysis.
\newblock \emph{Preprint at arXiv:2612.21401}, 2026.

\bibitem[Choi et~al.(2025)Choi, Palmer, Sharma, and Johnson]{choi2025}
Moon-ki Choi, Daniel Palmer, Shivam Sharma, and Harley~T. Johnson.
\newblock Unified learning of interatomic potentials and electronic
  {Hamiltonians}, with applications in {2D} materials.
\newblock \emph{Preprint at arXiv:2510.16605}, 2025.

\bibitem[Zhong et~al.(2026)Zhong, Li, Gong, and Xiang]{zhong2026}
Yang Zhong, Xiwen Li, Xingao Gong, and Hongjun Xiang.
\newblock Physics-informed long-range {Coulomb} correction for machine-learning
  {Hamiltonians}.
\newblock \emph{Preprint at arXiv:2603.20007}, 2026.

\bibitem[Knoll et~al.(2026)Knoll, B{\"o}hm, and Behler]{knoll2026}
Alexander L.~M. Knoll, Maite B{\"o}hm, and J{\"o}rg Behler.
\newblock Quantum-aware fifth-generation high-dimensional neural network
  potentials.
\newblock \emph{Preprint at arXiv:2612.34559}, 2026.

\bibitem[Zhou et~al.(2026{\natexlab{b}})Zhou, Zhang, Weng, Yan, and
  Wang]{zhoujy2026}
Jia-Yu Zhou, Wentao Zhang, Mouyi Weng, Zhao-Yi Yan, and Lin-Wang Wang.
\newblock Machine learning {Hamiltonians} with polarizations for heterogeneous
  systems.
\newblock \emph{Preprint at arXiv:2610.36839}, 2026{\natexlab{b}}.

\bibitem[Lin(2026)]{lin2026ictc}
Ruixiang Lin.
\newblock Intrinsic irreducible-{Cartesian} tensor carrier for equivariant
  interatomic potentials.
\newblock \emph{Preprint at ChemRxiv, doi:10.26434/chemrxiv.15005828/v2}, 2026.

\bibitem[Giustino and Pasquarello(2005)]{giustino2005}
Feliciano Giustino and Alfredo Pasquarello.
\newblock Theory of atomic-scale dielectric permittivity at insulator
  interfaces.
\newblock \emph{Phys. Rev. B}, 71:\penalty0 144104, 2005.

\bibitem[Born and Wolf(1999)]{born1999}
Max Born and Emil Wolf.
\newblock \emph{Principles of Optics}.
\newblock Cambridge University Press, Cambridge, 7th edition, 1999.

\bibitem[Nistor and M{\"u}ser(2009)]{nistor2009}
Razvan~A. Nistor and Martin~H. M{\"u}ser.
\newblock Dielectric properties of solids in the regular and split-charge
  equilibration formalisms.
\newblock \emph{Phys. Rev. B}, 79:\penalty0 104303, 2009.

\bibitem[Cheng(2025)]{cheng2025les}
Bingqing Cheng.
\newblock Latent {Ewald} summation for machine learning of long-range
  interactions.
\newblock \emph{npj Comput. Mater.}, 11:\penalty0 80, 2025.

\bibitem[Kim and Cheng(2025)]{kim2025}
Dongjin Kim and Bingqing Cheng.
\newblock Long-range electrostatics for machine learning interatomic potentials
  is easier than we thought.
\newblock \emph{Preprint at arXiv:2512.18029}, 2025.

\bibitem[Limmer et~al.(2013)Limmer, Merlet, Salanne, Chandler, Madden, van
  Roij, and Rotenberg]{limmer2013}
David~T. Limmer, C{\'e}line Merlet, Mathieu Salanne, David Chandler, Paul~A.
  Madden, Ren{\'e} van Roij, and Benjamin Rotenberg.
\newblock Charge fluctuations in nanoscale capacitors.
\newblock \emph{Phys. Rev. Lett.}, 111:\penalty0 106102, 2013.

\bibitem[Scalfi et~al.(2020{\natexlab{b}})Scalfi, Limmer, Coretti, Bonella,
  Madden, Salanne, and Rotenberg]{scalfi2020b}
Laura Scalfi, David~T. Limmer, Alessandro Coretti, Sara Bonella, Paul~A.
  Madden, Mathieu Salanne, and Benjamin Rotenberg.
\newblock Charge fluctuations from molecular simulations in the
  constant-potential ensemble.
\newblock \emph{Phys. Chem. Chem. Phys.}, 22:\penalty0 10480--10489,
  2020{\natexlab{b}}.

\bibitem[Brumme et~al.(2014)Brumme, Calandra, and Mauri]{brumme2014}
Thomas Brumme, Matteo Calandra, and Francesco Mauri.
\newblock Electrochemical doping of few-layer {ZrNCl} from first principles:
  electronic and structural properties in field-effect configuration.
\newblock \emph{Phys. Rev. B}, 89:\penalty0 245406, 2014.

\bibitem[Bengtsson(1999)]{bengtsson1999}
Lennart Bengtsson.
\newblock Dipole correction for surface supercell calculations.
\newblock \emph{Phys. Rev. B}, 59:\penalty0 12301--12304, 1999.

\bibitem[Sch{\"u}tt et~al.(2021)Sch{\"u}tt, Unke, and Gastegger]{schuett2021}
Kristof~T. Sch{\"u}tt, Oliver~T. Unke, and Michael Gastegger.
\newblock Equivariant message passing for the prediction of tensorial
  properties and molecular spectra.
\newblock In \emph{Proc. 38th International Conference on Machine Learning},
  volume 139, pages 9377--9388, 2021.

\bibitem[Batatia et~al.(2025)Batatia, Lin, Hart, Kasoar, Elena, Norwood,
  et~al.]{batatia2025mh}
Ilyes Batatia, Chen Lin, Joseph Hart, Elliott Kasoar, Alin~M. Elena, Sam~Walton
  Norwood, et~al.
\newblock Cross learning between electronic structure theories for unifying
  molecular, surface, and inorganic crystal foundation force fields.
\newblock \emph{Preprint at arXiv:2510.25380}, 2025.

\bibitem[Mermin(1965)]{mermin1965}
N.~David Mermin.
\newblock Thermal properties of the inhomogeneous electron gas.
\newblock \emph{Phys. Rev.}, 137:\penalty0 A1441--A1443, 1965.

\bibitem[Passaro and Zitnick(2023)]{passaro2023}
Saro Passaro and C.~Lawrence Zitnick.
\newblock Reducing {SO(3)} convolutions to {SO(2)} for efficient equivariant
  {GNNs}.
\newblock In \emph{Proc. 40th International Conference on Machine Learning},
  volume 202, pages 27420--27438, 2023.

\bibitem[Li et~al.(2026)Li, Wang, Zhao, Gong, Wang, Tang, Wang, Yuan, Li, Sun,
  et~al.]{li2026pack}
Yang Li, Yanzhen Wang, Boheng Zhao, Xiaoxun Gong, Yuxiang Wang, Zechen Tang,
  Zixu Wang, Zilong Yuan, Jialin Li, Minghui Sun, et~al.
\newblock {DeepH-pack}: a general-purpose neural network package for
  deep-learning electronic structure calculations.
\newblock \emph{npj Comput. Mater.}, 12:\penalty0 361, 2026.

\bibitem[Grimme et~al.(2010)Grimme, Antony, Ehrlich, and Krieg]{grimme2010}
Stefan Grimme, Jens Antony, Stephan Ehrlich, and Helge Krieg.
\newblock A consistent and accurate ab initio parametrization of density
  functional dispersion correction ({DFT-D}) for the 94 elements {H--Pu}.
\newblock \emph{J. Chem. Phys.}, 132:\penalty0 154104, 2010.

\bibitem[Grimme et~al.(2011)Grimme, Ehrlich, and Goerigk]{grimme2011}
Stefan Grimme, Stephan Ehrlich, and Lars Goerigk.
\newblock Effect of the damping function in dispersion corrected density
  functional theory.
\newblock \emph{J. Comput. Chem.}, 32:\penalty0 1456--1465, 2011.

\bibitem[Li et~al.(2016)Li, Liu, Chen, Lin, Ren, Lin, Yang, and He]{li2016}
Pengfei Li, Xiaohui Liu, Mohan Chen, Peize Lin, Xinguo Ren, Lin Lin, Chao Yang,
  and Lixin He.
\newblock Large-scale ab initio simulations based on systematically improvable
  atomic basis.
\newblock \emph{Comput. Mater. Sci.}, 112:\penalty0 503--517, 2016.

\bibitem[Perdew et~al.(1996)Perdew, Burke, and Ernzerhof]{perdew1996}
John~P. Perdew, Kieron Burke, and Matthias Ernzerhof.
\newblock Generalized gradient approximation made simple.
\newblock \emph{Phys. Rev. Lett.}, 77:\penalty0 3865--3868, 1996.

\bibitem[Hamann(2013)]{hamann2013}
D.~R. Hamann.
\newblock Optimized norm-conserving {Vanderbilt} pseudopotentials.
\newblock \emph{Phys. Rev. B}, 88:\penalty0 085117, 2013.

\bibitem[Dudarev et~al.(1998)Dudarev, Botton, Savrasov, Humphreys, and
  Sutton]{dudarev1998}
S.~L. Dudarev, G.~A. Botton, S.~Y. Savrasov, C.~J. Humphreys, and A.~P. Sutton.
\newblock Electron-energy-loss spectra and the structural stability of nickel
  oxide: an {LSDA+U} study.
\newblock \emph{Phys. Rev. B}, 57:\penalty0 1505--1509, 1998.

\bibitem[Zeng et~al.(2023)Zeng, Wodaczek, Liu, Stein, Hutter, Chen, and
  Cheng]{zeng2023}
Zezhu Zeng, Felix Wodaczek, Keyang Liu, Frederick Stein, J{\"u}rg Hutter,
  Ji~Chen, and Bingqing Cheng.
\newblock Mechanistic insight on water dissociation on pristine low-index
  {TiO$_2$} surfaces from machine learning molecular dynamics simulations.
\newblock \emph{Nat. Commun.}, 14:\penalty0 6131, 2023.

\bibitem[Essmann et~al.(1995)Essmann, Perera, Berkowitz, Darden, Lee, and
  Pedersen]{essmann1995}
Ulrich Essmann, Lalith Perera, Max~L. Berkowitz, Tom Darden, Hsing Lee, and
  Lee~G. Pedersen.
\newblock A smooth particle mesh {Ewald} method.
\newblock \emph{J. Chem. Phys.}, 103:\penalty0 8577--8593, 1995.

\end{thebibliography}
\end{document}